\documentclass[a4paper]{article}
\usepackage{microtype,fullpage}
\usepackage{amsfonts, amsmath, amssymb, amsthm}
\usepackage{graphicx, mathtools}
\graphicspath{{./Figures/}}
\usepackage{array, boxedminipage, csquotes, etoolbox, framed, ifthen, needspace, nicefrac, tabularx,
  tcolorbox, tikz, xifthen}
\usepackage{subcaption}
\IfFileExists{algorithm2e.sty}{\usepackage[ruled,vlined,linesnumbered]{algorithm2e}}{}

\newtcolorbox{invariantbox}{colback=gray!10,colframe=black,title=Invariant}

\newlength{\RoundedBoxWidth}
\newsavebox{\GrayRoundedBox}
\newenvironment{GrayBox}[1]
   {\setlength{\RoundedBoxWidth}{.93\textwidth}
    \def\boxheading{#1}
    \begin{lrbox}{\GrayRoundedBox}
       \begin{minipage}{\RoundedBoxWidth}}
   {   \end{minipage}
    \end{lrbox}
    \begin{center}
    \begin{tikzpicture}%
       \node(Text)[draw=black!20,fill=white,rounded corners,%
             inner sep=2ex,text width=\RoundedBoxWidth]%
             {\usebox{\GrayRoundedBox}};
        \coordinate(x) at (current bounding box.north west);
        \node [draw=white,rectangle,inner sep=3pt,anchor=north west,fill=white]
        at ($(x)+(6pt,.75em)$) {\boxheading};
    \end{tikzpicture}
    \end{center}}
\newenvironment{defproblemx}[2][]{\noindent\ignorespaces%
                                \FrameSep=6pt%
                                \parindent=0pt%
                \vspace*{-1.5em}
                \ifthenelse{\isempty{#1}}{%
                  \begin{GrayBox}{\textsc{#2}}%
                }{%
                  \begin{GrayBox}{\textsc{#2}  parameterized by~{#1}}%
                }
                \begin{tabular*}{\textwidth}{@{\hspace{.1em}} >{\itshape} p{1.8cm} p{0.8\textwidth} @{}}%
            }{
                \end{tabular*}%
                \end{GrayBox}%
                \ignorespacesafterend
            }
\newcommand{\defproblema}[3]{%
  \begin{defproblemx}{#1}
    Input:  & #2 \\
    Task: & #3
  \end{defproblemx}
}%

\usepackage[hidelinks,hypertexnames=false]{hyperref}
\usetikzlibrary{arrows.meta,decorations.pathreplacing,calc,math,patterns,shapes,backgrounds}
\usepackage{xspace}
\usepackage{booktabs}
\usepackage{multirow}
\usepackage{thm-restate}
\usepackage[capitalise]{cleveref}

\newtheorem{theorem}{Theorem}[section]
\newtheorem{lemma}{Lemma}[section]
\newtheorem{corollary}{Corollary}[section]
\newtheorem{proposition}{Proposition}[section]
\newtheorem{assumption}{Assumption}[section]
\newtheorem{claim}{Claim}[section]

\theoremstyle{definition}
\newtheorem{definition}{Definition}[section]

\theoremstyle{remark}

\crefname{assumption}{Assumption}{Assumptions}
\Crefname{assumption}{Assumption}{Assumptions}
\crefname{algocf}{Algorithm}{Algorithms}
\Crefname{algocf}{Algorithm}{Algorithms}

\DeclarePairedDelimiter{\paren}{(}{)}
\DeclarePairedDelimiter{\bracket}{[}{]}

\DeclarePairedDelimiter{\set}{\lbrace}{\rbrace}
\DeclarePairedDelimiter{\angles}{\langle}{\rangle}
\let\abs\relax
\DeclarePairedDelimiter{\abs}{\lvert}{\rvert}
\let\norm\relax
\DeclarePairedDelimiter{\norm}{\lVert}{\rVert}
\DeclarePairedDelimiter{\card}{\lvert}{\rvert}
\DeclarePairedDelimiter{\ceil}{\lceil}{\rceil}
\DeclarePairedDelimiter{\floor}{\lfloor}{\rfloor}

\newcommand{\bigO}[0]{\mathcal{O}}

\newcommand{\logO}[0]{\tilde{\bigO}}
\newcommand{\poly}[0]{\mathrm{poly}}

\newcommand{\vect}[1]{\boldsymbol{\mathbf{#1}}}

\newcommand{\cell}{\mathrm{cell}}
\newcommand{\Int}{\mathrm{Int}}
\newcommand{\Ext}{\mathrm{Ext}}

\newcommand{\opt}[0]{\mathrm{OPT}}

\newcommand{\cost}[0]{\mathrm{cost}}
\DeclareMathOperator{\dist}{dist}

\newcommand{\kmeans}[0]{\textnormal{\textsc{Euclidean $k$-means}}\xspace}
\newcommand{\kzclustering}[0]{\textnormal{\textsc{Euclidean \texorpdfstring{$(k,z)$}{(k,z)}-clustering}}\xspace}
\newcommand{\zclustering}[0]{\textnormal{\textsc{Euclidean \texorpdfstring{$(1,z)$}{(1,z)}-clustering}}\xspace}
\newcommand{\threesat}{\textnormal{\textsc{\texorpdfstring{$3$}{3}-SAT}}\xspace}
\newcommand{\gridsat}{\textnormal{\textsc{\texorpdfstring{$d$}{d}-dimensional Grid Embedded SAT}}\xspace}

\let\Sigma\varSigma

\newcommand{\ball}[3][]{\mathrm{ball}\paren[#1]{#2,#3}}
\newcommand{\BB}[0]{\mathbb{B}}
\newcommand{\cB}{\mathcal{B}}
\newcommand{\In}{\mathrm{in}}
\newcommand{\Out}{\mathrm{out}}
\newcommand{\Cut}{\mathrm{cut}}

\newif\ifshort
\shortfalse

\title{The Blessing of Low Dimensionality for $(k, z)$-Clustering}

\author{Tian Bai\thanks{Funded by the European Union, GA{\small \#}101126560; Bergen research and training program for future AI leaders across the disciplines, LEAD AI and by the Trond Mohn forskningsstiftelse (grant no. TMS2023TMT01). University of Bergen, Norway. Email: \texttt{tian.bai@uib.no}.}
\and
Juni Weisteen Bjerde\thanks{University of Bergen, Norway. Email: \texttt{juni.bjerde@uib.no}.}
\and
Fedor V. Fomin\thanks{Supported by the European Research Council (ERC) under the European Union's Horizon 2020 research and innovation programme (NewPC grant agreement No.  101199930).
University of Bergen, Norway. Email: \texttt{fedor.fomin@uib.no}.
}
\and
Yash Hiren More\thanks{Supported by the Trond Mohn forskningsstiftelse (grant no. TMS2023TMT01).
University of Bergen, Norway. Email: \texttt{yash.more@uib.no}. }
\and
Xiaoyang Xu\thanks{University of California, Santa Barbara, USA. Email: \texttt{xiaoyangxu@ucsb.edu}. Supported by NSF Grant CCF-2505099.}}

\date{}

\begin{document}

\maketitle

\begin{abstract}
Given $n$ points in $\mathbb{R}^{d}$ and an integer $k$, continuous
Euclidean $k$-means asks for $k$ centers in $\mathbb{R}^{d}$ that
minimize the sum of squared Euclidean distances from the input points
to their nearest centers.
For every fixed $d\ge2$, we give a deterministic algorithm computing
an optimal clustering in
$2^{\bigO_d\paren{n^{1-\frac{1}{d}}(\log n)^{2+\frac{2}{d}}}}$
time and polynomial space, where the hidden constant depends only on $d$.

At the heart of our divide-and-conquer algorithm is a geometric
result of independent interest. Each cluster in an optimal clustering
admits a compact exact representation by a single polytope with few
facets and a small number of explicitly listed cluster points outside it.
Combining these representations with bounds on the overlap of the
balls enclosing the clusters and centered at their means yields a
balanced sphere separator theorem for clustering.
Given the input point set, we can enumerate at most
$2^{\bigO_d\paren{n^{1-\frac{1}{d}}(\log n)^{2+\frac{2}{d}}}}$
candidate descriptions within the same time bound.

Our results also generalize to continuous Euclidean $(k,z)$-clustering
for every fixed real $z\ge2$, assuming access to an oracle for exact
$(1,z)$-clustering.
\end{abstract}

\section{Introduction}
\label{sec:intro}

Clustering is a basic task in data analysis, with applications in image compression, pattern recognition, and machine learning.
One of its classical formulations is continuous \kmeans~\cite{Lloyd}. Given a set $X\subseteq\mathbb{R}^{d}$ of $n$ points and an integer $1\le k\le n$, the task is to place $k$ centers in $\mathbb{R}^{d}$ to minimize the sum, over all input points, of the squared distance to the nearest center. The problem is NP-hard even in the plane when $k$ is part of the input~\cite{Mahajan}.

Low-dimensional geometry allows exact subexponential algorithms for many computationally hard problems~\cite{MarxSidiropoulos14}.
A common approach uses a geometric separator to divide a solution into balanced parts while intersecting only a small number of its objects~\cite{MTTV,smith1998geometric,deBerg}. This raises a natural question.
\emph{Can continuous \kmeans be solved exactly in subexponential time in $n$ in every fixed dimension when $k$ is part of the input?}

The complexity of discrete \kmeans gives us reason to expect a negative answer. In this variant, the centers must be chosen from a prescribed set of $m$ points.
This helps in a separator-based algorithm whenever a separator crosses only a few Voronoi cells,
since their centers can be guessed from the candidate set.
In the plane, Cohen-Addad et al.~\cite{CdMRR18} use Voronoi separators~\cite{HarPeled14,MarxPilipczuk} to obtain an exact $n\,m^{O(\sqrt{k})}$-time algorithm, which is subexponential in $n+m$.
There is a good reason why these methods fail to extend to
dimensions $d\geq 3$. The construction of Cohen-Addad et al.~\cite{CdMRR18} suggests that a subexponential algorithm for the
discrete problem is unlikely in these dimensions.\footnote{In {\ifshort Appendix B in the full paper\else Appendix \ref{app:discrete}\fi}, we show how to adapt the construction of Cohen-Addad et al.~\cite{CdMRR18} to obtain the following reduction. For every fixed $d\ge3$ and $0<\varepsilon<1$, a deterministic algorithm for discrete \kmeans{} using $2^{O((n+m)^{1-\varepsilon})}L^{O(1)}$ bit operations would solve \textsc{3-SAT} on $N$ variables and $O(N)$ clauses in
$2^{O(N^{1-\varepsilon})}$ time. Here $L$ is the binary encoding length of the clustering instance.}

In the continuous problem, even the set of means of input subsets can be exponentially large. Thus, even in the plane, it is unclear
how to apply these Voronoi separator constructions directly.
Surprisingly, allowing the centers to lie anywhere in $\mathbb{R}^{d}$ changes the subexponential-time complexity of \kmeans.
 
\subsection{Our results}
 
Our main algorithmic result is the following theorem.

\begin{restatable}{[$k$-means in fixed dimension]theorem}{mainresult}
  \label{thm:main}
  For every fixed integer $d\ge 2$, there is a deterministic algorithm that, given a nonempty set $X\subseteq\mathbb{R}^{d}$ of $n$ points and a positive integer $k$, computes an optimal solution to continuous \kmeans{} in time $2^{\bigO_{d}\paren{n^{1-1/d}(\log n)^{2+2/d}}}$ using polynomial space.
\end{restatable}
We use $\bigO_{d}(\cdot)$ to underline that the constant hidden in the big-O notation depends on $d$.
The running time bounds in the theorem hold for arbitrary aspect ratios.
The theorem is stated in the real-RAM model and allows arbitrary real coordinates.
If the coordinates are rational and given in binary, then the algorithm can be implemented in $2^{O_{d}(n^{1-1/d}(\log n)^{2+2/d})}L^{O(1)}$ bit operations, where $L$ is the total binary encoding length of the input.

For the lower bound, we reduce \threesat to continuous \kmeans via grid layouts.
For every fixed $d\ge2$ and $0<\varepsilon<1-1/d$, a deterministic \kmeans algorithm running in $2^{O(n^{1-1/d-\varepsilon})}L^{O(1)}$ bit operations would yield a deterministic $2^{O(N^{1-\rho})}|\varphi|^{O(1)}$-time algorithm for \threesat on a formula $\varphi$ with $N$ variables, for some constant $\rho>0$.
Here and below, $L$ denotes the total binary encoding length of the clustering instance.
We give the reduction in {\ifshort Appendix~A of the full version\else Appendix~\ref{sec:hardness}\fi}.

For discrete Euclidean $k$-means, we reduce \threesat via \textsc{Vertex Cover}, producing a linear number of clients and candidate centers in three dimensions.
For every fixed $0<\varepsilon<1$, a deterministic algorithm running in $2^{O((n+m)^{1-\varepsilon})}L^{O(1)}$ bit operations on instances with $n$ clients and $m$ candidate centers would give a deterministic algorithm for \threesat on $N$ variables and $O(N)$ clauses running in $2^{O(N^{1-\varepsilon})}$ bit operations.
We give the reduction in {\ifshort Appendix~B of the full version\else Appendix~\ref{app:discrete}\fi}.

\Cref{thm:main} extends to continuous $(k,z)$-clustering given an oracle for the one-center problem. For any nonempty finite set
$C\subseteq\mathbb{R}^{d}$, the oracle returns a center minimizing $\sum_{x\in C}\|x-c\|^z$ over $c\in\mathbb{R}^{d}$, together with the
minimum cost. 

\begin{restatable}[$(k, z)$-clustering in fixed dimension]{theorem}{kzresult}
  \label{thm:kz}
  For every fixed integer $d\ge 2$ and every fixed real $z\ge 2$, there is a deterministic algorithm that, given a nonempty set
  $X\subseteq\mathbb{R}^{d}$ of $n$ points, a positive integer $k$, and access to a $(1,z)$-clustering oracle, computes
  an optimal solution to continuous $(k,z)$-clustering in time $2^{\bigO_{d,z}\paren{n^{1-1/d}(\log n)^{2+2/d}}}$ using polynomial space. 
\end{restatable}
The time bound counts each oracle call as one step, and the space bound is for the algorithm's working space outside the oracle.

\medskip 

Our algorithm relies on a geometric result about compact cluster representations.
Informally, there is an optimal clustering in which each cluster can be recovered exactly by taking the input points inside a polytope with few facets and adding a small set of cluster points outside it. We find this result interesting in its own right and believe it may have applications beyond subexponential algorithms.

\begin{restatable}[Compact representation]{theorem}{compactclusterrepresentation}
  \label{thm:rep}
  Let $X\subseteq\mathbb{R}^{d}$ ($d\ge2$) be a set of $n\ge2$ points and fix an optimal continuous \kzclustering of $X$.
  For every cluster $C$ with $\card{C}\geq 2$, there are a convex polytope $P$ contained in its Voronoi cell and a subset $\Omega\subseteq C$ such that $C=(X\cap P)\cup\Omega$.
  The total number of facets of $P$ and points in $\Omega$ is $\bigO_{d,z}\paren{|C|^{(d-1)/(d+1)}\log |C|}$.
\end{restatable}

\subsection{Related work}

\paragraph*{Exact algorithms for \kmeans.}

Inaba, Katoh, and Imai~\cite{IKI94,IKI} gave an exact algorithm based on enumerating the partitions induced by Voronoi diagrams.
Its running time is $n^{O(kd)}$, which is polynomial when both $k$ and
$d$ are fixed. In a recent manuscript, Bai, Fomin, and Xu~\cite{BaiFominXu26} improve the dependence on $k$ in the plane to $n^{O(k/(\log k)^{2/3})}L^{O(1)}$ time, where $L$ is the binary encoding length of the instance.

In arbitrary dimension, a subset dynamic program solves continuous \kmeans{} in $3^n\poly(n,d)$ time. Aman, Karthik~C.~S., and Punna~\cite{esaAmanSP24} observe that fast subset convolution
due to Bj\"orklund, Husfeldt, Kaski, and Koivisto~\cite{BHKK} can speed up this dynamic program.
The running time of the min-sum subset convolution depends on the range of the integer costs used in the convolution.
In particular, the $2^n\poly(n,d)$ bound applies when the subset costs admit an exact
integer encoding of polynomially bounded range. For $k=2$, Aman, Karthik~C.~S., and Punna~\cite{esaAmanSP24} adapt a Max-Cut algorithm of Williams \cite{Williams05} to obtain a running
time of $1.7297^n\poly(n,d)$.
For the discrete variant in which the input points themselves are the candidate centers, Fomin, Golovach, Inamdar, Purohit, and Saurabh~\cite{FGIPS} give a $1.89^n\poly(n)$-time algorithm given the pairwise costs.

\paragraph*{Geometric separators and subexponential algorithms.}

Smith and Wormald~\cite{smith1998geometric} used geometric separators to obtain exact subexponential algorithms for the Euclidean traveling salesman problem and the rectilinear Steiner tree problem.
For Euclidean TSP, de Berg, Bodlaender, Kisfaludi-Bak, and Kolay~\cite{deBergKK23} improved the running time to $2^{O_{d}(n^{1-1/d})}$ in every fixed dimension $d\ge2$.
For intersection graphs of similarly sized fat objects, de Berg, Bodlaender, Kisfaludi-Bak, Marx, and van der Zanden~\cite{deBerg} obtained the same form of running time for problems including
Independent Set, Dominating Set, and Steiner Tree.
Their framework weights groups of objects according to the number of choices an algorithm must consider on the separator. Our analysis uses a related principle by charging each intersected ball according to the size of the description needed to recover its cluster.
The work of Marx and Sidiropoulos ~\cite{MarxSidiropoulos14} develops lower bounds for several fundamental optimization problems in low dimension.

Euclidean $k$-center asks for $k$ balls of minimum common radius that cover the input points. Agarwal and Procopiuc~\cite{AP} solve it in $n^{O_{d}(k^{1-1/d})}$ time. Since $k\le n$, this is subexponential in $n$ for every fixed $d\ge2$.
At a fixed positive radius, a cover using the fewest balls has bounded ply.
All balls containing a common point lie within a ball of twice the radius, which can be covered by a number of balls of the original radius depending only on $d$.
A polynomial-size list of candidate centers follows from the fact that at most $d+1$ input points determine a minimum enclosing ball. 

Our separator argument builds on the sphere separator theorem of Miller, Teng, Thurston, and Vavasis~\cite{MTTV}.
Smith and Wormald~\cite{smith1998geometric} also consider a weighted version in which the sphere balances the total weight on either side.

Voronoi diagrams provide another way to separate a geometric solution.
Marx and Pilipczuk~\cite{MarxPilipczuk} exploit the planar structure of Voronoi diagrams to guess balanced cycle separators for several planar facility-location problems.
For every fixed dimension $d\ge2$, Bhattiprolu and Har-Peled~\cite{BH} show that adding $O_{d}(t^{1-1/d})$ auxiliary sites suffices to split $t$ original sites into two groups of comparable size whose Voronoi cells are separated in the augmented diagram.
It is plausible that their grid construction could be adapted to use axis-aligned cube separators in the final step of our algorithm instead of spheres. Both the sphere and cube separator arguments rely on our ply bound for optimal cluster balls and our compact cluster representation theorem. 

\paragraph*{Compact representations of clusters.}

Our cluster representations build on classical results in convex approximation. Dudley~\cite{Dudley} showed that a bounded convex body can be approximated by a polytope with few facets.
Har-Peled and Jones~\cite{HarPeledJones} give a direct proof, and Arya, da Fonseca, and Mount~\cite{AryaFonsecaMount} use local convex approximations for approximate polytope membership. Arya and Vigneron~\cite{AryaVigneron} study small descriptions of Voronoi cells that preserve an approximate nearest-neighbor guarantee.
 
\paragraph*{Tan's subexponential algorithm.}

As we were completing this paper, Tan~\cite{Tan26} posted a preprint giving a deterministic exact algorithm for continuous \kmeans on rational inputs.
For arbitrary $k$ and $d=(\log n)^{o(1)}$, the algorithm runs in $2^{o(n)}L^{O(1)}$ time and uses polynomial space, where $L$ is the binary encoding length of the input.
Tan's algorithm uses completely different ideas from ours. 
In his algorithm, Tan first guesses and sets aside the points in clusters whose sizes lie in
a suitable interval. He then uses a shifted grid and removes a small union of whole clusters so that each remaining small cluster lies in a single block of bounded size.
Large clusters can span several blocks, and Tan combines their assignments across blocks by enumerating affine comparisons.
Our algorithm uses sphere separators and recovers the clusters whose enclosing balls meet the separator from compact descriptions.

For fixed $d$, Tan's analysis gives a running time of $2^{O_{d}(n\log\log\log n/\log\log n)}L^{O(1)}$.
The dependence $2^{\bigO_{d}\paren{n^{1-1/d}\cdot(\log n)^{2+2/d}}}$ in \Cref{thm:main} is significantly smaller.

\section{Technical Overview}

In this section, we give the main ideas of our subexponential algorithms for low-dimensional \kmeans and \kzclustering.
We use divide and conquer: identify a small part of an optimal solution whose removal separates the remaining input into two smaller
subinstances, and solve these recursively.
The separator must be balanced, so that each subinstance contains at most a fixed fraction of the input points, and its interaction with
the unknown optimal solution must admit only subexponentially many guesses.

A classical tool for this approach is the sphere separator theorem of Miller, Teng, Thurston, and Vavasis~\cite{MTTV}; see also Smith
and Wormald~\cite{smith1998geometric} for related geometric separator theorems and weighted variants.
The \emph{ply} of a family of balls is the maximum number of balls containing a common point.
For a $p$-ply family of $t$ balls in $\mathbb{R}^{d}$, the theorem guarantees a sphere that intersects at most $\bigO_{d}\paren{p^{1/d}t^{1-1/d}}$ balls, with at most $\frac{d+1}{d+2}t$ balls lying wholly on either
side.
In particular, constant ply gives a separator intersecting a sublinear number of balls.
For clustering, we need balance in the number of input points rather than the number of clusters, so we give each ball a weight equal to
its cluster size.

To apply this framework, fix an optimal clustering and enclose each cluster in a ball centered at its optimal center, with radius equal
to the distance to its farthest point.
For \kmeans, this center is the cluster mean.
If a sphere avoids such a ball, the entire cluster lies on one side of the sphere.
Thus, after guessing and removing all clusters whose balls intersect the sphere, we can recurse on the points inside and outside, also
guessing how many of the remaining centers belong to each side.
The sphere itself is unknown, but in fixed dimension it induces only $n^{\bigO_{d}(1)}$ different partitions of the input points, which we
can enumerate.
The main task is therefore to identify the intersected clusters with sufficiently few guesses.

Two obstacles prevent a direct application of this approach.
First, why should the cluster balls have small ply?
Although the interiors of the Voronoi cells are disjoint, a ball enclosing the points of a cluster can extend far beyond its cell
and overlap many other cluster balls.
Disjointness of the cells therefore gives no useful overlap bound for the balls.
We show that optimality nevertheless limits this overlap: too many balls through one point would allow us to improve the clustering
by merging two nearby clusters and using the freed center elsewhere.
Making this argument quantitative gives the ply bound needed by our separator analysis.

The second, more difficult obstacle is how to describe the intersected clusters compactly.
A sphere may intersect few cluster balls while the corresponding clusters contain many input points in total.
Listing these points explicitly can therefore be too expensive.
For Euclidean $k$-center~\cite{AP}, one can take each covering ball to be the minimum enclosing ball of its assigned points, which is determined by at most $d+1$ input points.
This gives only $n^{\bigO(d)}$ candidates for each ball, and identifying the ball suffices to identify the points it covers.
For \kmeans, however, an enclosing ball may contain points assigned to other centers, so specifying the ball does not recover its cluster.
The cluster consists of the input points in its Voronoi cell, but this cell can have as many as $k-1$ facets.
Describing all these facets need not be affordable either.
Thus, a bound on the number of intersected balls alone does not give a subexponential enumeration of the intersected clusters.

We address this difficulty with an exact \emph{compact representation} of a cluster: a polytope contained in its Voronoi cell, together with a small set of explicitly listed cluster points outside the polytope.
These representations recover the clusters exactly and can be enumerated without knowing the optimal centers.
We then develop a sphere separator theorem that accounts for their description lengths.
Each ball has two quantities: its cluster size, used to balance the recursive subinstances, and a \emph{representation charge}, measuring
the information needed to recover its cluster.
The theorem bounds the total charge of the intersected balls while balancing the total cluster size on each side.
Combining this theorem with our overlap bounds and compact representations lets us enumerate the entire family of intersected clusters in subexponential time and complete the divide-and-conquer algorithm.
The following subsections explain these ingredients, beginning with the compact cluster representation.

\subsection{A compact cluster representation}

To motivate our compact cluster representation, we first sketch a simple $2^{o(n)}$-time exact algorithm for \kmeans on $n$ input points in the plane, inspired by the separator-based approach for planar clustering~\cite{MarxPilipczuk,CdMRR18}.
We defer optimizing the running time and generalizing to higher dimensions to the remainder of this section and {\ifshort Section 4 in the full paper\else \Cref{sec:subalg}\fi}.

\paragraph*{Using planar separators.}

In the plane, the Voronoi diagram of an optimal solution forms a planar graph with $\bigO\paren{n}$ Voronoi cells and edges.
Weighting each cell by its cluster size, there is a balanced separator of $\bigO\paren{\sqrt{n}}$ cells whose removal splits the remaining clusters into two separated parts, each containing at most $2n/3$ input points.
In the discrete variant where centers must be placed at the input points, one can guess these $\bigO\paren{\sqrt{n}}$ separator centers directly and recurse on the two parts~\cite{MarxPilipczuk,CdMRR18}.
In continuous \kmeans, however, centers can lie anywhere in the plane, so we instead guess the $\bigO\paren{\sqrt{n}}$ separator clusters and recurse.
If we can generate a list of at most $2^{o(n)}$ candidate separators, of which at least one is a separator of an optimal solution, then the running time $T\paren{n}$ satisfies $T\paren{n} \le 2^{o(n)} \cdot 2\,T\paren{2n/3}$, which solves to $T\paren{n} = 2^{o(n)}$.

Because a separator uses only $\bigO\paren{\sqrt{n}}$ Voronoi cells, generating at most $2^{o(n)}$ candidate separators reduces to constructing a list of $2^{o(\sqrt{n})}$ candidate clusters containing every optimal cluster.
Enumerating all choices of $\bigO\paren{\sqrt{n}}$ clusters from this list then yields $\paren[\big]{2^{o(\sqrt{n})}}^{\bigO\paren{\sqrt{n}}} = 2^{o(n)}$ candidate separators.

\paragraph*{Enumerating compact representations.}

To construct this list of $2^{o(\sqrt{n})}$ candidate clusters, observe that each optimal cluster $C$ consists of the input points in its Voronoi cell, whose edges lie on bounding lines separating $C$ from neighboring clusters.
Since $n$ points in the plane can be separated by a line in only $\bigO\paren{n^{2}}$ distinct ways, each Voronoi edge effectively has $\bigO\paren{n^{2}}$ choices.
If every optimal Voronoi cell had at most $\logO\paren{n^{1/3}}$ edges, enumerating all polygons bounded by $\logO\paren{n^{1/3}}$ such lines would yield $\paren[\big]{\bigO\paren{n^{2}}}^{\logO\paren{n^{1/3}}} = 2^{o(\sqrt{n})}$ candidates.

In general, however, the Voronoi cell of an optimal cluster can have up to $n - 1$ edges, thus enumerating each edge in the exact Voronoi diagram is unaffordable.
For each optimal cluster $C$, instead of describing its Voronoi cell exactly, we approximate the cell by a polygon $P$ with at most $\logO\paren{n^{1/3}}$ edges, such that (i) $P$ is contained in the Voronoi cell of $C$, and (ii) all but at most $\logO\paren{n^{1/3}}$ points of $C$ are in $P$.
We therefore build our candidate list by enumerating every polygon bounded by at most $\logO\paren{n^{1/3}}$ such lines together with every subset of $X$ of size at most $\logO\paren{n^{1/3}}$, and taking the union of the input points inside the polygon with the chosen subset.
There are $n^{\logO\paren{n^{1/3}}}$ choices for the polygon and $n^{\logO\paren{n^{1/3}}}$ for the subset, so in $2^{o(\sqrt{n})}$ time this yields a list of $n^{\logO\paren{n^{1/3}}} = 2^{o(\sqrt{n})}$ candidate clusters containing every optimal cluster.

To construct such a polygon $P$, we exclude a near-boundary margin of the Voronoi cell of $C$.
We need to select the margin appropriately such that (i) few points of $C$ lie close to the boundary, and (ii) a polygon with few edges misses only parts of the margin of this cell.
We focus on the nontrivial case where the optimal clustering in $\mathbb{R}^{2}$ has at least two clusters, let $\vect{\mu}$ be the center of $C$, and fix a parameter $\delta > 0$ that is sufficiently small.
Since points on the Voronoi boundary are equidistant from $\vect{\mu}$ and another center, we treat a point $\vect{x}$ as lying in the margin of a cluster centered at $\vect{\mu}$, if there exists another cluster center $\vect{\mu'}$ with $\norm{x - \mu'}^2 < (1 + \delta)\norm{x - \mu}^2$, i.e., putting $\vect{x}$ to some other cluster would increase the cost by a multiplicative factor of at most $\delta$.

\begin{lemma}[{\ifshort Informal\else Informal corollary of \Cref{lem:rep-outliers}\fi}]
  \label{lem:overview-outliers}
  There are $\bigO\paren{\delta n\log n}$ points $\vect{x}$ in the optimal cluster $C$ for which there exists another cluster center $\vect{\mu}'$ satisfying $\norm{\vect{x}-\vect{\mu}'}^{2}<\paren{1+\delta}\norm{\vect{x}-\vect{\mu}}^{2}$.
\end{lemma}

\begin{lemma}[{\ifshort Informal\else Informal corollary of \Cref{lem:rep-polytope}\fi}]
  \label{lem:overview-polytope}
  There is a convex polygon $P$ inside the Voronoi cell of $C$ that contains every point $\vect{x}\in\mathbb{R}^{2}$ satisfying $\norm{\vect{x}-\vect{\mu}'}^{2}\ge\paren{1+\delta}\norm{\vect{x}-\vect{\mu}}^{2}$ for every other center $\vect{\mu}'$, where $P$ has at most $\bigO\paren{\delta^{-1/2}\log\paren{1/\delta}}$ edges.
\end{lemma}

Every point of $C$ outside the polygon $P$ of \Cref{lem:overview-polytope} satisfies the condition of \Cref{lem:overview-outliers}.
Balancing the two bounds at $\delta=\Theta(n^{-2/3})$ therefore gives a polygon $P$ inside the Voronoi cell such that both its number of edges and the number of points of $C$ outside $P$ are $\bigO\paren{n^{1/3}\log n}=\logO\paren{n^{1/3}}$.

\begin{figure}[htb]
    \centering
    \begingroup
\definecolor{ovblue}{RGB}{35,105,175}
\definecolor{ovnavy}{RGB}{20,66,118}
\definecolor{ovorange}{RGB}{196,74,26}
\newcommand{\bfWindow}{%
  \path[use as bounding box] (-38.4000,-27.8000) rectangle (28.0000,25.2000);
  \clip (-38.4000,-27.8000) rectangle (28.0000,25.2000);}
\newcommand{\bfRays}[2]{%
  \draw[#1,line width=#2]
      (3.8165,-22.5346) -- (4.7046,-27.0165)
      (12.7240,-5.2853) -- (25.9404,-7.2077)
      (14.2876,20.1239) -- (16.8699,23.8931)
      (-17.9503,5.9503) -- (-33.0688,24.4599)
      (-18.3753,-2.6457) -- (-37.4349,-17.0647);}
\newcommand{\bfCell}{(3.8165,-22.5346) -- (12.7240,-5.2853) -- (14.2876,20.1239) -- (-17.9503,5.9503) -- (-18.3753,-2.6457) -- cycle}
\newcommand{\bfAllPts}[2][1.30pt]{%
  \foreach \p in {(8.0410,-12.0655),(9.0295,-10.4129),(10.2233,-7.8394),(11.2563,-6.1005),(11.8042,-3.1373),(12.0647,-0.8578),(12.0908,1.6825),(12.4056,4.5198),(12.3937,6.4420),(12.6223,8.3663),(4.0509,-19.3783),(5.6540,-16.4918),(12.5867,13.6482),(13.0478,18.2107),(0.6181,12.7158),(-5.0720,9.9082),(-10.3669,7.9517),(-14.1469,6.0495),(-16.4631,4.8427),(-16.9375,2.5396),(-16.5643,0.3669),(-17.0901,-1.7614),(-15.4570,-3.4080),(-12.0532,-6.7541),(-7.6231,-10.2947),(3.0000,5.0000),(3.4000,-2.8000),(-12.4575,2.6289),(-10.0573,-3.5711)}
    \fill[#2] \p circle (#1);}
\newcommand{\bfRemPts}[2][1.30pt]{%
  \foreach \p in {(4.0509,-19.3783),(5.6540,-16.4918),(12.5867,13.6482),(13.0478,18.2107),(0.6181,12.7158),(-5.0720,9.9082),(-10.3669,7.9517),(-14.1469,6.0495),(-16.4631,4.8427),(-16.9375,2.5396),(-16.5643,0.3669),(-17.0901,-1.7614),(-15.4570,-3.4080),(-12.0532,-6.7541),(-7.6231,-10.2947),(3.0000,5.0000),(3.4000,-2.8000),(-12.4575,2.6289),(-10.0573,-3.5711)}
    \fill[#2] \p circle (#1);}
\newcommand{\bfReassignedPts}{%
  \foreach \p in {(8.0410,-12.0655),(9.0295,-10.4129),(10.2233,-7.8394),(11.2563,-6.1005),(11.8042,-3.1373),(12.0647,-0.8578),(12.0908,1.6825),(12.4056,4.5198),(12.3937,6.4420),(12.6223,8.3663)}
    \draw[ovorange!95!black,fill=white,line width=.70pt] \p circle (1.08pt);}
\newcommand{\bfNeighbor}[1]{%
  \begin{scope}[shift={(#1)}]
    \draw[black!66,fill=white,line width=.58pt]
      (0pt,2.15pt)--(2.15pt,0pt)--(0pt,-2.15pt)--(-2.15pt,0pt)--cycle;
  \end{scope}}
\newcommand{\bfActiveCenter}[1]{%
  \begin{scope}[shift={(#1)}]
    \draw[ovnavy,fill=ovblue,line width=.74pt]
      (0pt,2.40pt)--(2.40pt,0pt)--(0pt,-2.40pt)--(-2.40pt,0pt)--cycle;
  \end{scope}}
\newcommand{\bfOldCenter}[1]{%
  \begin{scope}[shift={(#1)}]
    \draw[black!64,fill=white,line width=.66pt,dash pattern=on 2.06pt off 1.263pt,dash phase=2.6915pt]
      (1.175pt,1.175pt)--(2.35pt,0pt)--(0pt,-2.35pt)--(-2.35pt,0pt)--(0pt,2.35pt)--cycle;
  \end{scope}}
\begin{subfigure}[t]{.48\linewidth}
  \centering
  \begin{tikzpicture}[x=1mm,y=1mm]
    \bfWindow
    \bfRays{black!30,densely dashed}{.48pt}
    \draw[black!68,line width=.66pt,line join=round,dash pattern=on 2.975pt off 1.983pt,dash phase=3.9665pt]
      (4.1727,-21.8448) -- (12.7240,-5.2853) -- (14.2876,20.1239) -- (-17.9503,5.9503) -- (-18.3753,-2.6457) -- (3.8165,-22.5346) -- cycle;
    \bfAllPts{ovblue}
    \foreach \x/\y in {24.4000/-12.6000,26.0000/-1.6000,-10.2000/23.2000,-36.4000/1.8000,-19.0000/-21.2000}{%
      \bfNeighbor{\x,\y}}
    \bfActiveCenter{0,0}
  \end{tikzpicture}
  \caption{Initial cluster and Voronoi cell}
\end{subfigure}\hfill
\begin{subfigure}[t]{.48\linewidth}
  \centering
  \begin{tikzpicture}[x=1mm,y=1mm]
    \bfWindow
    \begin{scope}
      \clip \bfCell;
      \fill[ovorange!20] (9.6117,-14.7993) -- (15.0327,-6.2443) -- (15.2607,9.8873) -- (13.6637,9.9856) .. controls (11.5907,10.1132) and (10.2803,9.5451) .. (10.2064,8.3449) -- (9.5588,-2.1794) .. controls (9.4804,-3.4530) and (8.9997,-5.1962) .. (8.4142,-6.3300) -- (6.0624,-10.8844) .. controls (5.5106,-11.9528) and (6.3446,-13.1122) .. (8.1901,-14.0652) -- cycle;
    \end{scope}
    \bfRays{black!30,densely dashed}{.48pt}
    \draw[black!48,densely dashed,line width=.62pt,line join=round]
      (10.8584,-8.8981) -- (12.7240,-5.2853) -- (13.1866,2.2326);
    \draw[black!48,line width=.62pt,line join=round,dash pattern=on 2.940pt off 1.819pt]
      (13.2530,3.3107) -- (14.2876,20.1239) -- (-17.9503,5.9503) -- (-18.3753,-2.6457) -- (3.8165,-22.5346) -- (10.3628,-9.8578);
    \draw[-{Stealth[length=3.8pt,width=2.6pt]},ovorange!90!black,line width=.86pt] (11.0414,3.5167) -- (24.1455,-0.9657);
    \draw[-{Stealth[length=3.8pt,width=2.6pt]},ovorange!90!black,line width=.86pt] (8.3811,-8.8570) -- (22.4914,-12.1540);
    \bfReassignedPts
    \bfRemPts{ovblue}
    \foreach \x/\y in {24.4000/-12.6000,26.0000/-1.6000,-10.2000/23.2000,-36.4000/1.8000,-19.0000/-21.2000}{%
      \bfNeighbor{\x,\y}}
    \draw[-{Stealth[length=3.3pt,width=2.4pt]},ovnavy,line width=.86pt] (-1.2218,0.2118) -- (-4.6989,0.8145);
    \bfOldCenter{0,0}
    \bfActiveCenter{-5.8911,1.0212}
  \end{tikzpicture}
  \caption{Reassigning points and moving the center}
\end{subfigure}
\endgroup
    \caption{Near-boundary tradeoff for an optimal cluster~$C$ of \kmeans in the plane.
    Dots mark points of~$C$, diamonds mark centers, and dashed lines show Voronoi boundaries.}
    \label{fig:boundary-nonoptimality}
\end{figure}
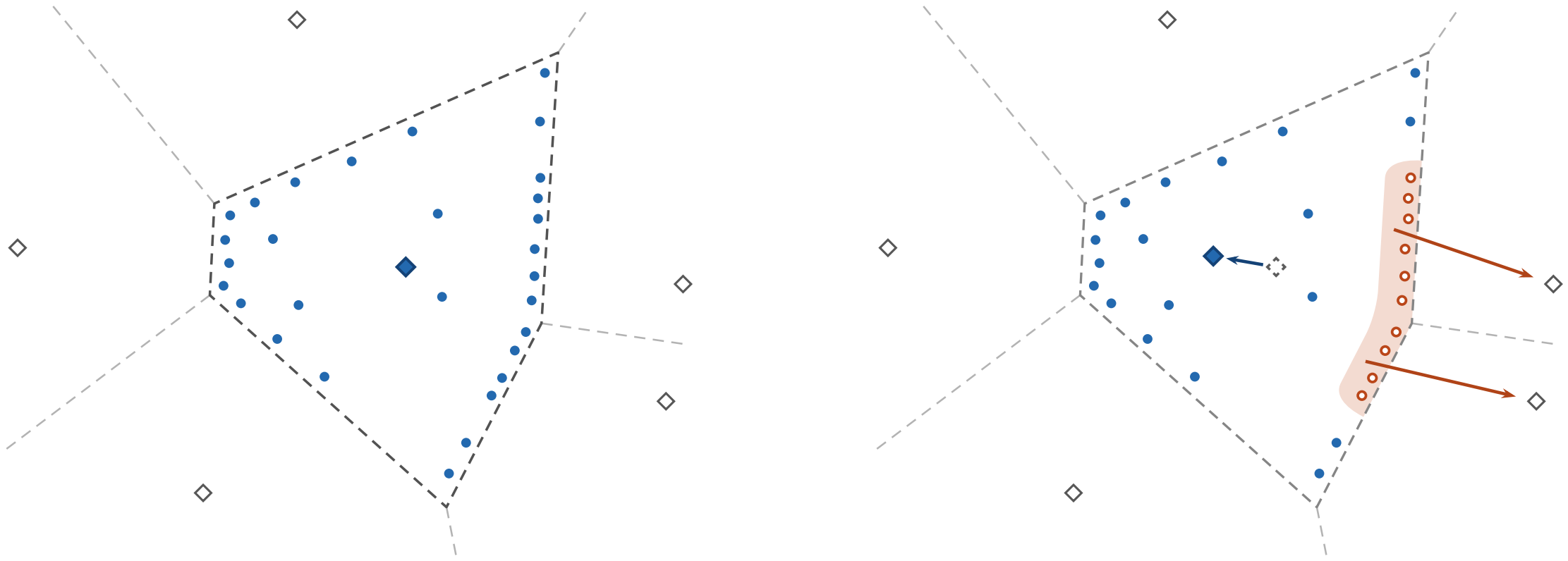

To see why \Cref{lem:overview-outliers} holds, suppose $C$ has many points close to the boundary of its Voronoi cell relative to their distance from the center (Figure~\ref{fig:boundary-nonoptimality}~(a)).
If a large subset of these points lies roughly in one direction and at comparable distance from the center, we can reassign them to neighboring centers at a small extra cost, since they are nearly as close to those neighbors as to their own center (Figure~\ref{fig:boundary-nonoptimality}~(b)).
Because the reassigned points lie on the same side of the center, removing them shifts the mean of the remaining points of $C$ in the opposite direction, and moving the center of $C$ to this new mean yields a larger cost reduction on the remaining cluster, contradicting optimality.
Applying this tradeoff across $\bigO\paren{\log n}$ distance scales around $\vect{\mu}$ yields \Cref{lem:overview-outliers}.

Unlike \Cref{lem:overview-outliers}, \Cref{lem:overview-polytope} is purely geometric: the region of points satisfying its conditions is bounded and convex.
If the distance between this region and the Voronoi boundary were at least a $\delta$-fraction of the region's diameter, Dudley's convex body approximation~\cite{Dudley} would directly yield a polygon inside the cell with $\bigO\paren{\delta^{-1/2}}$ edges.
Because here the separation from the Voronoi boundary is instead relative to the distance from $\vect{\mu}$, fine-tuning Dudley's construction locally across $\bigO\paren{\log\paren{1/\delta}}$ distance scales around $\vect{\mu}$ yields \Cref{lem:overview-polytope}.
Full proofs of both lemmas appear in {\ifshort Section~5.2 in the full paper\else \Cref{sec:rep}\fi}.
This completes the sketch of the $2^{o(n)}$-time algorithm for \kmeans in the plane.

The same two-lemma tradeoff generalizes to fixed dimension $d \ge 2$ (and to \kzclustering), yielding \Cref{thm:rep}.
Note that in \Cref{thm:rep}, $n$ is tightened to $\card{C}$, the size of the cluster, which becomes essential in higher dimensions when aggregating representation sizes across the clusters cut by a sphere separator.

\subsection{The Sphere Separator}

The compact representation of each optimal cluster, together with a balanced planar separator of the Voronoi adjacency graph, yields a subexponential-time algorithm in the plane.
In higher dimensions, however, the Voronoi adjacency graph can be too dense for this approach.
Already in three dimensions, it can be complete~\cite[Corollary~2.2]{Erickson2003}.
In fact, the points in two clusters may lie far apart while their Voronoi cells remain adjacent, since the cells can extend far beyond the cluster points.
Thus, cell adjacency need not reflect how the cluster points are distributed, motivating a different geometric separator approach.

\paragraph*{Applying the weighted separator.}

A natural alternative is to enclose each optimal cluster in a ball centered at its mean.
We call these \emph{full cluster balls}, with each radius equal to the distance to the farthest cluster point.
Some clusters with adjacent Voronoi cells may then have disjoint full cluster balls, while the balls may also overlap, an issue we discuss in the next subsection.
Such a system luckily has several variations of balanced separators, called sphere separators, proposed by Miller, Teng, Thurston, and Vavasis~\cite{MTTV}.
Consider a $p$-ply family of $t$ full cluster balls in a fixed dimension $d\ge2$.
To obtain an algorithm with running time subexponential in $n$, we need to balance the recursive subinstances by their numbers of input points.
We therefore give each ball $B_{i}$ weight $n_{i}$ equal to the size of its cluster, so the total weight is $\sum_{i=1}^{t}n_{i}=n$.
The weighted sphere separator theorem gives the following guarantee, illustrated in Figure~\ref{fig:weighted-sep}.
\begin{theorem}[{\cite{smith1998geometric}, informal}]
  There is a sphere separator that partitions a $p$-ply family of $t$ balls into three parts: those lying wholly inside the sphere, those lying wholly outside, and the cutting balls.
  The inside and outside balls each carry total weight at most $\frac{d+1}{d+2}n$, while at most $\bigO_{d}\paren{p^{1/d}t^{1-1/d}}$ balls intersect the sphere.
\end{theorem}

Recall that each cluster $C_{i}$ admits a compact representation of sublinear size $\logO_{d}\paren{n_{i}^{(d-1)/(d+1)}}$.
Enumerating candidate families for the clusters whose balls are cut by the separator therefore takes time $2^{\logO_{d}\paren{\sum_{i}n_{i}^{(d-1)/(d+1)}}}$, where the sum is over the indices of the balls cut by the separator.

\begin{center}
\begin{minipage}{\linewidth}
  \centering
  \begingroup
  \definecolor{separatorinside}{RGB}{35,105,175}
  \definecolor{separatoroutside}{RGB}{30,135,115}
  \definecolor{separatorcutting}{RGB}{205,115,30}
  \newcommand{\ovpointsA}[1]{\foreach \ovpoint in {(-0.79676646,0.52007559),(-0.31479763,0.69595655),(-1.13110802,1.11471012),(-1.27486078,0.59079579),(-0.57555002,1.10756028),(-0.44820194,0.3016088),(-0.9547317,0.21875262),(-0.61965388,0.83180355),(-1.00442369,0.89977175),(-1.20395631,0.25563163),(-0.70472757,0.18138138),(-0.82622535,1.14617282),(-0.54499664,0.58577911),(-1.5,0.65)}\fill[#1] \ovpoint circle (.033);}
  \newcommand{\ovpointsB}[1]{\foreach \ovpoint in {(0.69062144,0.76614076),(0.05881608,1.0501231),(-0.03926807,0.39786069),(0.3781629,0.54386055),(-0.007931,0.74591316),(0.3568436,0.89612985),(0.37346481,0.2525175),(-0.16456577,0.59856216),(0.28393812,1.11726704),(0.59704598,0.52760831),(0.14425223,0.26095705),(0.22459292,0.75173583),(0.20252991,0.38504605),(0.51466084,1.03169882),(-0.1055757,0.94456939),(0.49241171,0.38000973),(0.25,1.25)}\fill[#1] \ovpoint circle (.033);}
  \newcommand{\ovpointsC}[1]{\foreach \ovpoint in {(-0.04095953,-0.73836177),(-0.34763722,-1.12063005),(0.31514866,-0.95667296),(-0.47945747,-0.76502963),(0.07187028,-0.40732467),(-0.21139533,-0.37539359),(0.2623354,-0.51160635),(-0.04473473,-1.22379353),(0.18093397,-0.76982932),(-0.40912513,-0.50744769),(0.18501744,-1.15641413),(-0.08199633,-0.5174963),(-0.05,-1.35)}\fill[#1] \ovpoint circle (.033);}
  \newcommand{\ovpointsD}[1]{\foreach \ovpoint in {(-2.71048505,0.56897712),(-3.31658863,0.87172908),(-3.38551693,0.27934752),(-2.95350643,0.85531603),(-2.99952765,0.22375242),(-3.09307829,0.54422225),(-3.37012189,0.58928067),(-2.74827155,0.73716403),(-2.75914073,0.37908319),(-3.17419473,0.17113474),(-2.93050484,0.39762979),(-2.87665149,0.64261329),(-3.50019273,0.67996039),(-3.07262846,0.94973092),(-3.1095906,0.36005856),(-3.6,0.55)}\fill[#1] \ovpoint circle (.033);}
  \newcommand{\ovpointsE}[1]{\foreach \ovpoint in {(3.40718221,1.30111404),(2.67867847,0.93952047),(3.24821927,0.56503232),(3.53097031,0.851086),(2.96520111,1.24161208),(3.14522825,0.9839825),(2.9865189,0.57149163),(3.072462,0.73007473),(2.97172396,1.03382768),(3.51392111,1.05780131),(3.32716006,0.78537685),(2.6611172,1.0643147),(3.10549112,1.44573203),(2.74409977,0.74697256),(2.758726,1.28124504),(3.19081517,1.2753527),(2.8424851,1.12546336),(3.65,1)}\fill[#1] \ovpoint circle (.033);}
  \newcommand{\ovpointsF}[1]{\foreach \ovpoint in {(-2.72889001,-1.62964572),(-3.38624819,-1.95488107),(-3.08101455,-2.29305066),(-3.26377303,-1.56521339),(-2.65431892,-1.98038671),(-2.93873929,-1.77162295),(-3.07976762,-2.04557067),(-3.01106044,-1.49006821),(-3.17577452,-1.75745419),(-3.07302628,-1.62176951),(-3.42260965,-1.72952872),(-2.82803475,-2.25704162),(-3.29308708,-2.16977095),(-2.76365569,-1.83399563),(-3.05,-2.4)}\fill[#1] \ovpoint circle (.033);}
  \newcommand{\ovpointsG}[1]{\foreach \ovpoint in {(2.01430322,0.37709732),(1.47823678,0.31401669),(1.75852335,0.55577321),(1.77241261,0.16873224),(1.54155965,0.50651171),(1.91632990,0.56636340),(1.74815062,0.37398346),(1.63839718,0.26845789),(1.93078312,0.45800964),(2.07923327,0.48383064),(1.62098871,0.38170331),(2.13595080,0.37756953),(1.88954996,0.21450576),(1.86481308,0.32118597),(1.58157738,0.18211319),(1.97952181,0.26183784),(1.65316509,0.55871013),(1.80520875,0.46320037),(1.96720037,0.17506901),(1.49946532,0.41479547),(1.61955741,0.45875573),(2.05764730,0.42433788),(1.74742427,0.25117803),(1.90000000,1.04226163)}\fill[#1] \ovpoint circle (.033);}
  \newcommand{\ovpointsH}[1]{\foreach \ovpoint in {(-1.43725787,-1.88885636),(-1.44734892,-1.29883427),(-1.85211721,-1.50045329),(-1.08187196,-1.81560961),(-1.28455233,-1.56594529),(-1.64830806,-1.69616589),(-1.8122922,-1.9121895),(-1.47062753,-2.07721413),(-1.48631785,-1.55280545),(-1.10148946,-1.444491),(-1.24635777,-2.01830127),(-1.64218856,-1.40810459),(-1.22535288,-1.80902558),(-1.31944954,-1.39086015),(-1.038709,-1.65631726),(-1.84933554,-1.74148827),(-1.59490726,-2.05276892),(-1.56771636,-1.3100432),(-1.52116179,-1.77219534),(-1.39704228,-1.68290322),(-1.20298766,-1.69190485),(-1.71590008,-1.85046348),(-1.84367579,-1.62276079),(-1.66849885,-1.56414919),(-1.23097887,-1.91061511),(-1.79355437,-1.415534),(-1.48,-2.25)}\fill[#1] \ovpoint circle (.033);}
  \newcommand{\ovpointsI}[1]{\foreach \ovpoint in {(2.27852716,-0.39458491),(1.7421144,-0.73444759),(1.72365473,-0.27928056),(2.13302851,-0.74277059),(1.9761388,-0.53925659),(1.59113831,-0.49033244),(2.07198617,-0.24574684),(2.28051802,-0.62050549),(2.0646899,-0.40893067),(1.89633324,-0.82348503),(1.8712074,-0.39961345),(1.90678013,-0.25949005),(1.81868712,-0.57310519),(1.62373179,-0.65220144),(2.1756595,-0.52930593),(1.72219226,-0.40145415),(1.86757408,-0.65571856),(2.25332293,-0.75755255),(2.04939642,-0.83582028),(2.36028059,-0.47690257),(2.18861015,-0.66541331),(2.15982612,-0.34285942),(2.04786897,-0.63647797),(2.32698958,-0.69406251),(2.0784087,-0.52812623),(2.37508519,-0.56669136),(1.82726314,-0.26439809),(1.98898667,-0.24703734),(1.6,-1.18442888)}\fill[#1] \ovpoint circle (.033);}
  \newcommand{\ovpointsJ}[1]{\foreach \ovpoint in {(2.01564172,0.0246542),(2.38675431,0.07201284),(2.20878214,0.0578344),(2.11604208,0.1081346),(2.25839672,0.13210619),(2.32628289,-0.00594054),(2.11019734,-0.0162293),(2.24537632,-0.01870945),(2.05252649,0.09613705),(2.48,0.05)}\fill[#1] \ovpoint circle (.033);}
  \newcommand{\ovpointsK}[1]{\foreach \ovpoint in {(-2.08437335,-0.08259643),(-2.28017564,0.06354226),(-2.25781973,-0.1490951),(-2.08316937,0.11127234),(-2.04459724,-0.23485238),(-1.92211765,-0.04249952),(-2.36170057,-0.07383744),(-1.95916363,0.06971853),(-1.96530109,-0.16219536),(-2.22753078,-0.24665482),(-2.14609244,0.00638752),(-2.1979585,0.14081041),(-2.42,-0.05)}\fill[#1] \ovpoint circle (.033);}
\newcommand{\ovvoronoiedges}{%
  \draw[black!35,dashed,line width=.4pt]
    (-0.37840909,2.40000000) -- (-0.27041284,0.02408257)
    (-1.87229730,1.04594595) -- (-1.94000000,2.40000000)
    (-0.94348739,-0.34726891) -- (-1.87229730,1.04594595)
    (-0.27041284,0.02408257) -- (-0.94348739,-0.34726891)
    (0.76223404,-0.18244681) -- (-0.27041284,0.02408257)
    (1.33611111,2.40000000) -- (0.76223404,-0.18244681)
    (0.81898340,-0.26047718) -- (1.13783784,-2.62000000)
    (0.76223404,-0.18244681) -- (0.81898340,-0.26047718)
    (-1.07711765,-0.67689020) -- (-0.94348739,-0.34726891)
    (0.40491525,-2.62000000) -- (-1.07711765,-0.67689020)
    (-2.96096300,-0.67777476) -- (-3.56000000,-0.69000000)
    (-1.87229730,1.04594595) -- (-2.96096300,-0.67777476)
    (2.23425743,0.73410891) -- (1.46538462,2.40000000)
    (3.80000000,-0.71626316) -- (2.23425743,0.73410891)
    (-2.10490640,-1.09423472) -- (-1.91054140,-2.62000000)
    (-2.96096300,-0.67777476) -- (-2.10490640,-1.09423472)
    (1.53021277,-0.11074468) -- (0.81898340,-0.26047718)
    (2.23425743,0.73410891) -- (1.53021277,-0.11074468)
    (-2.10490640,-1.09423472) -- (-1.07711765,-0.67689020)
    (1.53021277,-0.11074468) -- (3.80000000,-0.94300000)
  ;}

  \resizebox{.97\linewidth}{!}{%
  \begin{tikzpicture}[x=1.1cm,y=1.1cm,font=\small,
      weightlabel/.style={font=\scriptsize,text=black!65,fill=none,inner sep=1pt},
      every node/.style={inner sep=2pt}]
    \begin{scope}
      \clip (-3.56,-2.62) rectangle (3.80,2.40);
      \ovvoronoiedges
    \end{scope}
    \foreach \x/\y/\r/\ballcolor in {
      -.85/.65/.65/separatorinside,.25/.70/.55/separatorinside,-.05/-.80/.55/separatorinside,
      -3.10/.55/.50/separatoroutside,3.10/1.00/.55/separatoroutside,-3.05/-1.90/.50/separatoroutside,
      1.80/.40/.65/separatorcutting,-1.48/-1.70/.55/separatorcutting,2.00/-.55/.75/separatorcutting,
      2.22/.05/.26/separatorcutting,-2.15/-.05/.27/separatorcutting}{%
      \pgfmathsetmacro{\shiftedx}{\x + (\x > 1.5 ? -.2 : (\x < -1 ? .25 : 0))}
      \fill[\ballcolor,opacity=.08] (\shiftedx,\y) circle[radius=\r];
      \draw[\ballcolor,line width=.85pt] (\shiftedx,\y) circle[radius=\r];
    }
    \begin{scope}[shift={(0.000000,0)}]\ovpointsA{separatorinside}\end{scope}
    \begin{scope}[shift={(0.000000,0)}]\ovpointsB{separatorinside}\end{scope}
    \begin{scope}[shift={(0.000000,0)}]\ovpointsC{separatorinside}\end{scope}
    \begin{scope}[shift={(0.250000,0)}]\ovpointsD{separatoroutside}\end{scope}
    \begin{scope}[shift={(-0.200000,0)}]\ovpointsE{separatoroutside}\end{scope}
    \begin{scope}[shift={(0.250000,0)}]\ovpointsF{separatoroutside}\end{scope}
    \begin{scope}[shift={(-0.200000,0)}]\ovpointsG{separatorcutting}\end{scope}
    \begin{scope}[shift={(0.250000,0)}]\ovpointsH{separatorcutting}\end{scope}
    \begin{scope}[shift={(-0.200000,0)}]\ovpointsI{separatorcutting}\end{scope}
    \begin{scope}[shift={(-0.200000,0)}]\ovpointsJ{separatorcutting}\end{scope}
    \begin{scope}[shift={(0.250000,0)}]\ovpointsK{separatorcutting}\end{scope}

    \foreach \x/\y in {
      -.85/.65,.25/.70,-.05/-.80,-3.10/.55,3.10/1.00,-3.05/-1.90,
      1.80/.40,-1.48/-1.70,2.00/-.55,2.22/.05,-2.15/-.05}{%
      \pgfmathsetmacro{\shiftedx}{\x + (\x > 1.5 ? -.2 : (\x < -1 ? .25 : 0))}
      \begin{scope}[shift={(\shiftedx,\y)}]
        \draw[black,fill=white,line width=.45pt] (0,.052)--(.052,0)--(0,-.052)--(-.052,0)--cycle;
      \end{scope}
    }
    \foreach \x/\y/\w in {
      -.85/1.47/14,.25/1.43/17,0/-1.50/13,
      -2.85/1.22/16,2.9/1.74/18,-2.8/-2.57/15,
      1.40/1.23/24,-1.23/-2.42/27,1.8/-1.47/29,2.45/.08/10,-2.42/-.05/13}
      \node[weightlabel] at (\x,\y) {$\w$};

    \draw[black,line width=1.1pt] (0,0) circle[radius=2.05];
    \node[anchor=south] at (-.60,2.55) {sphere separator};
    \draw[black!70,line width=.5pt] (-.58,2.50)--(104:2.05);

    \foreach \y/\ballcolor/\part/\description in {
      1.55/separatorinside/{inside balls}/{weight $44$},
      .35/separatoroutside/{outside balls}/{weight $49$},
      -.85/separatorcutting/{cutting balls}/{5 balls}}{%
      \filldraw[draw=\ballcolor,fill=\ballcolor!10,line width=.85pt] (4.13,\y) circle[radius=.12];
      \node[anchor=west,text=\ballcolor] at (4.40,\y) {\part};
      \node[anchor=west] at (4.40,\y-.42) {\description};
    }
    \node[anchor=west] at (2.60,-1.95) {total weight $=196$};
    \node[anchor=west] at (2.60,-2.50) {balance bound $=\frac{3}{4}\cdot196=147$};
  \end{tikzpicture}%
  }
  \endgroup
  
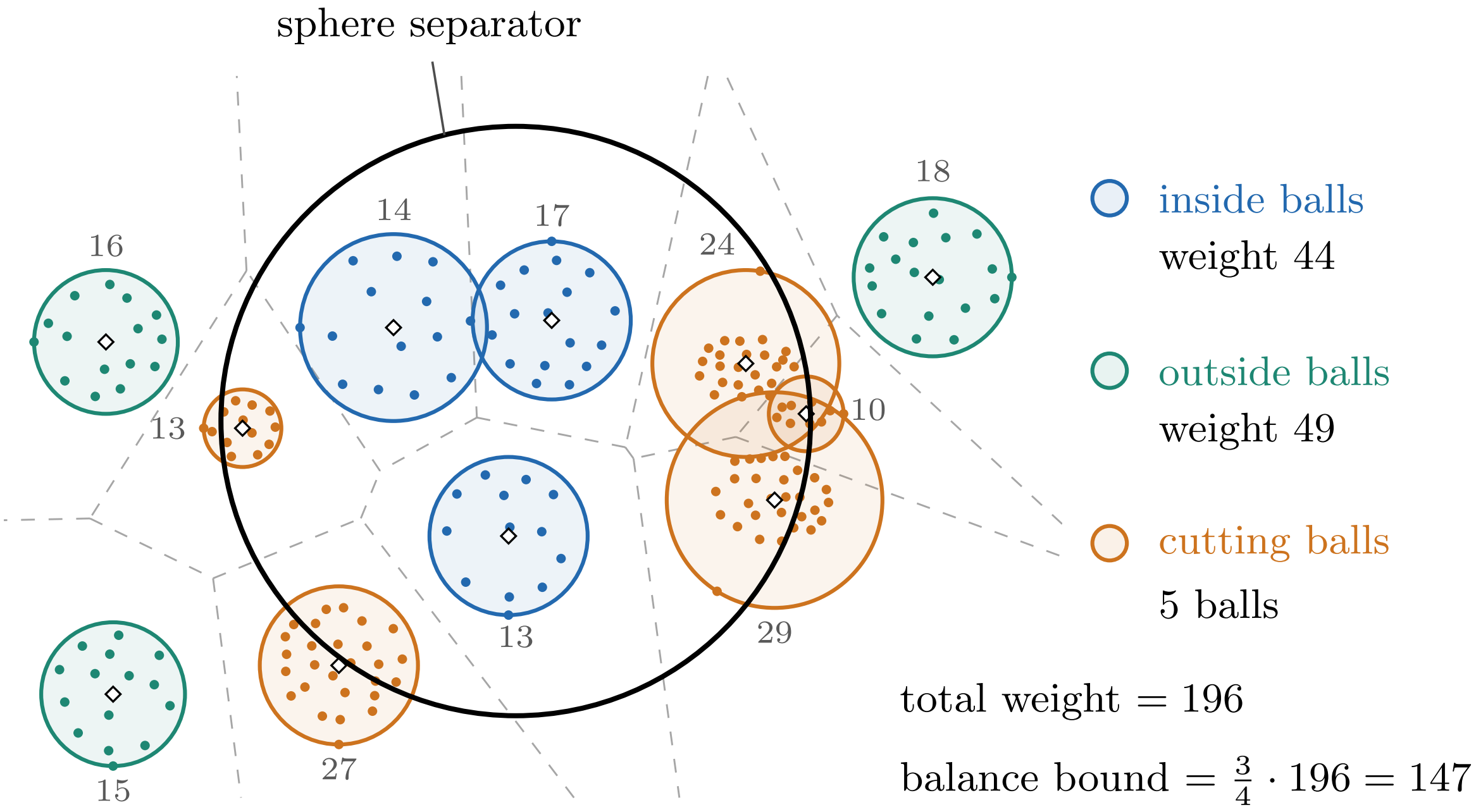
\captionof{figure}{Weighted sphere separator.
  Solid dots represent input points, hollow diamonds represent the optimal centers, and gray dashed lines show Voronoi boundaries.
  Each full cluster ball is labeled with its weight.
  Blue and green balls lie wholly inside and outside the separator, respectively; orange balls are cutting balls.}
  \label{fig:weighted-sep}
\end{minipage}
\end{center}

Observe that the sublinear size of each representation allows H\"older's inequality to bound the total size using both the number of cutting balls and the total number of points in their clusters.
Substituting the weighted separator's bound on the number of cutting balls then transfers part of the dependence on $n$ to the ply $p$.
Indeed, for compact representations of sublinear size $\logO_{d}\paren{n_{i}^{\alpha}}$, where $\alpha=(d-1)/(d+1)$, H\"older's inequality gives
\begin{equation*}
  \begin{aligned}
    \logO_{d}\paren[\Big]{\sum\nolimits_{i}n_{i}^{\alpha}}
    \le{}\logO_{d}\paren[\Big]{
      \paren{\sum\nolimits_{i}1}^{1-\alpha}
      \paren{\sum\nolimits_{i}n_{i}}^{\alpha}
    }
    \le{}\logO_{d}\paren[\Big]{
      \paren{p^{\frac{1}{d}}n^{1-\frac{1}{d}}}^{1-\alpha}n^{\alpha}
    }
    ={}\logO_{d}\paren{
      p^{\frac{2}{d(d+1)}}n^{1-\frac{2}{d(d+1)}}
    }.
  \end{aligned}
\end{equation*}
Here all sums range over the clusters whose balls are cut by the separator.
Thus, a sublinear ply $p$ gives a sublinear total representation size and a subexponential enumeration time.

\paragraph*{Introducing representation charges.}

A sharp-eyed reader may notice that the number of cutting balls is only an intermediate quantity in our analysis: what controls the enumeration time is the total representation size of their clusters.
This suggests using representation sizes as a second set of weights, called \emph{representation charges}, while retaining cluster sizes as the first set of weights for balancing.
We therefore introduce the following biweighted sphere separator theorem.
\begin{theorem}[{\ifshort Informal\else Informal version of \Cref{thm:bisep}\fi}]
  Let $n_{i} \in \mathbb{N}$ and $c_{i}\in\mathbb{R}_{\ge0}$ denote the weight and representation charge of $B_{i}$, respectively.
  The total weight is $\sum_{i=1}^{t}n_{i}=n$.
  There is a sphere such that the balls lying wholly inside and wholly outside it each carry at most $\frac{d+1}{d+2}n$, while the cutting balls have total charge at most
  \begin{equation*}
    32d^{2}p^{\frac{1}{d}}\paren[\Big]{\sum_{i=1}^{t}c_{i}^{\frac{d}{d-1}}}^{\frac{d-1}{d}}
    =\bigO_{d}\paren[\Big]{p^{\frac{1}{d}}\paren[\Big]{\sum_{i=1}^{t}c_{i}^{\frac{d}{d-1}}}^{\frac{d-1}{d}}}.
  \end{equation*}
\end{theorem}
We will use this theorem to obtain a sharper bound on the enumeration time in our divide-and-conquer algorithm.

\input{Figures/fig-overview-biweighted-separator}

\paragraph*{Bounding the cutting charge.}

One may wonder why the bound on the total charge of the cutting balls is completely independent of the balance weights.
Here we exploit another advantage of sphere separators: instead of choosing a discrete set of cells in the Voronoi adjacency graph, we have a continuous choice of the sphere's radius.
Our construction preserves balance over a short interval of radii, thus by further averaging over this interval and applying H\"older's inequality, we can bound the total charge of the cutting balls.

We first recall a covering argument for the weighted separator.
Place each ball's weight at its center and consider a minimum-radius ball containing at least $\frac{1}{d+2}n$ weight.
We can further enlarge this ball by a small fixed factor depending only on $d$ while ensuring that the enlarged ball can be covered by $d+1$ balls of strictly smaller radius than the original ball.
By minimality, each covering ball contains less than $\frac{1}{d+2}n$, so the enlarged ball contains at most $\frac{d+1}{d+2}n$ weight.
Every concentric sphere with radius between the original and enlarged radii therefore satisfies both balance bounds for the balls lying wholly inside and wholly outside it.

We then bound the expected total charge of the cutting balls instead of their expected number.
Choose $R$ uniformly from this interval.
Clearly, the cutting probability $P_{i}$ of each ball $B_{i}$ intersecting the annulus swept out by these spheres has an upper bound proportional to its radius.
For the volume estimate, we cap these radii at the original minimum radius and place each resulting ball inside its original ball so that it still meets the annulus.
The resulting balls remain $p$-ply and lie in a common ball of comparable radius.
We compare their total volume with that of the containing ball and combine this estimate with the probability bound to obtain $\sum_{i=1}^{t}P_{i}^{d}=\bigO_{d}\paren{p}$.
For nonnegative charges $c_{i}$, which measure compact representation sizes in our application, we sum the charges $c_{i}$ over the balls $B_{i}$ cut by the random sphere $\Sigma$.
Linearity of expectation and H\"older's inequality give the following bound on the expected value of this sum:
\begin{equation*}
  \begin{aligned}
    \mathbb{E}\bracket[\big]{\sum\nolimits_{i} c_{i}}
    = \sum\nolimits_{i=1}^{t}c_{i}P_{i}
    \le{}\paren[\Big]{\sum\nolimits_{i=1}^{t}P_{i}^{d}}^{\frac{1}{d}}
      \paren[\Big]{\sum\nolimits_{i=1}^{t}c_{i}^{\frac{d}{d-1}}}^{\frac{d-1}{d}} 
    ={}\bigO_{d}\paren[\Big]{
      p^{\frac{1}{d}}
      \paren[\Big]{\sum\nolimits_{i=1}^{t}c_{i}^{\frac{d}{d-1}}}^{\frac{d-1}{d}}
    }.
  \end{aligned}
\end{equation*}
This gives the desired bound on the total charge of the cutting balls.

Finally, for compact representations of sublinear size $\logO_{d}\paren{n_{i}^{\alpha}}$, where $\alpha=(d-1)/(d+1)$, a similar analysis using H\"older's inequality bounds the total representation size of the cutting clusters by
\begin{equation*}
  \begin{aligned}
    \logO_{d}\paren[\Big]{\sum\nolimits_{i}n_{i}^{\alpha}}
    \le{}\logO_{d}\paren[\Big]{
      p^{\frac{1}{d}}
      \paren[\Big]{\sum_{i=1}^{t}n_{i}^{\frac{\alpha d}{d-1}}}^{\frac{d-1}{d}}
    }
    \le{}&\logO_{d}\paren[\Big]{
      p^{\frac{1}{d}}
      \paren[\Big]{\sum_{i=1}^{t}n_{i}}^{\frac{d-1}{d}}
    }
    ={}\logO_{d}\paren{p^{\frac{1}{d}}n^{1-\frac{1}{d}}},
  \end{aligned}
\end{equation*}
where the second inequality uses the fact that $\alpha d/(d-1) < 1$ and thus $n_{i}^{\alpha d/(d-1)} \le n_{i}$.
This provides a sharper bound, with a larger exponent on $p$ and a smaller exponent on $n$.
In the next subsection, we establish a sublinear bound on the ply of the full cluster balls, which gives a sublinear bound on the total representation size of the cutting clusters and thus a subexponential enumeration time.


\subsection{Overlap of optimal cluster balls}

The only remaining challenge is that the runtime of enumeration of the candidate families of cutting clusters depends on the ply $p$ of the balls, so we need to control the maximum overlap cluster balls. 
The trivial bound $p \leq n$ gives only a linear upper bound on the number of intersecting balls.
We instead prove a sublinear bound on $p$ in the number of points in one cluster. 

So why is the ply small? A single far-away point makes the ball of a cluster huge, so intuitively one point could easily sit inside a large number of balls. 
The reason this does not happen for an optimal clustering is that overlapping balls are expensive. 
If many balls overlap, we can find a cheaper clustering, which is a contradiction to optimality. 
The main idea is similar to how we bound the number of outliers in the compact representation; compare the cost of deleting one center to the saving of reopening a new one.

\paragraph*{Finding nearby centers.}

Suppose many full cluster balls contain a point $\vect{z} \in \mathbb{R}^{d}$.
Intuitively, those of similar radii must have their centers crowded around $\vect{z}$.
We therefore consider the balls with radii between $R$ and $2R$, whose centers all lie within distance $2R$ of $\vect{z}$, so that they are contained in a ball of radius $4R$ centered at $\vect{z}$.
Let $p$ denote the number of these balls, the overlap at $\vect{z}$ within this radius range.
Besides each ball $B_{i}$ contains a point $\vect{x}_{i}$ at distance at least $R$ from its center by definition.
Assume that all centers are pairwise at distance more than $\delta$ apart. 
We construct $d$-dimensional cones within the Voronoi cells, each with base radius $\delta/2$, height at least $R$, and apex at the corresponding farthest cluster point $\vect{x}_{i}$.
The cones have pairwise disjoint interiors and total volume $\Omega_{d}\paren{pR\delta^{d-1}}$, and all lie in $\ball{\vect{z}}{4R}$, whose volume is $\bigO_{d}\paren{R^{d}}$.
It follows that $\Omega_{d}\paren{pR\delta^{d-1}}=\bigO_{d}\paren{R^{d}}$.
As a result, there must be two centers at distance $\bigO_{d}\paren{Rp^{-1/(d-1)}}$, and greater overlap guarantees a closer pair.

The nearby pair allows us to merge the two clusters at a small additional cost and open a new center elsewhere.
Comparing this cost with the saving from the new center gives an optimality inequality for bounding the overlap.

\begin{center}
\begin{minipage}{\linewidth}
  \centering
  \captionsetup{type=figure}
  \begingroup
  \input{Figures/fig-overlap-example-data}
  \begin{subfigure}[t]{0.48\linewidth}
    \centering
    \resizebox{!}{6.6cm}{%
  \begin{tikzpicture}[
    x=1.15cm,
    y=1.15cm,
    voronoi/.style={gray!65,dashed,thin},
    cone/.style={fill=blue!5,draw=blue!40,line width=.6pt},
    axis/.style={densely dashed,blue!40,thin},
    point/.style={circle,fill=black,inner sep=1.8pt},
    site/.style={diamond,draw=black,fill=white,inner sep=1.8pt,line width=.6pt},
    radiusmark/.style={-{Latex[length=1.7mm]},thin},
    every node/.style={font=\large}
  ]
    \path[use as bounding box] (-4.18,-4.18) rectangle (4.18,4.18);
    \OverlapExampleCoordinates
    \coordinate (muLabel3) at ($(mu3)+(-.80,-.05)$);
    \coordinate (muLabel4) at ($(mu4)+(0,-.75)$);
    \coordinate (muLabel5) at ($(mu5)+(-.20,.75)$);
    \coordinate (muLabel6) at ($(mu6)+(-.25,-.75)$);

    \foreach \idx/\angle/\rad/\dir/\len in \NearbySitesData {
      \coordinate (mu\idx) at (\angle:\rad);
      \coordinate (x\idx) at ($(mu\idx)+(\dir:\len)$);
      \pgfmathsetmacro{\normalangle}{\dir+90}
      \pgfmathsetmacro{\oppositeangle}{\dir-90}
      \coordinate (baseA\idx) at
        ($(mu\idx)+(\normalangle:0.48)$);
      \coordinate (baseB\idx) at
        ($(mu\idx)+(\oppositeangle:0.48)$);
    }

    \begin{scope}
      \clip (z) circle[radius=4];
      \OverlapExampleVoronoiEdges
    \end{scope}

    \draw[densely dashed,black!55]
      (z) circle[radius=2];

    \foreach \idx in {1,...,6} {
      \path[cone]
        (baseA\idx) -- (x\idx) -- (baseB\idx) -- cycle;
      \draw[axis]
        (mu\idx) -- (x\idx);
    }

    \draw[thick] (z) circle[radius=4];

    \draw[radiusmark] (z) -- (90:4)
      node[pos=.83,right,inner sep=1pt] {$4R$};
    \draw[radiusmark] (z) -- (160:2)
      node[
        pos=0.73,
        above,
        sloped,
        inner sep=1pt
      ] {$2R$};

    \foreach \idx in {1,...,6} {
      \foreach \s in {0,...,7} {
        \fill[ExampleCluster\idx!75!black] (p\idx-\s) circle[radius=1.7pt];
      }
    }

    \foreach \idx/\angle/\rad/\dir/\len in \NearbySitesData {
      \node[site,draw=ExampleCluster\idx] at (mu\idx) {};
      \fill[ExampleCluster\idx!75!black] (x\idx) circle[radius=2pt];
      \node[text=ExampleCluster\idx,inner sep=1pt]
        at (muLabel\idx) {$\vect{\mu}_{\idx}$};
      \ifnum\idx=1
        \node[text=ExampleCluster\idx,anchor=north west] at ($(x1)+(.12,-.10)$) {$\vect{x}_{1}$};
      \else\ifnum\idx=2
        \node[text=ExampleCluster\idx,anchor=south west] at ($(x2)+(.08,.10)$) {$\vect{x}_{2}$};
      \else
        \node[text=ExampleCluster\idx,inner sep=1pt] at ($(x\idx)+(\dir:.34)$) {$\vect{x}_{\idx}$};
      \fi\fi
    }

    \node[point,label=below right:{$\vect{z}$}] at (z) {};
  \end{tikzpicture}
    }
    \caption{Cone packing to show two nearby centers}
  \end{subfigure}\hfill
  \begin{subfigure}[t]{0.48\linewidth}
    \centering
    \def\ExampleAfter{1}
    \resizebox{!}{6.6cm}{%
\begin{tikzpicture}[
  x=1.15cm,y=1.15cm,
  voronoi/.style={gray!65,dashed,thin},
  originalball/.style={draw=black!20,line width=.45pt},
  center/.style={diamond,fill=white,inner sep=1.9pt,line width=.7pt},
  every node/.style={font=\large,inner sep=1pt}
]
  \path[use as bounding box] (-4.18,-4.18) rectangle (4.18,4.18);
  \OverlapExampleCoordinates
    \begin{scope}
      \clip (z) circle[radius=4];
      \OverlapExampleVoronoiEdges
    \end{scope}

  \foreach \idx/\angle/\rad/\dir/\len in \NearbySitesData {
    \draw[originalball] (mu\idx) circle[radius=\len];
  }
  \foreach \s in {0,...,7} {
    \draw[ExampleCluster1,densely dotted,line width=.8pt]
      (p6-\s) -- (mu1);
  }
  \draw[ExampleCluster1,densely dotted,line width=.8pt] (x6) -- (mu1);

  \foreach \idx/\angle/\rad/\dir/\len in \NearbySitesData {
    \edef\pointcolor{ExampleCluster\idx}
    \ifnum\ExampleAfter=1
      \ifnum\idx=6 \def\pointcolor{ExampleCluster1}\fi
    \fi
    \foreach \s in {0,...,7} {
      \fill[\pointcolor!75!black] (p\idx-\s) circle[radius=1.7pt];
    }
    \ifnum\ExampleAfter=1
      \ifnum\idx<3 \def\pointcolor{ExampleNewCenter}\fi
    \fi
    \fill[\pointcolor!75!black] (x\idx) circle[radius=2.0pt];
    \ifnum\idx=1
      \node[text=\pointcolor,anchor=north west] at ($(x1)+(.12,-.10)$) {$\vect{x}_{1}$};
    \else\ifnum\idx=2
      \node[text=\pointcolor,anchor=south west] at ($(x2)+(.08,.10)$) {$\vect{x}_{2}$};
    \else
      \node[text=\pointcolor] at ($(x\idx)+(\dir:.34)$) {$\vect{x}_{\idx}$};
    \fi\fi

    \ifnum\ExampleAfter=1
      \ifnum\idx=6\else
        \node[center,draw=ExampleCluster\idx] at (mu\idx) {};
        \node[text=ExampleCluster\idx] at (muLabel\idx) {$\vect{\mu}_{\idx}$};
      \fi
    \else
      \node[center,draw=ExampleCluster\idx] at (mu\idx) {};
      \node[text=ExampleCluster\idx] at (muLabel\idx) {$\vect{\mu}_{\idx}$};
    \fi
  }
  \ifnum\ExampleAfter=1
    \draw[ExampleNewCenter,dashed,line width=.9pt,-{Latex[length=2mm]},shorten >=3pt]
      (mu6) to[out=-5,in=-45,looseness=1.15] (y);
    \node[center,draw=ExampleCluster6!65,dashed] at (mu6) {};
    \node[text=ExampleCluster6!80!black]
      at (muLabel6) {$\vect{\mu}_{6}$};
    \draw[ExampleNewCenter,densely dashed,line width=.8pt]
      (y) circle[radius=.5];
    \draw[ExampleNewCenter,thin] (y) -- ++(140:.5)
      node[pos=.90,above left] {$R/2$};
    \draw[ExampleNewCenter,densely dotted,line width=.8pt] (x1) -- (y) -- (x2);
    \node[center,draw=ExampleNewCenter] at (y) {};
    \node[text=ExampleNewCenter,anchor=north east] at ($(y)+(-.10,-.14)$) {$\vect{y}$};
  \else
    \draw[ExampleCluster1,densely dotted,line width=.8pt] (mu1) -- (x1);
    \draw[ExampleCluster2,densely dotted,line width=.8pt] (mu2) -- (x2);
  \fi
  \fill[black] (z) circle[radius=1.3pt];
  \node[anchor=north east] at ($(z)+(-.06,-.06)$) {$\vect{z}$};
\end{tikzpicture}
    }
    \caption{Exchange nearby center to cover far away points}
  \end{subfigure}
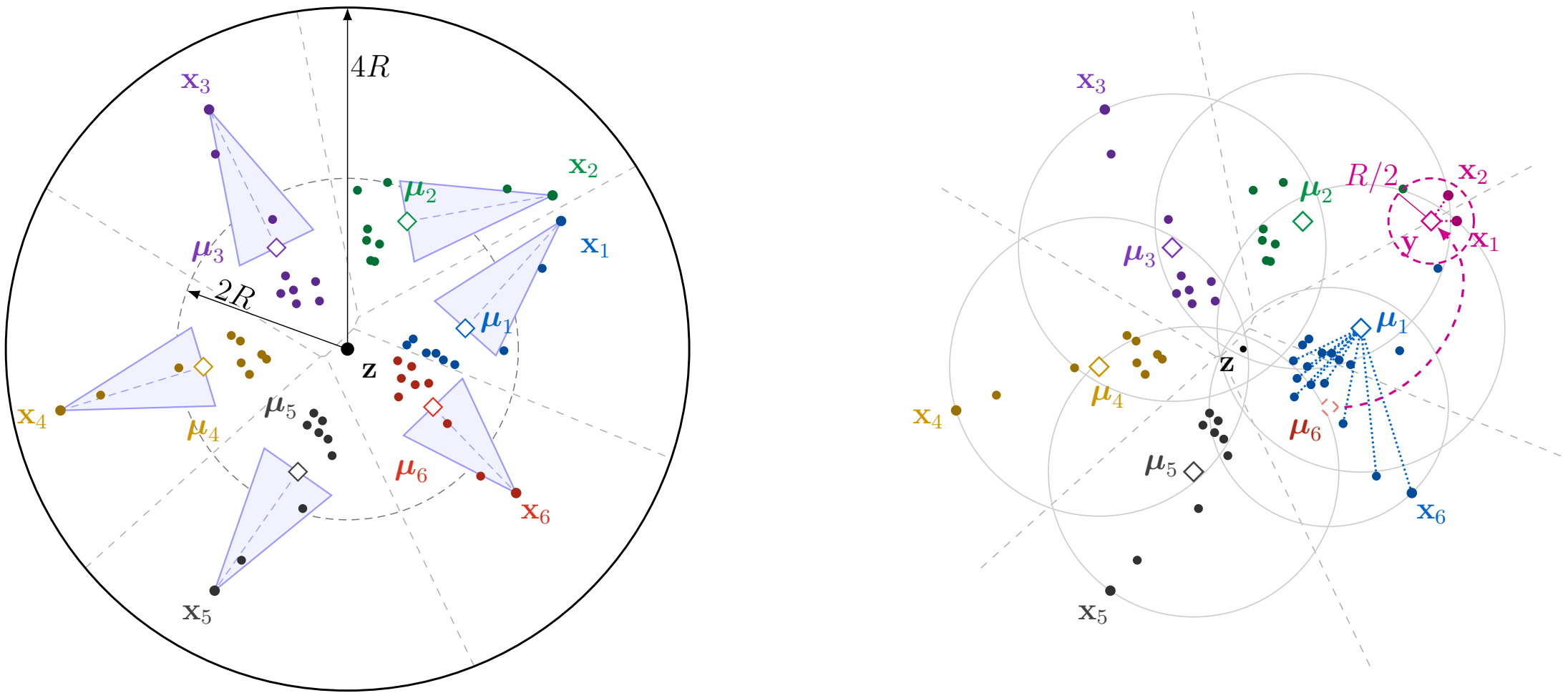
  \caption{Cone packing and center exchange.
  Colored dots represent cluster points, hollow diamonds represent centers, and the point $\vect{z}$ is contained in the overlap of the $6$ full cluster balls.
  Gray dashed lines show the original Voronoi boundaries.
  In (a), the packing argument shows that two centers $\mu_{1}$ and $\mu_{6}$ lie close.
  The cones have apices at the farthest points $\vect{x}_{i}$, and thus height at least $R$.
  All cones lie both in their respective Voronoi cell and in $\ball{\vect{z}}{4R}$.
  In (b), the reassignment of points and movement of centers is shown.
  The points of $C_{6}$ are reassigned to $\vect{\mu}_{1}$, and the center at $\vect{\mu}_{6}$ is moved to $\vect{y}$ to serve the highlighted farthest points within $\ball{\vect{y}}{R/2}$.
  The dotted lines show point reassignments, and the dashed arrow shows the center movement.}
  \label{fig:overlap-overview}
  \endgroup
\end{minipage}
\end{center}

\paragraph*{Bounding the overlap.}

Next, we use a center merging argument to show that the number of overlapping balls is sublinear in $n$.
Since the two centers are close, we can reassign all points of one cluster to the other center at an additional cost of $\bigO_{d}\paren{nR^{2}p^{-\frac{2}{d-1}}}$.
This leaves a spare center.
All the points $\vect{x}_{i}$, that were farthest away from their respective center, fit within the ball with radius $4R$ and center at $\vect{z}$. 
If we cover this ball by $\bigO_{d}\paren{1}$ balls of radius $R/2$, then by the pigeonhole principle at least one of them contains $\Omega_{d}\paren{p}$ of the farthest points. 
Opening a new center at the center of this ball and reassigning all these points to it saves $\Omega_{d}\paren{R^{2}p}$. 
By optimality the cost of deleting the first center must be larger than the saving from opening the new one; $\Omega_{d}\paren{R^{2}p} \leq \bigO_{d}\paren{nR^{2}p^{-2/(d-1)}}$, which gives us the bound $\bigO_{d}\paren{n^{(d-1)/(d+1)}}$. 

This bounds the overlap only for radii between $R$ and $2R$, but we only need to consider $\bigO\paren{\log n}$ such radii scales.
Thus, apart from the smallest ball, only $\bigO\paren{\log n}$ radius scales are needed, adding only a logarithmic factor to the overlap bound.

\begin{lemma}[{\ifshort Informal\else Informal corollary of \Cref{lem:ply}\fi}]
  For $n\ge2$, the full cluster balls form a $p$-ply family with $p=\bigO_{d}\paren{n^{(d-1)/(d+1)}\log n}$.
\end{lemma}

\subsection{The algorithm and its generalization}

We now combine the preceding geometric tools into a subexponential-time divide-and-conquer algorithm for \kmeans.
We further show how to improve the running time by grouping clusters into bins on a logarithmic size scale and discuss the extension to \kzclustering.

\paragraph*{Combining the geometric tools.}

The overlap bound gives $p=\logO_{d}\paren{n^{(d-1)/(d+1)}}$ for the full cluster balls.
Substituting this into the biweighted sphere separator bound from the second subsection bounds the total representation size of the cutting clusters by $\logO_{d}\paren{n^{1-2/(d(d+1))}}$.
A halfspace is specified by $d+1$ coefficients, and each input point gives a linear condition on them, yielding only $n^{\bigO_{d}(1)}$ distinct membership patterns in fixed dimension.
Each outlier is simply chosen from the $n$ input points.
Using the stated bound on the total representation size, we can therefore enumerate candidate families of disjoint cutting clusters in time
\begin{equation*}
  2^{\logO_{d}\paren[\big]{p^{\frac{1}{d}}n^{1-\frac{1}{d}}}}
  =2^{\logO_{d}\paren[\big]{n^{1-\frac{2}{d(d+1)}}}}.
\end{equation*}
At least one candidate is exactly the family of clusters whose full cluster balls are cut by a balanced sphere separator of an optimal solution.

After guessing these clusters, we still do not know how the separator divides the remaining points.
Adapting the enumeration approach of Inaba, Katoh, and Imai~\cite{IKI94}, we enumerate all partitions of the remaining points induced by balls.
In fixed dimension, there are only $n^{\bigO_{d}(1)}$ such partitions, and they can be enumerated in polynomial time.
For each candidate partition, let $X_{1}$ and $X_{2}$ be its two sides, and retain it only if each side contains at most $\frac{d+1}{d+2}n$ points.
We also enumerate their center budgets $k_{1}$ and $k_{2}$, so that together with the enumerated clusters they use at most $k$ centers, and recurse on $(X_{1},k_{1})$ and $(X_{2},k_{2})$.
Combining the recursive solutions with the means of the enumerated clusters gives a candidate solution, and we return one of minimum cost.
Writing $T\paren{n}$ for the maximum running time on an instance with at most $n$ points, we obtain
\begin{equation*}
  T\paren{n}\le2^{\logO_{d}\paren[\big]{n^{1-\frac{2}{d(d+1)}}}}\paren[\Big]{2T\paren[\Big]{\frac{d+1}{d+2}n}+n^{\bigO_{d}(1)}}.
\end{equation*}
Since the number of points decreases by a fixed factor in each recursive call, this gives $T\paren{n}=2^{\logO_{d}\paren{n^{1-2/(d(d+1))}}}$.

\paragraph*{A sharper bound by binning.}
To obtain a faster algorithm, we refine the bound on the total representation size of the cutting clusters.
The analysis above bounds the ply in terms of the total input size, even though the overlap bound depends on cluster size.
We instead group the optimal clusters into $\bigO\paren{\log n}$ bins by size scale, with cluster sizes within each bin differing by at most a factor of two.
For a fixed total number of points in a bin, larger size scales give larger charge and ply bounds but allow fewer clusters.
We exploit this tradeoff by using the same random balanced sphere from the second subsection and analyzing its cutting charge separately in each bin.
The smaller number of balls compensates for the larger charges and ply, cancelling the polynomial dependence on the size scale.
Summing the expected charges over the bins and applying H\"older's inequality gives a balanced sphere whose cutting clusters have total representation size $\logO_{d}\paren{n^{1-1/d}}$.
This tighter bound lets us enumerate fewer candidate cluster families in the same divide-and-conquer framework, giving a running time of $2^{\logO_{d}\paren{n^{1-1/d}}}$.

\paragraph*{Generalization to \kzclustering.}
Finally, the same framework extends to every fixed real $z\ge2$.
Raising distances to the power $z$ does not change which center is nearest, so the Voronoi geometry, sphere separator, and enumeration of candidate representations and partitions are unchanged.
The objective-dependent arguments are the compact representation in the first subsection and the overlap bound in the third.
In both arguments, we compare the additional cost of reassigning points with the saving from moving or reopening a center.
For general $z$, we use an optimal one-center solution in place of the mean.
The first derivative of the cluster cost vanishes at this center, so a second-order estimate bounds the cost increase from a small displacement.
At each scale, both sides of the cost comparison carry the same power of the radius, so this factor cancels and the cluster-size exponents remain unchanged, with constants depending on $d$ and $z$.
Assuming an oracle that returns an exact optimal center and cost for a single cluster, the resulting algorithm runs in $2^{\logO_{d,z}\paren{n^{1-1/d}}}$ time, counting each oracle call as one step.


  \section{Preliminaries}
  \label{sec:prelim}

    For a positive integer $n$, let $\bracket{n}=\set{1,2,\ldots,n}$.
    All logarithms are to base two.
    The notation $\bigO_{d}\paren{\cdot}$ allows the hidden constant to depend on $d$ while the notation $\logO_d\paren{\cdot}$ additionally suppresses factors polynomial in $\log n$.
    
    We state our algorithmic upper bounds in the real-RAM model.
    Addition, subtraction, multiplication, division, and comparisons are exact and take constant time.
    Running times in this model count these operations independently of the bit sizes of their operands.
    When discussing bit complexity, we assume that each input coordinate is a rational number represented in lowest terms as $a/b$, where $a\in\mathbb{Z}$, $b\in\mathbb{Z}_{>0}$, and $\max\set{\abs{a},b}\le H$ for an integer $H\ge2$.
    Each coordinate therefore has a binary encoding of length $\bigO\paren{\log H}$.
    
    \subsection{\kmeans and \kzclustering}
    
    The clustering input consists of a set $X\subseteq\mathbb{R}^d$ of $n$ distinct points and a positive integer $k$ specifying the center budget.
    The dimension $d\ge2$ is fixed, and $k$ is part of the input.
    We identify each point with its coordinate vector and use lowercase letters, such as $\vect{x}$, for points and uppercase letters, such as $X$, for sets of points.
    For $\vect{x},\vect{y}\in\mathbb{R}^d$, we write $\angles{\vect{x},\vect{y}}$ for their inner product and $\norm{\vect{x}-\vect{y}}$ for their Euclidean distance.
    For $n\ge2$, the aspect ratio of $X$ is the ratio of the largest to the smallest distance between distinct input points.
    The input may have arbitrary aspect ratio and coordinate magnitudes.
  
    For a nonempty finite set of centers $M\subseteq\mathbb{R}^{d}$, define the $(k, z)$-clustering cost of assigning $\vect{x}$ to its nearest center by
    \begin{equation*}
    \cost_{z}\paren{\vect{x},M}=\min_{\vect{\mu}\in M}\norm{\vect{x}-\vect{\mu}}^{z},
    \end{equation*}
    and we simply write $\cost\paren{\vect{x},M}=\cost_{2}\paren{\vect{x},M}$.
    Formally, we define the \kzclustering problems as follows. 

  \defproblema{\kzclustering}
    {A set of $n$ points $X\subseteq\mathbb{R}^{d}$, a positive integer $k$, and a real exponent $z\ge2$.}
    {Find at most $k$ centers $M\subseteq\mathbb{R}^{d}$ minimizing $\sum_{\vect{x}\in X}\cost_{z}\paren{\vect{x},M}$.}

  The problem with $z=2$ is called \kmeans.

  \defproblema{\kmeans}
    {A set of $n$ points $X\subseteq\mathbb{R}^{d}$ and a positive integer $k$.}
    {Find at most $k$ centers $M\subseteq\mathbb{R}^{d}$ minimizing $\sum_{\vect{x}\in X}\cost\paren{\vect{x},M}$.}
  
  For a nonempty finite set of centers $M$, assign each $\vect{x}\in X$ to any one center in $\arg\min_{\vect{\mu}\in M}\norm{\vect{x}-\vect{\mu}}$.
  The following lemma shows that these assignments are unique in an optimal solution whenever $1\le k<n$.
  The set of all points assigned to a center is its \emph{cluster}.
  For an optimal solution, we denote its clusters and their centers by $C_{i}$ and $\vect{\mu}^{*}_{i}$, respectively.
  
  \begin{lemma}[No ties]
    \label{lem:strict}
    If $1\le k<n$, an optimal clustering has exactly $k$ nonempty clusters with distinct centers.
    Every point $\vect{x}\in C_{i}$ satisfies $\norm{\vect{x}-\vect{\mu}^{*}_{i}}<\norm{\vect{x}-\vect{\mu}^{*}_{j}}$ for all $j\ne i$ and hence no point is tied between two centers.
  \end{lemma}
  \begin{proof}
    If fewer than $k$ centers have nonempty clusters, delete any centers with empty clusters and open a center at an input point with positive cost, which exists because $k<n$ and the input points are distinct.
    This strictly decreases the cost, so every optimal solution uses $k$ distinct centers and nonempty clusters.

    Suppose a point $\vect{x}\in C_{i}$ is tied between two centers.
    Since the centers are distinct, $\vect{x}\ne\vect{\mu}^{*}_{i}$ and $C_{i}$ therefore has to contain more points than just $\vect{x}$.
    Moving $\vect{x}$ to the other cluster preserves the total cost and leaves $C_{i}$ nonempty.
    By first-order optimality, the gradient of the original cluster's cost vanishes at $\vect{\mu}^{*}_{i}$.
    Removing $\vect{x}\ne\vect{\mu}^{*}_{i}$ leaves a nonzero gradient there, so moving the center slightly in the negative gradient direction strictly decreases the cost of these assignments.
    The nearest-center cost is no greater, contradicting optimality.
  \end{proof}

  For a nonempty cluster $C$, define its optimal center and one-cluster cost by
  \begin{equation*}
    \vect{\mu}_{z}\paren{C}= \arg\min_{\vect{y}\in\mathbb{R}^{d}}\sum_{\vect{x}\in C}\norm{\vect{x}-\vect{y}}^{z}
    \qquad
    \cost_{z}\paren{C}=\sum_{\vect{x}\in C}\norm{\vect{x}-\vect{\mu}_{z}\paren{C}}^{z}.
  \end{equation*}

  For \kmeans, $z = 2$, and the center of a cluster is its centroid.
  We simply write $\vect{\mu}\paren{C} = \vect{\mu}_{2}\paren{C}$ and $\cost\paren{C}=\cost_{2}\paren{C}$.



  Even for integer exponents $z>2$, an optimal one-center solution need not have rational coordinates on rational input~\cite[Section~1.5]{Lin2013}.
  Thus, computing an exact optimal center may require operations beyond the arithmetic and comparisons allowed in our real-RAM model.
  Following the use of single-cluster subroutines and optimization oracles in previous work~\cite{AwasthiBS12,GamlathHS18,EsfandiariKMVZ23}, we make the following oracle assumption for \kzclustering.

  \begin{assumption}[One-center oracle]
    \label{ass:base}
    We assume access to an oracle that, given a nonempty finite point set $C\subseteq\mathbb{R}^{d}$, solves \zclustering on $C$ exactly, returning an optimal center and the corresponding cost.
  \end{assumption}

  In particular, for \kmeans, the oracle can be implemented in linear time using arithmetic operations alone, by computing the centroid and the corresponding cost.

  \subsection{Voronoi diagrams and sphere separators}
  \label{sec:balls}

  For two sets $Y,Z\subseteq\mathbb{R}^{d}$, let $Y + Z = \set{\vect{y}+\vect{z}:\vect{y}\in Y,\vect{z}\in Z}$ denote their Minkowski sum. 
  Let $\delta Z = \set{\delta \vect{z}:\vect{z}\in Z}$ for $\delta \in\mathbb{R}$.
  
  Let $M\subseteq\mathbb{R}^{d}$ be a nonempty finite set of distinct centers.
  The \emph{Voronoi cell} of a center $\vect{\mu}\in M$ is
  \begin{equation*}
  \cell_{M}\paren{\vect{\mu}}=\set{\vect{x}\in\mathbb{R}^{d}:\norm{\vect{x}-\vect{\mu}}\le\norm{\vect{x}-\vect{\mu}'}\text{ for every }\vect{\mu}'\in M}.
  \end{equation*}
  The \emph{Voronoi diagram} induced by $M$ is the collection of these cells.
  For a fixed center set $M$, raising Euclidean distances to any power $z>2$ preserves all nearest-center comparisons and hence leaves the Voronoi diagram unchanged.
  Each cell is a closed convex polyhedron, possibly unbounded.
  The cells cover $\mathbb{R}^{d}$ and have pairwise disjoint interiors.

  For $\vect{y}\in\mathbb{R}^{d}$ and $R\ge0$, the \emph{closed Euclidean ball} centered at $\vect{y}$ with radius $R$ is $\ball{\vect{y}}{R}=\set{\vect{x}\in\mathbb{R}^{d}:\norm{\vect{x}-\vect{y}}\le R}$.
  In particular, we write $\BB_{d} = \ball{\vect{0}}{1}$ for the unit ball centered at the origin, so that $\ball{\vect{y}}{R}=\vect{y}+R\BB_{d}$.
  For $R>0$, its boundary is the \emph{sphere} $\set{\vect{x}\in\mathbb{R}^{d}:\norm{\vect{x}-\vect{y}}=R}$.
  The ball is a subset of the ambient space, whereas $X\cap\ball{\vect{y}}{R}$ is the set of input points it contains.

  For a positive integer $p$, a finite family $\cB$ of closed balls is \emph{$p$-ply} if every point of $\mathbb{R}^{d}$ belongs to at most $p$ balls of $\cB$.
  This definition counts membership on ball boundaries as well as in their interiors.

  For a fixed optimal clustering, let $n_{i}=\card{C_{i}}$, $R_{i}=\max_{\vect{x}\in C_{i}}\norm{\vect{x}-\vect{\mu}^{*}_{i}}$, and $B_{i}=\ball{\vect{\mu}^{*}_{i}}{R_{i}}$.
  We call $B_{i}$ the \emph{full cluster ball}; it is a geometric subset of $\mathbb{R}^{d}$.
  Its center is fixed at the optimal cluster center, so it may differ from a minimum enclosing ball with an unrestricted center.
  The cluster size $n_{i}$ counts the input points assigned to $\vect{\mu}^{*}_{i}$.
  We have $C_{i}\subseteq X\cap B_{i}$, but $B_{i}$ may also contain points assigned to other clusters, so $n_{i}$ need not equal $\card{X \cap B_{i}}$.
  For a family $\cB$ of balls, $\card{\cB}$ denotes the number of balls in the family.
  Figure~\ref{fig:balls} illustrates these definitions on a planar example.

\begin{figure}[h!]
  \centering
  \begingroup
  \definecolor{clusterone}{RGB}{35,105,175}
  \definecolor{clustertwo}{RGB}{205,115,30}
  \definecolor{clusterthree}{RGB}{30,135,115}
  \definecolor{overlapcolor}{RGB}{125,70,160}
  \begin{tikzpicture}[
    x=1.05cm,y=1.05cm,
    font=\small,
    clusterball/.style={line width=0.9pt,dashed},
    centerpoint/.style={rectangle,fill=white,minimum size=4.8pt,inner sep=0pt,line width=0.9pt},
    radiusline/.style={line width=0.75pt,-{Stealth[length=4pt,width=3pt]}}
  ]
    \coordinate (mu1) at (-2.6,0);
    \coordinate (mu2) at (0.6,0);
    \coordinate (mu3) at (4,0);
    \coordinate (far1) at (-2.6,1.8);
    \coordinate (far2) at (0.6,1.8);
    \coordinate (far3) at (4,0.975);

    \fill[clusterone!5] (-4.65,-2.38) rectangle (-1,2.95);
    \fill[clustertwo!5] (-1,-2.38) rectangle (2.3,2.95);
    \fill[clusterthree!5] (2.3,-2.38) rectangle (6.45,2.95);
    \draw[black!20,line width=0.4pt] (-4.65,-2.38) rectangle (6.45,2.95);
    \draw[black!45,densely dotted,line width=0.7pt] (-1,-2.38) -- (-1,2.95);
    \draw[black!45,densely dotted,line width=0.7pt] (2.3,-2.38) -- (2.3,2.95);
    \node[text=clusterone] at (-2.8,2.62) {$\cell_{M^{*}}\paren{\vect{\mu}^{*}_{1}}$};
    \node[text=clustertwo] at (0.65,2.62) {$\cell_{M^{*}}\paren{\vect{\mu}^{*}_{2}}$};
    \node[text=clusterthree] at (4.4,2.62) {$\cell_{M^{*}}\paren{\vect{\mu}^{*}_{3}}$};

    \fill[clusterone!10] (mu1) circle[radius=1.8];
    \fill[clustertwo!10] (mu2) circle[radius=1.8];
    \fill[clusterthree!12] (mu3) circle[radius=0.975];
    \begin{scope}
      \clip (mu1) circle[radius=1.8];
      \fill[overlapcolor!20] (mu2) circle[radius=1.8];
    \end{scope}
    \draw[clusterball,clusterone,dashed] (mu1) circle[radius=1.8];
    \draw[clusterball,clustertwo,dashed] (mu2) circle[radius=1.8];
    \draw[clusterball,clusterthree,dashed] (mu3) circle[radius=0.975];

    \draw[radiusline,clusterone] (mu1) -- (far1)
      node[midway,left=3pt] {$R_{1}$};
    \draw[radiusline,clustertwo] (mu2) -- (far2)
      node[midway,right=3pt] {$R_{2}$};
    \draw[radiusline,clusterthree] (mu3) -- (far3)
      node[pos=0.38,right=1pt,inner sep=0pt] {$R_{3}$};

    \foreach \x/\y in {-2.6/1.8,-3.0/-0.45,-2.8/-0.45,-2.4/-0.45,-2.2/-0.45}
      \fill[clusterone] (\x,\y) circle[radius=1.7pt];
    \foreach \x/\y in {0.6/1.8,0.2/-0.45,0.4/-0.45,0.8/-0.45,1.0/-0.45,-0.85/0,2.05/0}
      \fill[clustertwo] (\x,\y) circle[radius=1.7pt];
    \foreach \x/\y in {4/0.975,3.25/-0.4875,4.75/-0.4875}
      \fill[clusterthree] (\x,\y) circle[radius=1.7pt];

    \node[centerpoint,draw=clusterone] at (mu1) {};
    \node[centerpoint,draw=clustertwo] at (mu2) {};
    \node[centerpoint,draw=clusterthree] at (mu3) {};
    \node[text=clusterone,anchor=south east,xshift=-3pt,yshift=3pt] at (mu1) {$\vect{\mu}^{*}_{1}$};
    \node[text=clustertwo,anchor=south west,xshift=3pt,yshift=3pt] at (mu2) {$\vect{\mu}^{*}_{2}$};
    \node[text=clusterthree,anchor=north,yshift=-3pt] at (mu3) {$\vect{\mu}^{*}_{3}$};

    \node[text=clusterone,anchor=north] at (-2.6,-1.92)
      {$B_{1}=\ball{\vect{\mu}^{*}_{1}}{R_{1}}$};
    \node[text=clustertwo,anchor=north] at (0.6,-1.92)
      {$B_{2}=\ball{\vect{\mu}^{*}_{2}}{R_{2}}$};
    \node[text=clusterthree,anchor=north] at (4,-1.18)
      {$B_{3}=\ball{\vect{\mu}^{*}_{3}}{R_{3}}$};
    \node[text=clusterone] at (-2.6,-2.73) {$C_{1}:\ n_{1}=5$};
    \node[text=clustertwo] at (0.6,-2.73) {$C_{2}:\ n_{2}=7$};
    \node[text=clusterthree] at (4,-2.73) {$C_{3}:\ n_{3}=3$};
  \end{tikzpicture}
  \endgroup
  \caption{Full cluster balls for optimal clusters.
    Colored dots are the input points in $C_{i}$, and hollow squares mark their means $\vect{\mu}_{i}$.
    The shaded regions show a finite window of the Voronoi cells, and each segment of length $R_{i}$ reaches a farthest point of $C_{i}$.
    The dashed circles bound the full cluster balls $B_{i}$, which may extend beyond their Voronoi cells.
    The ball family is $2$-ply: $B_{1}\cap B_{2}\ne\varnothing$, while $B_{3}$ is disjoint from both, so the maximum number of balls containing a point is exactly $2$.}
  \label{fig:balls}
\end{figure}

  For a sphere $\Sigma=\set{\vect{x}\in\mathbb{R}^{d}:\norm{\vect{x}-\vect{y}}=R}$, its interior and exterior are, respectively,
  \begin{equation*}
    \Int\paren{\Sigma}=\set{\vect{x}\in\mathbb{R}^{d}:\norm{\vect{x}-\vect{y}}<R},
    \qquad
    \Ext\paren{\Sigma}=\set{\vect{x}\in\mathbb{R}^{d}:\norm{\vect{x}-\vect{y}}>R}.
  \end{equation*}
  Both sets exclude the sphere itself.
  Following the notation of Miller, Teng, Thurston, and Vavasis~\cite{MTTV}, a sphere $\Sigma$ partitions a family $\cB$ of closed balls into three subfamilies:
  \begin{equation*}
    \begin{aligned}
    \cB_{\In}\paren{\Sigma}&=\set{B\in\cB:B\subseteq\Int\paren{\Sigma}};\\
      \cB_{\Out}\paren{\Sigma}&=\set{B\in\cB:B\subseteq\Ext\paren{\Sigma}};\\
      \cB_{\Cut}\paren{\Sigma}&=\set{B\in\cB:B\cap\Sigma\ne\varnothing}.      
    \end{aligned}
  \end{equation*}
  These are the balls lying wholly inside $\Sigma$, wholly outside $\Sigma$ and intersecting $\Sigma$, respectively.
  In particular, tangency counts as intersection, and the ball covering the whole sphere is also counted in $\cB_{\Cut}\paren{\Sigma}$.
  For a subfamily $\cB'\subseteq\cB$, use the same notation: $\cB'_{\xi}\paren{\Sigma}=\cB'\cap\cB_{\xi}\paren{\Sigma}$ for $\xi\in\set{\In,\Out,\Cut}$.

  For a finite family $\cB=\set{B_{1},B_{2},\ldots,B_{t}}$ of closed balls, assign each $B_{i}$ a nonnegative weight $w(B_{i})$.
  For $\cB'\subseteq\cB$, put $w\paren{\cB'}=\sum_{B\in\cB'}w(B)$.

  We state the weighted sphere separator theorem of Smith and Wormald~\cite[Theorem~47]{smithWormaldGeometricExtended} to balance the total cluster size on either side while cutting few balls.

\begin{theorem}[Weighted sphere separator{\cite[Theorem~47]{smithWormaldGeometricExtended}}]
  \label{thm:wsep}
  Let $\cB=\set{B_{1},B_{2},\ldots,B_{t}}$ be a $p$-ply family of closed balls in $\mathbb{R}^{d}$, where $d\ge2$.
  Assign each $B_{i}$ a nonnegative integer weight $w(B_{i})$.
  There exists a sphere $\Sigma$ such that
    \begin{equation*}
      w\paren{\cB_{\In}\paren{\Sigma}}\le\frac{d+1}{d+2}w\paren{\cB},\qquad
      w\paren{\cB_{\Out}\paren{\Sigma}}\le\frac{d+1}{d+2}w\paren{\cB},\qquad
      \card{\cB_{\Cut}\paren{\Sigma}}=\bigO_{d}\paren{p^{\frac{1}{d}}t^{1-\frac{1}{d}}}.
    \end{equation*}
\end{theorem}

  \section{The $2^{\logO_{d}(n^{1 - 1/d})}$-time algorithm}
    \label{sec:subalg}

    In this section, we present a $2^{\logO_{d}(n^{1 - 1/d})}$-time algorithm for \kmeans in $\mathbb{R}^{d}$ under the real-RAM model.
    For rational input points, the same algorithm can be implemented in $2^{\logO_{d}(n^{1-1/d})}L^{\bigO(1)}$ bit operations and polynomial space, where $L$ is the total binary encoding length of the input; see \Cref{cor:bit}.
    In addition, we show that the algorithm can be extended to \kzclustering for any fixed $z \geq 2$ with running time $2^{\logO_{d,z}(n^{1-1/d})}$, assuming that there is an oracle that computes \zclustering in constant time.

    Our main idea is to use a ball as a coarse geometric approximation of each optimal cluster.
    The algorithm relies on two key geometric tools: a compact representation of each optimal cluster with sublinear size (\Cref{thm:rep}) and a sublinear bound on the overlap of the full cluster balls (\Cref{lem:ply}).
    We combine these tools using a biweighted version of the sphere separator, where each ball is assigned a nonnegative integer weight, equal to the number of points in its cluster, and a nonnegative \emph{representation charge}, incurred when guessing the cluster.
    The separator balances the total weight on its two sides and bounds the total charge of the removed balls.
    Using this separator, we can enumerate the clusters intersected by the sphere-separator and recursively solve the remaining instances inside and outside the sphere.

    All statements in this section hold for every $z\ge2$.
    Only the proofs of \Cref{thm:rep,lem:ply} require properties of the clustering objective, and we defer them to the next section.
    All remaining arguments rely only on Euclidean geometry.
   
    \subsection{The biweighted sphere separators}
    \label{subsec:biweightedsep}
    
    In this subsection, we provide a biweighted generalization of the weighted sphere-separator theorem of Smith and Wormald~\cite{smith1998geometric}.
    Naturally, we enclose each cluster in its full cluster ball, centered at its optimal center with radius equal to the distance to its farthest point.
    Note that the balls of distinct clusters may overlap; see Figure~\ref{fig:clusters}~(a).
    To obtain a subexponential-time algorithm in the number $n$ of input points, we aim to divide the instance into subinstances of smaller size.
    We therefore assign each full cluster ball a weight equal to the number of points in its cluster and use a weighted sphere separator to balance the total weight.

    Our algorithm also needs to enumerate the clusters whose balls are cut by the separator and divide the remaining clusters into inside and outside subinstances.
    The classical weighted sphere-separator theorem bounds the number of cut balls, but this bound does not directly capture the running time needed to enumerate their clusters.
    We therefore assign each ball a charge that measures the complexity of describing its cluster and seek a separator that bounds the total charge of the cutting balls.

    \paragraph*{Cluster representations and charges.}
    To formally determine the charge, we analyze the structure of the clusters and establish a compact representation using a convex polytope with a few facets and a small number of cluster points outside it.
    We then define the representation charge of the cluster and its full cluster ball using the size of this representation.

\begin{figure}[htbp]
  \centering
  \begin{subfigure}[c]{0.57\linewidth}
    \centering
  \begingroup
  \definecolor{clusterblue}{RGB}{35,105,175}
  \definecolor{ovgray}{RGB}{193,198,203}
  \newcommand{\ovpointsA}[1]{\foreach \ovpoint in {(-0.79676646,0.52007559),(-0.31479763,0.69595655),(-1.13110802,1.11471012),(-1.27486078,0.59079579),(-0.57555002,1.10756028),(-0.44820194,0.3016088),(-0.9547317,0.21875262),(-0.61965388,0.83180355),(-1.00442369,0.89977175),(-1.20395631,0.25563163),(-0.70472757,0.18138138),(-0.82622535,1.14617282),(-0.54499664,0.58577911),(-1.5,0.65)}\fill[#1] \ovpoint circle (.033);}
  \newcommand{\ovpointsB}[1]{\foreach \ovpoint in {(0.69062144,0.76614076),(0.05881608,1.0501231),(-0.03926807,0.39786069),(0.3781629,0.54386055),(-0.007931,0.74591316),(0.3568436,0.89612985),(0.37346481,0.2525175),(-0.16456577,0.59856216),(0.28393812,1.11726704),(0.59704598,0.52760831),(0.14425223,0.26095705),(0.22459292,0.75173583),(0.20252991,0.38504605),(0.51466084,1.03169882),(-0.1055757,0.94456939),(0.49241171,0.38000973),(0.25,1.25)}\fill[#1] \ovpoint circle (.033);}
  \newcommand{\ovpointsC}[1]{\foreach \ovpoint in {(-0.04095953,-0.73836177),(-0.34763722,-1.12063005),(0.31514866,-0.95667296),(-0.47945747,-0.76502963),(0.07187028,-0.40732467),(-0.21139533,-0.37539359),(0.2623354,-0.51160635),(-0.04473473,-1.22379353),(0.18093397,-0.76982932),(-0.40912513,-0.50744769),(0.18501744,-1.15641413),(-0.08199633,-0.5174963),(-0.05,-1.35)}\fill[#1] \ovpoint circle (.033);}
  \newcommand{\ovpointsD}[1]{\foreach \ovpoint in {(-2.71048505,0.56897712),(-3.31658863,0.87172908),(-3.38551693,0.27934752),(-2.95350643,0.85531603),(-2.99952765,0.22375242),(-3.09307829,0.54422225),(-3.37012189,0.58928067),(-2.74827155,0.73716403),(-2.75914073,0.37908319),(-3.17419473,0.17113474),(-2.93050484,0.39762979),(-2.87665149,0.64261329),(-3.50019273,0.67996039),(-3.07262846,0.94973092),(-3.1095906,0.36005856),(-3.6,0.55)}\fill[#1] \ovpoint circle (.033);}
  \newcommand{\ovpointsE}[1]{\foreach \ovpoint in {(3.40718221,1.30111404),(2.67867847,0.93952047),(3.24821927,0.56503232),(3.53097031,0.851086),(2.96520111,1.24161208),(3.14522825,0.9839825),(2.9865189,0.57149163),(3.072462,0.73007473),(2.97172396,1.03382768),(3.51392111,1.05780131),(3.32716006,0.78537685),(2.6611172,1.0643147),(3.10549112,1.44573203),(2.74409977,0.74697256),(2.758726,1.28124504),(3.19081517,1.2753527),(2.8424851,1.12546336),(3.65,1)}\fill[#1] \ovpoint circle (.033);}
  \newcommand{\ovpointsF}[1]{\foreach \ovpoint in {(-2.72889001,-1.62964572),(-3.38624819,-1.95488107),(-3.08101455,-2.29305066),(-3.26377303,-1.56521339),(-2.65431892,-1.98038671),(-2.93873929,-1.77162295),(-3.07976762,-2.04557067),(-3.01106044,-1.49006821),(-3.17577452,-1.75745419),(-3.07302628,-1.62176951),(-3.42260965,-1.72952872),(-2.82803475,-2.25704162),(-3.29308708,-2.16977095),(-2.76365569,-1.83399563),(-3.05,-2.4)}\fill[#1] \ovpoint circle (.033);}
  \newcommand{\ovpointsG}[1]{\foreach \ovpoint in {(2.01430322,0.37709732),(1.47823678,0.31401669),(1.75852335,0.55577321),(1.77241261,0.16873224),(1.54155965,0.50651171),(1.91632990,0.56636340),(1.74815062,0.37398346),(1.63839718,0.26845789),(1.93078312,0.45800964),(2.07923327,0.48383064),(1.62098871,0.38170331),(2.13595080,0.37756953),(1.88954996,0.21450576),(1.86481308,0.32118597),(1.58157738,0.18211319),(1.97952181,0.26183784),(1.65316509,0.55871013),(1.80520875,0.46320037),(1.96720037,0.17506901),(1.49946532,0.41479547),(1.61955741,0.45875573),(2.05764730,0.42433788),(1.74742427,0.25117803),(1.90000000,1.04226163)}\fill[#1] \ovpoint circle (.033);}
  \newcommand{\ovpointsH}[1]{\foreach \ovpoint in {(-1.43725787,-1.88885636),(-1.44734892,-1.29883427),(-1.85211721,-1.50045329),(-1.08187196,-1.81560961),(-1.28455233,-1.56594529),(-1.64830806,-1.69616589),(-1.8122922,-1.9121895),(-1.47062753,-2.07721413),(-1.48631785,-1.55280545),(-1.10148946,-1.444491),(-1.24635777,-2.01830127),(-1.64218856,-1.40810459),(-1.22535288,-1.80902558),(-1.31944954,-1.39086015),(-1.038709,-1.65631726),(-1.84933554,-1.74148827),(-1.59490726,-2.05276892),(-1.56771636,-1.3100432),(-1.52116179,-1.77219534),(-1.39704228,-1.68290322),(-1.20298766,-1.69190485),(-1.71590008,-1.85046348),(-1.84367579,-1.62276079),(-1.66849885,-1.56414919),(-1.23097887,-1.91061511),(-1.79355437,-1.415534),(-1.48,-2.25)}\fill[#1] \ovpoint circle (.033);}
  \newcommand{\ovpointsI}[1]{\foreach \ovpoint in {(2.27852716,-0.39458491),(1.7421144,-0.73444759),(1.72365473,-0.27928056),(2.13302851,-0.74277059),(1.9761388,-0.53925659),(1.59113831,-0.49033244),(2.07198617,-0.24574684),(2.28051802,-0.62050549),(2.0646899,-0.40893067),(1.89633324,-0.82348503),(1.8712074,-0.39961345),(1.90678013,-0.25949005),(1.81868712,-0.57310519),(1.62373179,-0.65220144),(2.1756595,-0.52930593),(1.72219226,-0.40145415),(1.86757408,-0.65571856),(2.25332293,-0.75755255),(2.04939642,-0.83582028),(2.36028059,-0.47690257),(2.18861015,-0.66541331),(2.15982612,-0.34285942),(2.04786897,-0.63647797),(2.32698958,-0.69406251),(2.0784087,-0.52812623),(2.37508519,-0.56669136),(1.82726314,-0.26439809),(1.98898667,-0.24703734),(1.6,-1.18442888)}\fill[#1] \ovpoint circle (.033);}
  \newcommand{\ovpointsJ}[1]{\foreach \ovpoint in {(2.01564172,0.0246542),(2.38675431,0.07201284),(2.20878214,0.0578344),(2.11604208,0.1081346),(2.25839672,0.13210619),(2.32628289,-0.00594054),(2.11019734,-0.0162293),(2.24537632,-0.01870945),(2.05252649,0.09613705),(2.48,0.05)}\fill[#1] \ovpoint circle (.033);}
  \newcommand{\ovpointsK}[1]{\foreach \ovpoint in {(-2.08437335,-0.08259643),(-2.28017564,0.06354226),(-2.25781973,-0.1490951),(-2.08316937,0.11127234),(-2.04459724,-0.23485238),(-1.92211765,-0.04249952),(-2.36170057,-0.07383744),(-1.95916363,0.06971853),(-1.96530109,-0.16219536),(-2.22753078,-0.24665482),(-2.14609244,0.00638752),(-2.1979585,0.14081041),(-2.42,-0.05)}\fill[#1] \ovpoint circle (.033);}
\newcommand{\ovvoronoiedges}{%
  \draw[black!35,dashed,line width=.4pt]
    (-0.34886364,1.75000000) -- (-0.27041284,0.02408257)
    (-1.87229730,1.04594595) -- (-1.90750000,1.75000000)
    (-0.94348739,-0.34726891) -- (-1.87229730,1.04594595)
    (-0.27041284,0.02408257) -- (-0.94348739,-0.34726891)
    (0.76223404,-0.18244681) -- (-0.27041284,0.02408257)
    (1.19166667,1.75000000) -- (0.76223404,-0.18244681)
    (0.81898340,-0.26047718) -- (1.13783784,-2.62000000)
    (0.76223404,-0.18244681) -- (0.81898340,-0.26047718)
    (-1.07711765,-0.67689020) -- (-0.94348739,-0.34726891)
    (0.40491525,-2.62000000) -- (-1.07711765,-0.67689020)
    (-2.96096300,-0.67777476) -- (-3.56000000,-0.69000000)
    (-1.87229730,1.04594595) -- (-2.96096300,-0.67777476)
    (2.23425743,0.73410891) -- (1.76538462,1.75000000)
    (3.80000000,-0.71626316) -- (2.23425743,0.73410891)
    (-2.10490640,-1.09423472) -- (-1.91054140,-2.62000000)
    (-2.96096300,-0.67777476) -- (-2.10490640,-1.09423472)
    (1.53021277,-0.11074468) -- (0.81898340,-0.26047718)
    (2.23425743,0.73410891) -- (1.53021277,-0.11074468)
    (-2.10490640,-1.09423472) -- (-1.07711765,-0.67689020)
    (1.53021277,-0.11074468) -- (3.80000000,-0.94300000)
  ;}

  \resizebox{\linewidth}{!}{%
  \begin{tikzpicture}[x=1.18cm,y=1.18cm,font=\small]
    \begin{scope}
      \clip (-3.56,-2.62) rectangle (3.80,1.75);
      \ovvoronoiedges
    \end{scope}
    \foreach \x/\y/\r in {
      -0.85/0.65/0.65,0.25/0.70/0.55,-0.05/-0.80/0.55,
      -3.10/0.55/0.50,3.10/1.00/0.55,-3.05/-1.90/0.50,
      1.80/0.40/0.65,-1.48/-1.70/0.55,2.00/-0.55/0.75,
      2.22/0.05/0.26,-2.15/-0.05/0.27}{
      \pgfmathsetmacro{\shiftedx}{\x + (\x > 1.5 ? -.2 : (\x < -1 ? .25 : 0))}
      \fill[ovgray,opacity=.08] (\shiftedx,\y) circle[radius=\r];
      \draw[black!34,line width=.55pt] (\shiftedx,\y) circle[radius=\r];
    }
    \draw[clusterblue,line width=.85pt] (1.60,.40) circle (.65);
    \begin{scope}[shift={(0.000000,0)}]\ovpointsA{black!45}\end{scope}
    \begin{scope}[shift={(0.000000,0)}]\ovpointsB{black!45}\end{scope}
    \begin{scope}[shift={(0.000000,0)}]\ovpointsC{black!45}\end{scope}
    \begin{scope}[shift={(0.250000,0)}]\ovpointsD{black!45}\end{scope}
    \begin{scope}[shift={(-0.200000,0)}]\ovpointsE{black!45}\end{scope}
    \begin{scope}[shift={(0.250000,0)}]\ovpointsF{black!45}\end{scope}
    \begin{scope}[shift={(-0.200000,0)}]\ovpointsG{black!45}\end{scope}
    \begin{scope}[shift={(0.250000,0)}]\ovpointsH{black!45}\end{scope}
    \begin{scope}[shift={(-0.200000,0)}]\ovpointsI{black!45}\end{scope}
    \begin{scope}[shift={(-0.200000,0)}]\ovpointsJ{black!45}\end{scope}
    \begin{scope}[shift={(0.250000,0)}]\ovpointsK{black!45}\end{scope}
    \foreach \x/\y in {
      -0.85/0.65,0.25/0.70,-0.05/-0.80,-3.10/0.55,3.10/1.00,
      -3.05/-1.90,1.80/0.40,-1.48/-1.70,2.00/-0.55,2.22/0.05,-2.15/-0.05}
      {\pgfmathsetmacro{\shiftedx}{\x + (\x > 1.5 ? -.2 : (\x < -1 ? .25 : 0))}
       \begin{scope}[shift={(\shiftedx,\y)}]
         \draw[black,fill=white,line width=.45pt] (0,.052) -- (.052,0) -- (0,-.052) -- (-.052,0) -- cycle;
       \end{scope}}
    \draw[clusterblue,line width=.55pt] (1.60,.40) -- (1.70,1.04226163);
    \node[text=clusterblue,font=\scriptsize,inner sep=1pt] at (1.93,.84) {$R_{i}$};
    \node[text=clusterblue,anchor=south east,font=\scriptsize,inner sep=1pt] at (1.49,.64) {$\vect{\mu}^{*}_{i}$};
  \end{tikzpicture}%
  }%
  \endgroup
    \caption{Voronoi diagram and full cluster balls}
  \end{subfigure}\hfill
  \begin{subfigure}[c]{0.38\linewidth}
    \centering
    \resizebox{\linewidth}{!}{%
    \begin{tikzpicture}[x=3.4cm,y=3.4cm,font=\scriptsize,every node/.style={inner sep=.5pt}]
      \definecolor{clusterblue}{RGB}{35,105,175}
      \clip (-.98,-.82) rectangle (.72,.75);
      \draw[clusterblue,line width=.7pt] (0,0) circle (.65);
      \draw[black!35,line width=.55pt] (.2,-.95) circle (.75);
      \draw[black!35,line width=.55pt] (.42,-.35) circle (.26);
      \begin{scope}[shift={(-1.6,-.4)}]
      \draw[black!45,dashed,line width=.5pt]
        (-0.34886364,1.75000000) -- (-0.27041284,0.02408257)
        (-1.87229730,1.04594595) -- (-1.90750000,1.75000000)
        (-0.94348739,-0.34726891) -- (-1.87229730,1.04594595)
        (-0.27041284,0.02408257) -- (-0.94348739,-0.34726891)
        (0.76223404,-0.18244681) -- (-0.27041284,0.02408257)
        (1.19166667,1.75000000) -- (0.76223404,-0.18244681)
        (0.81898340,-0.26047718) -- (1.13783784,-2.62000000)
        (0.76223404,-0.18244681) -- (0.81898340,-0.26047718)
        (-1.07711765,-0.67689020) -- (-0.94348739,-0.34726891)
        (0.40491525,-2.62000000) -- (-1.07711765,-0.67689020)
        (-2.96096300,-0.67777476) -- (-3.56000000,-0.69000000)
        (-1.87229730,1.04594595) -- (-2.96096300,-0.67777476)
        (2.23425743,0.73410891) -- (1.76538462,1.75000000)
        (3.80000000,-0.71626316) -- (2.23425743,0.73410891)
        (-2.10490640,-1.09423472) -- (-1.91054140,-2.62000000)
        (-2.96096300,-0.67777476) -- (-2.10490640,-1.09423472)
        (1.53021277,-0.11074468) -- (0.81898340,-0.26047718)
        (2.23425743,0.73410891) -- (1.53021277,-0.11074468)
        (-2.10490640,-1.09423472) -- (-1.07711765,-0.67689020)
        (1.53021277,-0.11074468) -- (3.80000000,-0.94300000)
        ;
      \end{scope}
      \path[fill=clusterblue!8,draw=clusterblue,line width=.85pt,line join=round] (0.20320801,-0.12570141) -- (0.48465852,0.65000000) -- (0.10517731,0.65000000) -- (-0.64614641,-0.47298079) -- (0.08954996,-0.18549424) -- cycle;
      \foreach \p in {(0.47852716,-0.79458491),(-0.05788560,-1.13444759),(-0.07634527,-0.67928056),(0.33302851,-1.14277059),(0.17613880,-0.93925659),(-0.20886169,-0.89033244),(0.27198617,-0.64574684),(0.48051802,-1.02050549),(0.26468990,-0.80893067),(0.09633324,-1.22348503),(0.07120740,-0.79961345),(0.10678013,-0.65949005),(0.01868712,-0.97310519),(-0.17626821,-1.05220144),(0.37565950,-0.92930593),(-0.07780774,-0.80145415),(0.06757408,-1.05571856),(0.45332293,-1.15755255),(0.24939642,-1.23582028),(0.56028059,-0.87690257),(0.38861015,-1.06541331),(0.35982612,-0.74285942),(0.24786897,-1.03647797),(0.52698958,-1.09406251),(0.27840870,-0.92812623),(0.57508519,-0.96669136),(0.02726314,-0.66439809),(0.18898667,-0.64703734),(-0.20000000,-1.58442888),(0.21564172,-0.37534580),(0.58675431,-0.32798716),(0.40878214,-0.34216560),(0.31604208,-0.29186540),(0.45839672,-0.26789381),(0.52628289,-0.40594054),(0.31019734,-0.41622930),(0.44537632,-0.41870945),(0.25252649,-0.30386295),(0.68000000,-0.35000000)} \fill[black!45] \p circle (1.15pt);
      \foreach \p in {(0.21430322,-0.02290268),(-0.32176322,-0.08598331),(-0.04147665,0.15577321),(-0.02758739,-0.23126776),(-0.25844035,0.10651171),(0.11632990,0.16636340),(-0.05184938,-0.02601654),(-0.16160282,-0.13154211),(0.13078312,0.05800964),(0.27923327,0.08383064),(-0.17901129,-0.01829669),(0.33595080,-0.02243047),(0.08954996,-0.18549424),(0.06481308,-0.07881403),(-0.21842262,-0.21788681),(0.17952181,-0.13816216),(-0.14683491,0.15871013),(0.00520875,0.06320037),(0.16720037,-0.22493099),(-0.30053468,0.01479547),(-0.18044259,0.05875573),(0.25764730,0.02433788),(-0.05257573,-0.14882197),(0.10000000,0.64226163)} \fill[black] \p circle (1.4pt);
      \foreach \p in {(0.33595080,-0.02243047),(0.16720037,-0.22493099)} \draw[clusterblue,line width=.6pt] \p circle (3pt);
      \foreach \centerx/\centery in {0/0,.42/-.35} {
        \begin{scope}[shift={(\centerx,\centery)}]
          \draw[black,fill=white,line width=.55pt] (0pt,2.1pt) -- (2.1pt,0pt) -- (0pt,-2.1pt) -- (-2.1pt,0pt) -- cycle;
        \end{scope}
      }
      \node[anchor=east,text=clusterblue] at (-.33,.36) {$P$};
      \node[anchor=west,text=clusterblue] at (.38,-.04) {$\Omega$};
      \draw[clusterblue,line width=.4pt] (.37,-.06) -- (.33595,-.02243);
      \draw[clusterblue,line width=.4pt] (.37,-.06) -- (.16720,-.22493);
      \node[text=black!55] at (-.43,.67) {$V$};
    \end{tikzpicture}%
    }
    \caption{A compact representation}
  \end{subfigure}
  \caption{Full cluster balls and a compact representation in the plane.
  Solid dots represent input points, hollow diamonds represent optimal centers, dashed lines represent Voronoi boundaries, and large solid circles represent the full cluster balls.
    In (a), the Voronoi diagram and full cluster balls of an optimal clustering are shown.
    In (b), a compact representation of the cluster $C=C_{i}$ highlighted in (a) is shown.
    The polygon $P$ and the two circled points $\Omega$ form a representation of the cluster $C$ that satisfies $C=(X\cap P)\cup\Omega$.}
  \label{fig:clusters}
\end{figure}

  \compactclusterrepresentation*

  The proof of \Cref{thm:rep} is deferred to \Cref{sec:rep}.
  Following \Cref{thm:rep}, we formally define cluster representations and their sizes.

  \begin{definition}[Cluster representation]
    A \emph{cluster representation} $\mathcal{R}=(P,\Omega)$ of a cluster $C$ consists of a polytope $P$, specified by finitely many halfspace inequalities, and a set $\Omega\subseteq X$ of input points, called \emph{outliers}, specified by their input indices, such that $C=\paren{X\cap P}\cup\Omega$.
    The size of $\mathcal{R}$ is defined as $\card{\mathcal{R}}\coloneq\deg(P)+\card{\Omega}$, where $\deg(P)$ is the number of facets of $P$.
  \end{definition}

  An optimal cluster $C$ has representation charge $c$ if it has a representation of size $c$.
  Its full cluster ball $B$ is said to have the same representation charge.
  A singleton cluster has a representation of size $\bigO_{d}\paren{1}$ given by a sufficiently small box containing only its input point.
  Together with \Cref{thm:rep}, this gives a representation charge of $\logO_{d,z}\paren{|C|^{(d-1)/(d+1)}}$ for every optimal cluster $C$ and its full cluster ball $B$, where $n\ge2$.
  Figure~\ref{fig:clusters}~(b) illustrates a cluster representation and its size.

  \paragraph*{Biweighted sphere separator.}
  We are now ready to introduce the biweighted sphere separator theorem.
  Recall that $\cB=\set{B_{1},B_{2},\ldots,B_{k}}$ is a $p$-ply family of balls, where each ball $B_{i}$ has a weight $w(B_{i})$ and a charge $c(B_{i})$.
  The theorem guarantees the existence of a sphere that balances the total weight of the balls on its two sides, while keeping the total charge of the cutting balls small.
  The bound on the cutting charge depends on $p$ and the charges of the   balls.

  To obtain the two guarantees, we adapt the separator framework of Smith and Wormald~\cite{smith1998geometric}: we first find an interval of radii whose spheres satisfy the balance bounds, and then select a radius from this interval with small cutting charge.

  We then choose the radius uniformly from this interval and express the expected cutting charge as the sum of each charge multiplied by its ball's cutting probability.
  These probabilities are bounded in terms of the ball radii.
  After shrinking the balls that can be cut, the $p$-ply property bounds the sum of the $d$-th powers of their resulting radii.
  H\"older's inequality combines this volume bound with the charges to give the desired bound.

\begin{center}
\begin{minipage}{\linewidth}
  \centering
  \begingroup
  \definecolor{separatorinside}{RGB}{35,105,175}
  \definecolor{separatoroutside}{RGB}{30,135,115}
  \definecolor{separatorcutting}{RGB}{205,115,30}
  \definecolor{separatorweight}{RGB}{0,0,0}
  \definecolor{separatorcharge}{RGB}{180,35,115}
  \newcommand{\ovpointsA}[1]{\foreach \ovpoint in {(-0.79676646,0.52007559),(-0.31479763,0.69595655),(-1.13110802,1.11471012),(-1.27486078,0.59079579),(-0.57555002,1.10756028),(-0.44820194,0.3016088),(-0.9547317,0.21875262),(-0.61965388,0.83180355),(-1.00442369,0.89977175),(-1.20395631,0.25563163),(-0.70472757,0.18138138),(-0.82622535,1.14617282),(-0.54499664,0.58577911),(-1.5,0.65)}\fill[#1] \ovpoint circle (.033);}
  \newcommand{\ovpointsB}[1]{\foreach \ovpoint in {(0.69062144,0.76614076),(0.05881608,1.0501231),(-0.03926807,0.39786069),(0.3781629,0.54386055),(-0.007931,0.74591316),(0.3568436,0.89612985),(0.37346481,0.2525175),(-0.16456577,0.59856216),(0.28393812,1.11726704),(0.59704598,0.52760831),(0.14425223,0.26095705),(0.22459292,0.75173583),(0.20252991,0.38504605),(0.51466084,1.03169882),(-0.1055757,0.94456939),(0.49241171,0.38000973),(0.25,1.25)}\fill[#1] \ovpoint circle (.033);}
  \newcommand{\ovpointsC}[1]{\foreach \ovpoint in {(-0.04095953,-0.73836177),(-0.34763722,-1.12063005),(0.31514866,-0.95667296),(-0.47945747,-0.76502963),(0.07187028,-0.40732467),(-0.21139533,-0.37539359),(0.2623354,-0.51160635),(-0.04473473,-1.22379353),(0.18093397,-0.76982932),(-0.40912513,-0.50744769),(0.18501744,-1.15641413),(-0.08199633,-0.5174963),(-0.05,-1.35)}\fill[#1] \ovpoint circle (.033);}
  \newcommand{\ovpointsD}[1]{\foreach \ovpoint in {(-2.71048505,0.56897712),(-3.31658863,0.87172908),(-3.38551693,0.27934752),(-2.95350643,0.85531603),(-2.99952765,0.22375242),(-3.09307829,0.54422225),(-3.37012189,0.58928067),(-2.74827155,0.73716403),(-2.75914073,0.37908319),(-3.17419473,0.17113474),(-2.93050484,0.39762979),(-2.87665149,0.64261329),(-3.50019273,0.67996039),(-3.07262846,0.94973092),(-3.1095906,0.36005856),(-3.6,0.55)}\fill[#1] \ovpoint circle (.033);}
  \newcommand{\ovpointsE}[1]{\foreach \ovpoint in {(3.40718221,1.30111404),(2.67867847,0.93952047),(3.24821927,0.56503232),(3.53097031,0.851086),(2.96520111,1.24161208),(3.14522825,0.9839825),(2.9865189,0.57149163),(3.072462,0.73007473),(2.97172396,1.03382768),(3.51392111,1.05780131),(3.32716006,0.78537685),(2.6611172,1.0643147),(3.10549112,1.44573203),(2.74409977,0.74697256),(2.758726,1.28124504),(3.19081517,1.2753527),(2.8424851,1.12546336),(3.65,1)}\fill[#1] \ovpoint circle (.033);}
  \newcommand{\ovpointsF}[1]{\foreach \ovpoint in {(-2.72889001,-1.62964572),(-3.38624819,-1.95488107),(-3.08101455,-2.29305066),(-3.26377303,-1.56521339),(-2.65431892,-1.98038671),(-2.93873929,-1.77162295),(-3.07976762,-2.04557067),(-3.01106044,-1.49006821),(-3.17577452,-1.75745419),(-3.07302628,-1.62176951),(-3.42260965,-1.72952872),(-2.82803475,-2.25704162),(-3.29308708,-2.16977095),(-2.76365569,-1.83399563),(-3.05,-2.4)}\fill[#1] \ovpoint circle (.033);}
  \newcommand{\ovpointsG}[1]{\foreach \ovpoint in {(2.01430322,0.37709732),(1.47823678,0.31401669),(1.75852335,0.55577321),(1.77241261,0.16873224),(1.54155965,0.50651171),(1.91632990,0.56636340),(1.74815062,0.37398346),(1.63839718,0.26845789),(1.93078312,0.45800964),(2.07923327,0.48383064),(1.62098871,0.38170331),(2.13595080,0.37756953),(1.88954996,0.21450576),(1.86481308,0.32118597),(1.58157738,0.18211319),(1.97952181,0.26183784),(1.65316509,0.55871013),(1.80520875,0.46320037),(1.96720037,0.17506901),(1.49946532,0.41479547),(1.61955741,0.45875573),(2.05764730,0.42433788),(1.74742427,0.25117803),(1.90000000,1.04226163)}\fill[#1] \ovpoint circle (.033);}
  \newcommand{\ovpointsH}[1]{\foreach \ovpoint in {(-1.43725787,-1.88885636),(-1.44734892,-1.29883427),(-1.85211721,-1.50045329),(-1.08187196,-1.81560961),(-1.28455233,-1.56594529),(-1.64830806,-1.69616589),(-1.8122922,-1.9121895),(-1.47062753,-2.07721413),(-1.48631785,-1.55280545),(-1.10148946,-1.444491),(-1.24635777,-2.01830127),(-1.64218856,-1.40810459),(-1.22535288,-1.80902558),(-1.31944954,-1.39086015),(-1.038709,-1.65631726),(-1.84933554,-1.74148827),(-1.59490726,-2.05276892),(-1.56771636,-1.3100432),(-1.52116179,-1.77219534),(-1.39704228,-1.68290322),(-1.20298766,-1.69190485),(-1.71590008,-1.85046348),(-1.84367579,-1.62276079),(-1.66849885,-1.56414919),(-1.23097887,-1.91061511),(-1.79355437,-1.415534),(-1.48,-2.25)}\fill[#1] \ovpoint circle (.033);}
  \newcommand{\ovpointsI}[1]{\foreach \ovpoint in {(2.27852716,-0.39458491),(1.7421144,-0.73444759),(1.72365473,-0.27928056),(2.13302851,-0.74277059),(1.9761388,-0.53925659),(1.59113831,-0.49033244),(2.07198617,-0.24574684),(2.28051802,-0.62050549),(2.0646899,-0.40893067),(1.89633324,-0.82348503),(1.8712074,-0.39961345),(1.90678013,-0.25949005),(1.81868712,-0.57310519),(1.62373179,-0.65220144),(2.1756595,-0.52930593),(1.72219226,-0.40145415),(1.86757408,-0.65571856),(2.25332293,-0.75755255),(2.04939642,-0.83582028),(2.36028059,-0.47690257),(2.18861015,-0.66541331),(2.15982612,-0.34285942),(2.04786897,-0.63647797),(2.32698958,-0.69406251),(2.0784087,-0.52812623),(2.37508519,-0.56669136),(1.82726314,-0.26439809),(1.98898667,-0.24703734),(1.6,-1.18442888)}\fill[#1] \ovpoint circle (.033);}
  \newcommand{\ovpointsJ}[1]{\foreach \ovpoint in {(2.01564172,0.0246542),(2.38675431,0.07201284),(2.20878214,0.0578344),(2.11604208,0.1081346),(2.25839672,0.13210619),(2.32628289,-0.00594054),(2.11019734,-0.0162293),(2.24537632,-0.01870945),(2.05252649,0.09613705),(2.48,0.05)}\fill[#1] \ovpoint circle (.033);}
  \newcommand{\ovpointsK}[1]{\foreach \ovpoint in {(-2.08437335,-0.08259643),(-2.28017564,0.06354226),(-2.25781973,-0.1490951),(-2.08316937,0.11127234),(-2.04459724,-0.23485238),(-1.92211765,-0.04249952),(-2.36170057,-0.07383744),(-1.95916363,0.06971853),(-1.96530109,-0.16219536),(-2.22753078,-0.24665482),(-2.14609244,0.00638752),(-2.1979585,0.14081041),(-2.42,-0.05)}\fill[#1] \ovpoint circle (.033);}
\newcommand{\ovvoronoiedges}{%
  \draw[black!35,dashed,line width=.4pt]
    (-0.37840909,2.40000000) -- (-0.27041284,0.02408257)
    (-1.87229730,1.04594595) -- (-1.94000000,2.40000000)
    (-0.94348739,-0.34726891) -- (-1.87229730,1.04594595)
    (-0.27041284,0.02408257) -- (-0.94348739,-0.34726891)
    (0.76223404,-0.18244681) -- (-0.27041284,0.02408257)
    (1.33611111,2.40000000) -- (0.76223404,-0.18244681)
    (0.81898340,-0.26047718) -- (1.13783784,-2.62000000)
    (0.76223404,-0.18244681) -- (0.81898340,-0.26047718)
    (-1.07711765,-0.67689020) -- (-0.94348739,-0.34726891)
    (0.40491525,-2.62000000) -- (-1.07711765,-0.67689020)
    (-2.96096300,-0.67777476) -- (-3.56000000,-0.69000000)
    (-1.87229730,1.04594595) -- (-2.96096300,-0.67777476)
    (2.23425743,0.73410891) -- (1.46538462,2.40000000)
    (3.80000000,-0.71626316) -- (2.23425743,0.73410891)
    (-2.10490640,-1.09423472) -- (-1.91054140,-2.62000000)
    (-2.96096300,-0.67777476) -- (-2.10490640,-1.09423472)
    (1.53021277,-0.11074468) -- (0.81898340,-0.26047718)
    (2.23425743,0.73410891) -- (1.53021277,-0.11074468)
    (-2.10490640,-1.09423472) -- (-1.07711765,-0.67689020)
    (1.53021277,-0.11074468) -- (3.80000000,-0.94300000)
  ;}

  \noindent
  \begin{minipage}[c]{.56\linewidth}
  \centering
  \resizebox{\linewidth}{!}{%
  \begin{tikzpicture}[x=1.1cm,y=1.1cm,font=\small,
      every node/.style={inner sep=2pt}]
    \begin{scope}
      \clip (-3.56,-2.62) rectangle (3.80,2.40);
      \ovvoronoiedges
    \end{scope}
    \foreach \x/\y/\r/\ballcolor in {
      -.85/.65/.65/separatorinside,.25/.70/.55/separatorinside,-.05/-.80/.55/separatorinside,
      -3.10/.55/.50/separatoroutside,3.10/1.00/.55/separatoroutside,-3.05/-1.90/.50/separatoroutside,
      1.80/.40/.65/separatorcutting,-1.48/-1.70/.55/separatorcutting,2.00/-.55/.75/separatorcutting,
      2.22/.05/.26/separatorcutting,-2.15/-.05/.27/separatorcutting}{%
      \pgfmathsetmacro{\shiftedx}{\x + (\x > 1.5 ? -.2 : (\x < -1 ? .25 : 0))}
      \fill[\ballcolor,opacity=.08] (\shiftedx,\y) circle[radius=\r];
      \draw[\ballcolor,line width=.85pt] (\shiftedx,\y) circle[radius=\r];
    }
    \begin{scope}[shift={(0.000000,0)}]\ovpointsA{separatorinside}\end{scope}
    \begin{scope}[shift={(0.000000,0)}]\ovpointsB{separatorinside}\end{scope}
    \begin{scope}[shift={(0.000000,0)}]\ovpointsC{separatorinside}\end{scope}
    \begin{scope}[shift={(0.250000,0)}]\ovpointsD{separatoroutside}\end{scope}
    \begin{scope}[shift={(-0.200000,0)}]\ovpointsE{separatoroutside}\end{scope}
    \begin{scope}[shift={(0.250000,0)}]\ovpointsF{separatoroutside}\end{scope}
    \begin{scope}[shift={(-0.200000,0)}]\ovpointsG{separatorcutting}\end{scope}
    \begin{scope}[shift={(0.250000,0)}]\ovpointsH{separatorcutting}\end{scope}
    \begin{scope}[shift={(-0.200000,0)}]\ovpointsI{separatorcutting}\end{scope}
    \begin{scope}[shift={(-0.200000,0)}]\ovpointsJ{separatorcutting}\end{scope}
    \begin{scope}[shift={(0.250000,0)}]\ovpointsK{separatorcutting}\end{scope}

    \foreach \x/\y in {
      -.85/.65,.25/.70,-.05/-.80,-3.10/.55,3.10/1.00,-3.05/-1.90,
      1.80/.40,-1.48/-1.70,2.00/-.55,2.22/.05,-2.15/-.05}{%
      \pgfmathsetmacro{\shiftedx}{\x + (\x > 1.5 ? -.2 : (\x < -1 ? .25 : 0))}
      \begin{scope}[shift={(\shiftedx,\y)}]
        \draw[black,fill=white,line width=.45pt] (0,.052)--(.052,0)--(0,-.052)--(-.052,0)--cycle;
      \end{scope}
    }
    \draw[black,line width=1.1pt] (0,0) circle[radius=2.05];
    \node[anchor=south] at (-.60,2.55) {$\Sigma$};
    \draw[black!70,line width=.5pt] (-.58,2.50)--(104:2.05);

  \end{tikzpicture}%
  }
  \end{minipage}\hfill%
  \begin{minipage}[c]{.42\linewidth}
  \centering
  \resizebox{\linewidth}{!}{%
  \begin{tikzpicture}[x=1.1cm,y=1.1cm,font=\small,
      every node/.style={inner sep=2pt}]
    \foreach \y/\ballcolor in {
      1.55/separatorinside,
      .05/separatoroutside,
      -1.45/separatorcutting}{%
      \filldraw[draw=\ballcolor,fill=\ballcolor!10,line width=.85pt] (0,\y) circle[radius=.12];
    }
    \node[anchor=west,text=separatorinside] at (.27,1.55)
      {$\displaystyle w\paren{\cB_{\In}\paren{\Sigma}}\le\frac{d+1}{d+2}w\paren{\cB}$};
    \node[anchor=west,text=separatoroutside] at (.27,.05)
      {$\displaystyle w\paren{\cB_{\Out}\paren{\Sigma}}\le\frac{d+1}{d+2}w\paren{\cB}$};
    \node[anchor=west,text=separatorcutting] at (.27,-1.45)
      {$\displaystyle c\paren{\cB_{\Cut}\paren{\Sigma}}\le32d^{2}p^{\frac{1}{d}}\paren[\Big]{\sum_{i}c(B_{i})^{\frac{d}{d-1}}}^{\frac{d-1}{d}}$};
  \end{tikzpicture}%
  }
  \end{minipage}
  \endgroup
  \captionof{figure}{A biweighted sphere separator in the plane.
  Solid dots represent input points, hollow diamonds mark optimal centers, and gray dashed lines show Voronoi boundaries.
  Blue and green balls lie wholly inside and outside $\Sigma$, respectively; orange balls are cutting balls.
  The blue and green inequalities express weight balance, and the orange inequality bounds the cutting charge.
  The proof gives the coefficient $32d^{2}$.
  Representation charges count polytope facets and outliers.}
  \label{fig:sep}
\end{minipage}
\end{center}

  \begin{theorem}[Biweighted sphere separator]
  \label{thm:bisep}
  Let $\cB=\set{B_{1},B_{2},\ldots,B_{t}}$ be a $p$-ply family of closed balls in $\mathbb{R}^{d}$ ($d\ge2$) with nonnegative integer weight $w \colon \cB \to \mathbb{N}$ and nonnegative real charge $c \colon \cB \to \mathbb{R}_{\ge0}$.
  There exists a sphere $\Sigma$ such that
  \begin{equation*}
    w\paren{\cB_{\In}\paren{\Sigma}}
    \le\frac{d+1}{d+2}w\paren{\cB},
    \qquad
    w\paren{\cB_{\Out}\paren{\Sigma}}
    \le\frac{d+1}{d+2}w\paren{\cB},
  \end{equation*}
  and
  \begin{equation*}
    c\paren{\cB_{\Cut}\paren{\Sigma}}
    \le
    \bigO_{d}\paren[\bigg]{
      p^{\frac{1}{d}}
      \paren[\Big]{\sum_{i=1}^{t}c(B_{i})^{\frac{d}{d-1}}}^{\frac{d-1}{d}}
    },
  \end{equation*}
  where $c(\cB') = \sum_{B \in \cB'} c(B)$ and $w(\cB') = \sum_{B \in \cB'} w(B)$ for any subfamily $\cB' \subseteq \cB$,.
\end{theorem}

  \begin{proof}
    Put $W=w\paren{\cB}$.
    If $W=0$, take a sphere strictly enclosing all balls.
    Otherwise, place $w(B_{i})$ auxiliary point copies at the center of each $B_{i}$ and call them its \emph{representatives}.
    Coincident copies are counted separately, giving $W$ representatives in total; a ball of weight zero contributes none.
    These representatives encode the balance weights and the family of balls itself is unchanged.
    Choose a ball $\ball{\vect{z}}{\hat{R}}$ of minimum radius among all balls containing at least $\frac{1}{d+2} W$ representatives.
    Such a ball exists because there are finitely many representative locations.
    Define the subfamily consisting of the balls that intersect the ball of radius $2\hat{R}$ centered at $\vect{z}$ by $\hat{\cB}=\set{B\in\cB:B\cap\ball{\vect{z}}{2\hat{R}}\ne\varnothing}$.

    First consider the case that $\hat{R}=0$.
    Then the single location $\vect{z}$ carries at least $\frac{1}{d+2} W$ representatives.
    Take a sufficiently small sphere $\Sigma$ passing through $\vect{z}$, so that $\cB_{\Cut}\paren{\Sigma}=\hat{\cB}$ and all other balls lie wholly outside.
    The intersected balls carry weight at least $\frac{1}{d+2} W$, so the exterior weight is at most $\frac{d+1}{d+2}W$.
    Here $\hat{\cB}$ consists precisely of the balls containing $\vect{z}$.
    The closed $p$-ply assumption gives $\card{\hat{\cB}}\le p$.
    Apply H\"older's inequality to the factors $c(B_{i})$ and $1$, with conjugate exponents $\frac{d}{d-1}$ and $d$, whose reciprocals satisfy $\frac{d-1}{d}+\frac{1}{d}=1$:
    \begin{equation*}
      \begin{aligned}
        c\paren{\cB_{\Cut}\paren{\Sigma}}
        ={}& c\paren{\hat{\cB}}
        =\sum_{B_{i}\in\hat{\cB}}c(B_{i})\cdot1 \\
        \le{}&
          \paren[\Big]{\sum_{B_{i}\in\hat{\cB}}1^{d}}^{\frac{1}{d}}
          \paren[\Big]{\sum_{B_{i}\in\hat{\cB}}c(B_{i})^{\frac{d}{d-1}}}^{\frac{d-1}{d}} \\
        \le{}& p^{\frac{1}{d}}
          \paren[\Big]{\sum_{i=1}^{t}c(B_{i})^{\frac{d}{d-1}}}^{\frac{d-1}{d}}.        
      \end{aligned}
    \end{equation*}
    The last inequality uses $\card{\hat{\cB}}\le p$ and enlarges the sum to all balls, since the charges are nonnegative.

    Now we consider the case that $\hat{R}>0$.
    Put $\lambda=1+\frac{1}{4d^{2}}$, so that $\lambda\sqrt{1-\frac{1}{d^{2}}}<1$.
    By the geometric covering theorem of Smith and Wormald~\cite[Theorem~20]{smithWormaldGeometricExtended}, the ball $\ball{\vect{z}}{\lambda\hat{R}}$ can be covered by $d+1$ balls of radius $\lambda\hat{R}\sqrt{1-\frac{1}{d^{2}}}<\hat{R}$.
    
    By the minimality of $\hat{R}$, every ball of radius less than $\hat{R}$ contains fewer than $\frac{1}{d+2} W$ representatives.
    The cover therefore shows that $\ball{\vect{z}}{\lambda \hat{R}}$ contains fewer than $\frac{d+1}{d+2}W$ representatives.
    For every $R\in\bracket{\hat{R},\lambda \hat{R}}$, let $\Sigma_{R}=\partial\ball{\vect{z}}{R}$.
    Its interior contains at most the representatives in $\ball{\vect{z}}{\lambda \hat{R}}$, and its exterior excludes all representatives in $\ball{\vect{z}}{\hat{R}}$.
    Since a ball lying wholly on either side has all its representatives on that side, every such sphere satisfies
    \begin{equation*}
      w\paren[\big]{\cB_{\In}\paren{\Sigma_{R}}}
      \le\frac{d+1}{d+2}W,\quad
      w\paren[\big]{\cB_{\Out}\paren{\Sigma_{R}}}
      \le\frac{d+1}{d+2}W.
    \end{equation*}

    Every $R\in\bracket{\hat{R},\lambda\hat{R}}$ already satisfies the balance bounds, so it remains to find one with small cutting charge.
    Choose $R$ uniformly from this interval.
    Observe that small balls are unlikely to be intersected, while the probability for any ball is at most one.
    We next bound the intersection probability of each ball, then use the $p$-ply property to control the relevant radii, and finally combine these estimates with the charges.

    Recall that $B_{i}=\ball{\vect{\mu}_{i}}{R_{i}}$.
    As $R$ increases, the values for which $\Sigma_{R}$ intersects $B_{i}$ form an interval of length at most $2R_{i}$.
    Thus, writing $p_{i}$ for this intersection probability, we have
    \begin{equation}
      \label{eq:prob-cut}
      p_{i}:=\Pr\bracket{B_{i}\cap\Sigma_{R}\ne\varnothing}
      \le\min\set[\Big]{1,\frac{2R_{i}}{\paren{\lambda-1}\hat{R}}}.
    \end{equation}
    The last inequality uses $\lambda-1<1$.
    
    Balls outside $\hat{\cB}$ are never intersected, since $\lambda<2$.
    For each $B_{i}\in\hat{\cB}$, we construct a ball $\hat{B}_{i}\subseteq B_{i}$ of radius $\min\set{R_{i},\hat{R}}$ that still intersects $\ball{\vect{z}}{2\hat{R}}$.
    If $R_{i}\le\hat{R}$, let $\hat{B}_{i}=B_{i}$.
    Otherwise, take the concentric ball of radius $\hat{R}$ and move its center toward $\vect{z}$ until the smaller ball is internally tangent to $B_{i}$ or its center reaches $\vect{z}$, whichever happens first; denote the resulting ball by $\hat{B}_{i}$.
    This construction preserves the distance from $\vect{z}$ to the ball, so $\hat{B}_{i}$ still intersects $\ball{\vect{z}}{2\hat{R}}$.
    Since its diameter is at most $2\hat{R}$, it is contained in $\ball{\vect{z}}{4\hat{R}}$.
    The balls $\hat{B}_{i}$ inherit the $p$-ply property from the original family.
    Comparing their total volume with $p$ times the volume of $\ball{\vect{z}}{4\hat{R}}$, and canceling the volume of the unit ball, gives
    \begin{equation}
      \label{eq:vol-bound}
      \sum_{i :B_{i}\in\hat{\cB}}\min\set{R_{i},\hat{R}}^{d}\le p\paren{4\hat{R}}^{d}.
    \end{equation}

    Figure~\ref{fig:sep-proof} illustrates the balanced-radius construction and the volume bound.

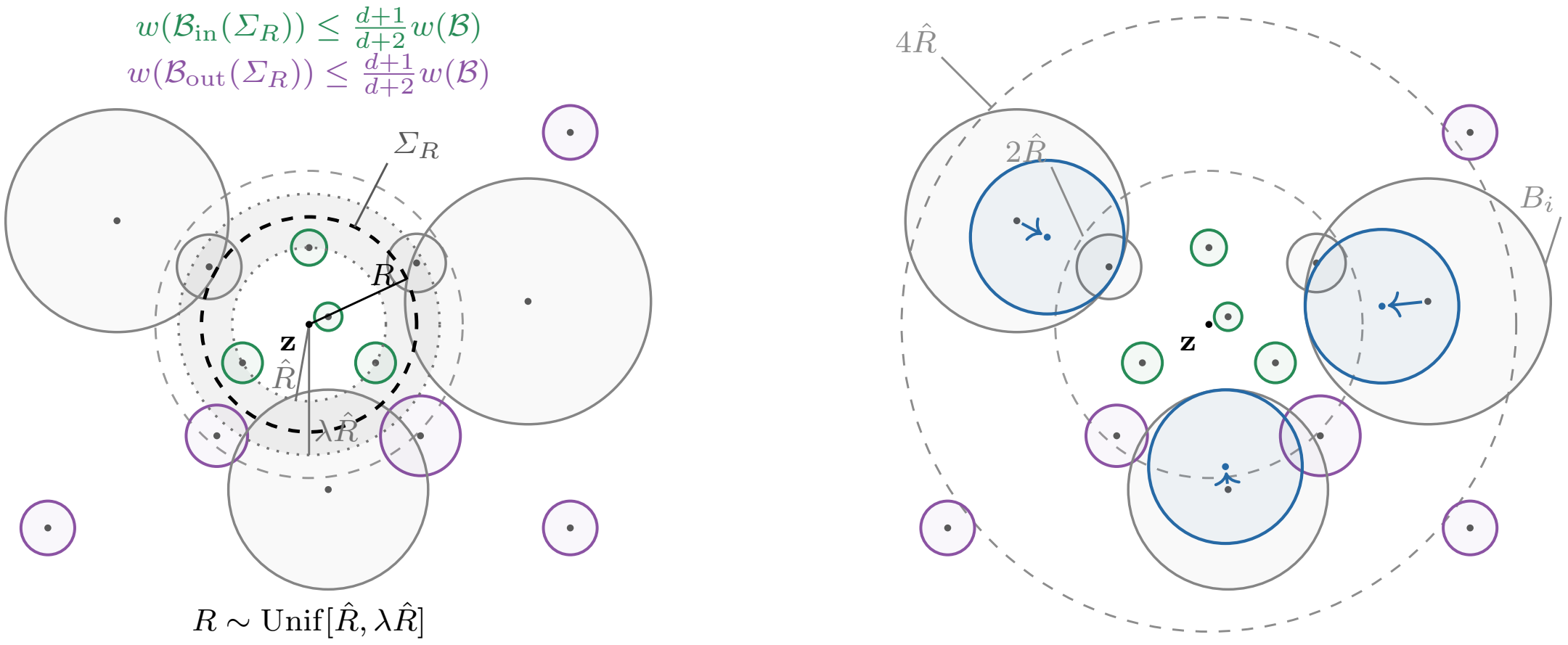
    \begin{figure}[htbp]
  \centering
  \begingroup
  \definecolor{proofblue}{RGB}{38,105,165}
  \definecolor{proofpurple}{RGB}{139,83,163}
  \definecolor{proofgreen}{RGB}{38,139,86}
  \def\proofsampleR{1.40}
  \def\proofupperR{1.70}
  \def\proofballsystem{0.00000000/1.00000000/0.23000000/0.00000000/1.00000000/0.23000000/1,
    -0.86602540/-0.50000000/0.26000000/-0.86602540/-0.50000000/0.26000000/1,
    0.86602540/-0.50000000/0.26000000/0.86602540/-0.50000000/0.26000000/1,
    0.25000000/0.10000000/0.18000000/0.25000000/0.10000000/0.18000000/1,
    -1.30000000/0.75000000/0.42000000/-1.30000000/0.75000000/0.42000000/1,
    1.40000000/0.80000000/0.38000000/1.40000000/0.80000000/0.38000000/1,
    -1.20000000/-1.45000000/0.40000000/-1.20000000/-1.45000000/0.40000000/1,
    1.45000000/-1.45000000/0.52000000/1.45000000/-1.45000000/0.52000000/1,
    2.85000000/0.30000000/1.60000000/2.25329673/0.23718913/1.00000000/1,
    -2.50000000/1.35000000/1.45000000/-2.10404257/1.13618299/1.00000000/1,
    0.25000000/-2.15000000/1.30000000/0.21534974/-1.85200779/1.00000000/1,
    3.40000000/2.50000000/0.35000000/3.40000000/2.50000000/0.35000000/0,
    3.40000000/-2.65000000/0.35000000/3.40000000/-2.65000000/0.35000000/0,
    -3.40000000/-2.65000000/0.35000000/-3.40000000/-2.65000000/0.35000000/0}
  \begin{subfigure}[t]{0.48\linewidth}
    \centering
    \begin{tikzpicture}[x=.70cm,y=.70cm,font=\footnotesize,
      guide/.style={line width=.55pt},
      every node/.style={inner sep=1pt}]
      \path[use as bounding box] (-4.70,-4.85) rectangle (4.85,4.80);
      \fill[black!5,even odd rule] (0,0) circle[radius=\proofupperR] (0,0) circle[radius=1];
      \draw[black!40,guide,dashed] (0,0) circle[radius=2];
      \foreach \bx/\by/\br/\hx/\hy/\hr/\relevant in \proofballsystem {
        \pgfmathtruncatemacro{\ballside}{veclen(\bx,\by)+\br<\proofsampleR ? 1 : (veclen(\bx,\by)-\br>\proofsampleR ? 2 : 0)}
        \ifcase\ballside
          \fill[black,fill opacity=.025] (\bx,\by) circle[radius=\br];
          \draw[black!48,line width=.65pt] (\bx,\by) circle[radius=\br];
        \or
          \fill[proofgreen,fill opacity=.055] (\bx,\by) circle[radius=\br];
          \draw[proofgreen,line width=.75pt] (\bx,\by) circle[radius=\br];
        \or
          \fill[proofpurple,fill opacity=.045] (\bx,\by) circle[radius=\br];
          \draw[proofpurple,line width=.75pt] (\bx,\by) circle[radius=\br];
        \fi
        \fill[black!65] (\bx,\by) circle[radius=.9pt];
      }
      \draw[black!55,line width=.65pt,dotted] (0,0) circle[radius=1];
      \draw[black!55,line width=.65pt,dotted] (0,0) circle[radius=\proofupperR];
      \draw[black,line width=.9pt,dashed] (0,0) circle[radius=\proofsampleR];
      \draw[black!55,guide] (0,0) -- (260:1)
        node[pos=.65,left] {$\hat{R}$};
      \draw[black!55,guide] (0,0) -- (270:\proofupperR)
        node[pos=.78,right] {$\lambda\hat{R}$};
      \draw[black,guide] (0,0) -- (25:\proofsampleR)
        node[pos=.75,above] {$R$};
      \draw[black!65,guide] (65:\proofsampleR) -- (1.02,2.10)
        node[anchor=south west] {$\Sigma_{R}$};
      \fill[black] (0,0) circle[radius=.9pt];
      \node[anchor=north east] at (-.10,-.10) {$\vect{z}$};
      \node[text=proofgreen,align=center] at (0,3.85)
        {$w\paren{\cB_{\In}\paren{\Sigma_{R}}}\le\frac{d+1}{d+2}w\paren{\cB}$};
      \node[text=proofpurple,align=center] at (0,3.25)
        {$w\paren{\cB_{\Out}\paren{\Sigma_{R}}}\le\frac{d+1}{d+2}w\paren{\cB}$};
      \node[align=center] at (0,-3.85)
        {$R\sim\mathrm{Unif}\bracket{\hat{R},\lambda\hat{R}}$};
    \end{tikzpicture}
    \caption{Balanced spheres $\Sigma_{R}$ for $R\in[\hat{R},\lambda\hat{R}]$.}
  \end{subfigure}\hfill
  \begin{subfigure}[t]{0.49\linewidth}
    \centering
    \begin{tikzpicture}[x=.70cm,y=.70cm,font=\footnotesize,
      guide/.style={line width=.55pt},
      every node/.style={inner sep=1pt}]
      \path[use as bounding box] (-4.70,-4.85) rectangle (4.85,4.80);
      \draw[black!45,guide,dashed] (0,0) circle[radius=4];
      \draw[black!40,guide,dashed] (0,0) circle[radius=2];
      \foreach \bx/\by/\br/\hx/\hy/\hr/\relevant in \proofballsystem {
        \pgfmathtruncatemacro{\ballside}{veclen(\bx,\by)+\br<\proofsampleR ? 1 : (veclen(\bx,\by)-\br>\proofsampleR ? 2 : 0)}
        \ifcase\ballside
          \fill[black,fill opacity=.025] (\bx,\by) circle[radius=\br];
          \draw[black!48,line width=.65pt] (\bx,\by) circle[radius=\br];
        \or
          \fill[proofgreen,fill opacity=.055] (\bx,\by) circle[radius=\br];
          \draw[proofgreen,line width=.75pt] (\bx,\by) circle[radius=\br];
        \or
          \fill[proofpurple,fill opacity=.045] (\bx,\by) circle[radius=\br];
          \draw[proofpurple,line width=.75pt] (\bx,\by) circle[radius=\br];
        \fi
        \fill[black!65] (\bx,\by) circle[radius=.9pt];
      }
      \foreach \bx/\by/\br/\hx/\hy/\hr/\relevant in \proofballsystem {
        \pgfmathtruncatemacro{\ismoved}{\br>1}
        \ifnum\relevant=1
          \ifnum\ismoved=1
            \fill[proofblue,fill opacity=.055] (\hx,\hy) circle[radius=\hr];
            \draw[proofblue,line width=.8pt] (\hx,\hy) circle[radius=\hr];
            \fill[proofblue] (\hx,\hy) circle[radius=.9pt];
            \draw[proofblue,->,line width=.75pt,shorten <=1.5pt,shorten >=1.5pt]
              (\bx,\by) -- (\hx,\hy);
          \fi
        \fi
      }
      \fill[black] (0,0) circle[radius=.9pt];
      \node[anchor=north east] at (-.10,-.10) {$\vect{z}$};
      \draw[black!45,guide] (4.38,.78) -- (4.58,1.40)
        node[anchor=south east] {$B_{i}$};
      \draw[black!45,guide] (145:2) -- (-2.05,2.05)
        node[anchor=south east] {$2\hat{R}$};
      \draw[black!45,guide] (135:4) -- (-3.48,3.48)
        node[anchor=south east] {$4\hat{R}$};
    \end{tikzpicture}
    \caption{Shrinking balls into $\ball{\vect{z}}{4\hat{R}}$.}
  \end{subfigure}

  \caption{The exstence of a sphere separator.
    In (a), the ball $\ball{\vect{z}}{\hat{R}}$ is the smallest ball containing at least $\frac{1}{d+2}w\paren{\cB}$ weight of representatives.
    Green and purple balls lie strictly inside and outside $\Sigma_{R}$, respectively; gray balls are cutting balls.
    The outer dashed circle bounds $\ball{\vect{z}}{2\hat{R}}$, and $\hat{\cB}$ consists of all balls intersecting this ball.
    The total weight of the balls lying wholly on either side of $\Sigma_{R}$ is at most $\frac{d+1}{d+2}w\paren{\cB}$; the total weight of the balls whose centers lie in $\ball{\vect{z}}{\hat{R}}$ is at least $\frac{1}{d+2}w\paren{\cB}$.
    The concentric circles of radii $\hat{R}$ and $\lambda\hat{R}$ bound the sampling interval.
    In (b), original balls retain their colors from (a).
    Each blue ball is obtained from an original ball of radius greater than $\hat{R}$ by reducing its radius to $\hat{R}$ and moving its center toward $\vect{z}$; it lies in its original ball and in $\ball{\vect{z}}{4\hat{R}}$ and the arrows show center motion.
    A volume argument using the $p$-ply property then gives $\sum_{B_{i}\in\hat{\cB}}\min\set{R_{i},\hat{R}}^{d}\le p\paren{4\hat{R}}^{d}$.}
  \providecommand{\SphereSeparatorProofLabel}{fig:sep-proof}
  \label{\SphereSeparatorProofLabel}
  \endgroup
\end{figure}

    Finally, the probability estimate~\eqref{eq:prob-cut} and H\"older's inequality give
    \begin{align*}
      \mathbb E\bracket[\big]{c\paren[\big]{\cB_{\Cut}\paren{\Sigma_{R}}}}
      &=\sum_{i=1}^{t}c(B_{i})p_{i}\\
      &\le\frac{2}{\paren{\lambda-1}\hat{R}}
        \sum_{i:B_{i}\in\hat{\cB}}c(B_{i})\min\set{R_{i},\hat{R}}\\
      &\le\frac{2}{\paren{\lambda-1}\hat{R}}
        \paren[\Big]{\sum_{i=1}^{t}c(B_{i})^{\frac{d}{d-1}}}^{\frac{d-1}{d}}
        \paren[\Big]{\sum_{B_{i}\in\hat{\cB}}\min\set{R_{i},\hat{R}}^{d}}^{\frac{1}{d}}\\
      &\le32d^{2}p^{\frac{1}{d}}
        \paren[\Big]{\sum_{i=1}^{t}c(B_{i})^{\frac{d}{d-1}}}^{\frac{d-1}{d}},
    \end{align*}
    where the last inequality uses the volume bound~\eqref{eq:vol-bound} and $\lambda-1=\frac{1}{4d^{2}}$.
    As a result, some $R\in\bracket{\hat{R},\lambda\hat{R}}$ has cutting charge at most this bound, and both balance bounds hold for every such $R$.
    Take $\Sigma=\Sigma_{R}$.
  \end{proof}
  
  Our biweighted sphere separator theorem generalizes the weighted sphere separator theorem of Smith and Wormald~\cite{smith1998geometric}; giving every ball unit charge recovers their theorem. Additionally giving every ball unit weight recovers the classical sphere separator theorem of Miller, Teng, Thurston, and Vavasis~\cite{MTTV}.

  One may notice that $c(\mathcal B_{\mathrm{Cut}}) = \logO_{d,z}(p^{1/d}n^{(d-1)/d})$ and it is not enough to get a subexponential algorithm, since the ply can be as large as $n$.
  Thus, we use the second key geometric tool to show that the ply of the full cluster balls is sublinear in $n$.
  We leave the proof of \Cref{lem:ply} to \Cref{sec:ply}.

  \begin{restatable}[Ply bound]{lemma}{clusterballoverlap}
    \label{lem:ply}
    Fix an optimal clustering and let $b\ge2$.
    Any subcollection of its full cluster balls whose assigned clusters satisfy $n_{i}\le b$ is $\bigO_{d,z}\paren{b^{\frac{d-1}{d+1}}\log b}$-ply.
  \end{restatable}

  \paragraph*{From separators to subexponential algorithms.}

  Together with the compact cluster representation and the overlap bound, the biweighted sphere separator gives a subexponential divide-and-conquer framework for \kzclustering in $\mathbb{R}^{d}$.
  We first illustrate this framework with a simple analysis, which gives a $2^{\logO_{d,z}(n^{1-2/(d(d+1))})}$-time algorithm.

  Consider a recursive instance on a point set $X$ of size $n$ with a budget of $k$ centers.
  For each optimal cluster $C_{i}$ of size $n_{i}$, we take its full cluster ball $B_{i}$ and assign it a weight $w(B_{i}) = n_{i}$ and the charge $c(B_{i}) = \bigO_{d,z}\paren{n_{i}^{(d-1)/(d+1)}\log n}$ equal to the cost of its representation by \Cref{thm:rep}.
  The overlap bound controls the ply of the full cluster balls, so the biweighted sphere separator gives a sphere whose cutting balls have total representation charge 
  \begin{equation*}
    \begin{aligned}
      c(\cB_{\Cut})
      ={}& \bigO_{d}\paren[\Big]{p^{\frac{1}{d}}\paren[\Big]{\sum_{i=1}^{k}c(B_{i})^{\frac{d}{d-1}}}^{\frac{d-1}{d}}} \\
      ={}& \bigO_{d,z}\paren[\Big]{n^{\frac{d-1}{d(d+1)}}(\log n)^{\frac{1}{d}}} \cdot \bigO_{d,z}\paren[\Big]{\paren[\Big]{\sum_{i=1}^{k}n_{i}^{\frac{d}{d+1}}}^{\frac{d-1}{d}}(\log n)} \\
      ={}& \bigO_{d,z}\paren[\Big]{n^{\frac{d-1}{d(d+1)}} \cdot n^{\frac{d - 1}{d}} (\log(n))^{1+\frac{1}{d}}} \\
      ={}& \bigO_{d,z}\paren[\Big]{n^{1-\frac{2}{d(d+1)}}(\log n)^{1+\frac{1}{d}}}.
    \end{aligned}
  \end{equation*}
  To find such a decomposition without knowing the optimal clustering or the separator, we proceed in three steps.

  First, we enumerate candidate families of at most $k$ disjoint clusters whose representations have total size bounded by the stated total charge.
  One candidate is the family of the cutting clusters, namely, the clusters whose balls are cut by the separator.
  By \Cref{thm:rep}, each representation consists of a convex polytope specified by its halfspaces and a set of outliers.
  Halfspaces induce only $n^{\bigO_{d}(1)}$ subsets of $X$, so these families can be enumerated in $2^{\logO_{d,z}\paren{n^{1-2/(d(d+1))}}}$ time.

  Second, after removing a candidate family, we enumerate the partitions of the remaining points induced by balls.
  For fixed dimension $d$, there are $n^{\bigO_{d}(1)}$ such partitions, and they can be enumerated in polynomial time by \Cref{lem:sides}.
  Let $X_{1}$ and $X_{2}$ be the two sides of a candidate partition.
  We retain only partitions in which each side has at most $\frac{d+1}{d+2} n$ points.
  By \Cref{thm:bisep}, the partition induced by the separator satisfies this condition.

  Finally, we enumerate the center budgets $k_{1}$ and $k_{2}$ for the two sides and recurse on $(X_{1},k_{1})$ and $(X_{2},k_{2})$.
  The budgets are chosen so that, together with the centers used by the enumerated clusters, they do not exceed $k$.
  The algorithm returns the best solution over all choices.
  A subinstance with at most as many points as its center budget can be solved in polynomial time by placing a center at each point.

  Writing $T(n)$ for the maximum running time on an instance with at most $n$ points, we obtain
  \begin{equation*}
    T(n)\le 2^{\logO_{d,z}\paren{n^{1-\frac{2}{d(d+1)}}}} \paren[\Big]{2T\paren[\Big]{\frac{d+1}{d+2}n}+n^{\bigO_{d}(1)}},
  \end{equation*}
  which gives $T(n)=2^{\logO_{d,z}\paren{n^{1-2/(d(d+1))}}}$.

  To obtain a faster algorithm, we group the optimal clusters into $\bigO\paren{\log n}$ bins by size scale and apply the overlap bound
  separately to each bin.
  This gives a tighter bound on the total representation charge of the cutting balls and reduces the number of candidate families.
  We present the improved algorithm in \Cref{sec:dc algo}.

    \subsection{The divide-and-conquer algorithm}
    \label{sec:dc algo}

    In this subsection, we present a faster algorithm for \kzclustering in $\mathbb{R}^{d}$ running in $2^{\logO_{d,z}(n^{1-1/d})}$ time.
    The algorithm uses the same divide-and-conquer framework of \Cref{subsec:biweightedsep}, but group the optimal clusters into bins by size scale and apply the overlap bound separately to each bin.
    This gives a tighter bound on the total representation charge of the \emph{cutting clusters}, namely, the clusters whose full cluster balls are cut by the separator.
    Consequently, we can enumerate fewer candidate families for these clusters at each recursive step.

    \paragraph*{Bounding the charge by logarithmic binning.}

    We use the logarithmic binning argument to obtain a tighter bound on the total representation charge of the cutting clusters.
    Specifically, we group the optimal clusters by size into $\bigO\paren{\log n}$ bins, with cluster sizes within each bin differing by at most a factor of two.
    Denote by $\cB_{j}$ the subfamily of full cluster balls whose clusters have sizes in $[b_{j}/2,b_{j})$.
    Let $\bar{n}_{j}$ be the total number of points in these clusters; then $\card{\cB_{j}}\le\frac{2\bar{n}_{j}}{b_{j}}$.
    For fixed $\bar{n}_{j}$, larger size scales give larger charge and ply bounds but allow fewer clusters in the bin.
    We exploit this tradeoff by analyzing the cutting charge separately in each bin, using the same random sphere from the construction of \Cref{thm:bisep} for all bins.
    Summing the expected cutting charges over all bins yields the following lemma.

    \begin{lemma}[Improved separator charge bound]
      \label{lem:charge}
      Let $C_{1},C_{2},\ldots,C_{t}$ be an optimal clustering of an instance $(X,k)$ with $\card{X}=n\ge2$ and $n_{i}=\card{C_{i}}$.
      Let $\cB=\set{B_{1},B_{2},\ldots,B_{t}}$ be its full cluster balls, with weights $w(B_{i})=n_{i}$ and representation charges $c(B_{i})=\bigO_{d,z}\paren{n_{i}^{\paren{d-1}/\paren{d+1}}\log n}$.
      There exists a sphere $\Sigma$ such that
      \begin{equation*}
        w\paren{\cB_{\In}\paren{\Sigma}}\le\frac{d+1}{d+2}n,\qquad
        w\paren{\cB_{\Out}\paren{\Sigma}}\le\frac{d+1}{d+2}n,
      \end{equation*}
      and
      \begin{equation*}
        c\paren{\cB_{\Cut}\paren{\Sigma}}=\bigO_{d,z}\paren[\Big]{n^{1-\frac{1}{d}}(\log n)^{1+\frac{2}{d}}}.
      \end{equation*}
    \end{lemma}

    \begin{proof}
      Let $h=\floor[\big]{\log_{2}n}+1$.
      For each size scale $b_{j}=2^{j}$ with $j\in\bracket{h}$, define the $j$th bin of full cluster balls by $\cB_{j}=\set{B_{i}\in\cB:b_{j}/2\le n_{i}<b_{j}}$.
      Let $t_{j}=\card{\cB_{j}}$ be the size of the $j$th bin and $\bar{n}_{j}=\sum_{i \colon B_{i}\in\cB_{j}}n_{i}$ be the total number of points in the clusters of this bin.
      Thus we have $\sum_{j\in\bracket{h}}\bar{n}_{j}=n$ and $t_{j}\le2\bar{n}_{j}/b_{j}$.
      Applying \Cref{lem:ply} with the subfamily $\cB_{j}$ of full cluster balls whose clusters have size at most $b_{j}$, the balls in $\cB_{j}$ form a $p_{j}$-ply family with
      \begin{equation*}
        p_{j}=\bigO_{d,z}\paren[\Big]{b_{j}^{\frac{d-1}{d+1}}\log b_{j}}.
      \end{equation*}

      Recall the sphere construction from the proof of \Cref{thm:bisep}, let $\hat{R}$ be the minimum radius of a ball containing at least $\frac{1}{d+2}n$ representatives and let $\lambda=1+\frac{1}{4d^{2}}$.
      If $\hat{R}>0$, choose $R$ uniformly from $\bracket[\big]{\hat{R},\lambda\hat{R}}$ and use the same balanced sphere $\Sigma=\Sigma_{R}$ for every bin.
      Restrict the cutting-charge calculation to the balls in $\cB_{j}$, the cutting probabilities are unchanged, and the balls in this bin have ply at most $p_{j}$.
      Since the total charge of the balls in the $j$th bin equasl to $c\paren{\cB_{j}\cap\cB_{\Cut}\paren{\Sigma}}$, the volume bound~\eqref{eq:vol-bound} and H\"older's inequality give
      \begin{equation*}
        \mathbb{E}\bracket[\big]{c(\cB_{j}\cap\cB_{\Cut}\paren{\Sigma})}
        \le\bigO_{d}\paren[\bigg]{p_{j}^{\frac{1}{d}}\paren[\Big]{\sum_{B_{i}\in\cB_{j}}c(B_{i})^{\frac{d}{d-1}}}^{\frac{d-1}{d}}}.
      \end{equation*}
      If $\hat{R}=0$, the construction in the proof of \Cref{thm:bisep} selects a balanced sphere cutting precisely the balls containing the center of the minimum-radius ball.
      At most $p_{j}$ such balls belong to $\cB_{j}$, so H\"older's inequality gives the same bound in this case.

      Substituting $p_{j}=\bigO_{d,z}\paren[\Big]{b_{j}^{\paren{d-1}/\paren{d+1}}\log b_{j}}$ and $c(B_{i})=\bigO_{d,z}\paren[\Big]{b_{j}^{\paren{d-1}/\paren{d+1}}\log n}$, we obtain
      \begin{equation*}
        \begin{aligned}
          \mathbb{E}\bracket[\big]{c(\cB_{j}\cap\cB_{\Cut}\paren{\Sigma})}
          \leq{}&\bigO_{d,z}\paren[\Big]{b_{j}^{\frac{d-1}{d(d+1)}} \paren{\log b_{j}}^{\frac{1}{d}} \cdot t_{j}^{\frac{d-1}{d}} b_{j}^{\frac{d-1}{d+1}}\log n} \\
          \leq{}&\bigO_{d,z}\paren[\Big]{b_{j}^{\frac{d-1}{d}}t_{j}^{\frac{d-1}{d}}\log n\,\paren{\log b_{j}}^{\frac{1}{d}}} \\
          \leq{}&\bigO_{d,z}\paren[\Big]{\bar{n}_{j}^{\frac{d-1}{d}}\log n\,\paren{\log b_{j}}^{\frac{1}{d}}}.
        \end{aligned}
      \end{equation*}
      where the second inequalit uses $t_{j}\le2\bar{n}_{j}/b_{j}$.

      Summing over the bins and using linearity of expectation, we have
      \begin{equation*}
        \begin{aligned}
          \mathbb{E}\bracket[\Big]{\sum_{j\in\bracket{h}}c(\cB_{j}\cap\cB_{\Cut}\paren{\Sigma})}
          &\le\bigO_{d,z}\paren[\Big]{\log n\sum_{j\in\bracket{h}}\bar{n}_{j}^{\frac{d-1}{d}}\paren{\log b_{j}}^{\frac{1}{d}}}\\
          &\le\bigO_{d,z}\paren[\bigg]{\log n\paren[\Big]{\sum_{j\in\bracket{h}}\bar{n}_{j}}^{\frac{d-1}{d}}\paren[\Big]{\sum_{j\in\bracket{h}}\log b_{j}}^{\frac{1}{d}}}\\
          &=\bigO_{d,z}\paren[\Big]{n^{1-\frac{1}{d}}(\log n)^{1+\frac{2}{d}}}.
        \end{aligned}
      \end{equation*}
      The second inequality follows from H\"older's inequality, and the final equality uses $\sum_{j\in\bracket{h}}\bar{n}_{j}=n$ and $\sum_{j\in\bracket{h}}\log b_{j}=\bigO\paren[\big]{\paren{\log n}^{2}}$.
      As a result, some balanced sphere has total cutting charge at most this expectation, proving the claim.
    \end{proof}

    \paragraph*{Enumerating cutting clusters and the two sides.}
    Based on the improved charge bound of \Cref{lem:charge}, we next show that we can enumerate candidates for the family of clusters whose full cluster balls are cut by the separator, as well as candidates for the two sides of the separator.
    Recall that each cluster is represented by a convex polytope specified by its halfspaces, together with a set of outliers.
    We first establish a finite enumeration of halfspace ranges on $X$.
    Here, we assume that the number of input points $n = |X| \geq 2$ and the number of clusters $k \in [n]$; otherwise, the problem can be solved in polynomial time by placing a center at each point.

    \begin{lemma}[Halfspace enumeration]
      \label{lem:haflspace}
      There is a collection of $n^{\bigO_{d}(1)}$ candidate subsets of $X$ that includes every halfspace range on $X$.
      Moreover, there is an algorithm that enumerates this collection in $n^{\bigO_{d}(1)}$ time and polynomial space.
    \end{lemma}

    \begin{proof}
      Arora et al.~\cite[Theorem~3.17]{AroraGKM16} show that, for a matrix $M$ with $\ell$ columns and rank $r$, all partitions of its columns according to the signs of a linear functional, with zeros included in the nonnegative side, can be enumerated in $\bigO\paren{\ell^{r}(r+2)^{r}}$ time.
      Apply this theorem to the matrix whose columns are $(\vect{x},1)$ for $\vect{x}\in X$; there are $n$ columns, and its rank is at most $d+1$.
      The closed halfspace $\angles{\vect{a},\vect{x}}\le b$ corresponds exactly to the columns on which the linear functional with coefficient vector $(-\vect{a},b)$ is nonnegative.
      Thus, enumerating these partitions and outputting their nonnegative sides lists every halfspace range in $n^{\bigO_{d}(1)}$ time and polynomial space.
    \end{proof}

    Clearly, each outlier can be chosen from the $n$ input points, and \Cref{lem:haflspace} shows that all candidate halfspace ranges can be enumerated in $n^{\bigO_{d}(1)}$ time.
    Together with the bound on the total number of halfspaces and outliers from \Cref{lem:charge}, this gives an enumeration time of $2^{\bigO_{d,z}\paren{n^{1-1/d}(\log n)^{2+2/d}}}$ for these candidate families, as formalized in \Cref{lem:enum}.

    \begin{lemma}[Cutting cluster enumeration]
      \label{lem:enum}
      There is a collection of $2^{\bigO_{d,z}\paren{n^{1-1/d}(\log n)^{2+2/d}}}$ candidate families of at most $k$ disjoint nonempty clusters, one of which consists of the clusters whose full cluster balls are cut by a balanced sphere separator of an optimal clustering of the instance $(X,k)$.
      Moreover, there is an algorithm that enumerates this collection in time $2^{\bigO_{d,z}\paren{n^{1-1/d}(\log n)^{2+2/d}}}$ and polynomial space.
    \end{lemma}

    \begin{proof}
      Fix an optimal clustering and a balanced sphere supplied by \Cref{lem:charge}.
      The clusters of the cutting balls admit representations using $\bigO_{d,z}\paren{n^{1-1/d}(\log n)^{1+2/d}}$ halfspace inequalities and outliers in total.
      By \Cref{lem:haflspace}, there are $n^{\bigO_{d}(1)}$ candidate ranges for each halfspace inequality.
      For each halfspace inequality, choose its candidate range, and for each listed point, choose its input index.
      Label each inequality and listed point by one of at most $k \le n$ clusters to enumerate their grouping.
      The bound on their total number therefore gives enumeration time
      \begin{equation*}
        \begin{aligned}
          &\paren[\big]{n^{\bigO_{d}(1)}}^{\bigO_{d,z}\paren{n^{1-\frac{1}{d}}(\log n)^{1+\frac{2}{d}}}}
          \cdot n^{\bigO_{d,z}\paren{n^{1-\frac{1}{d}}(\log n)^{1+\frac{2}{d}}}} \\
          &\qquad\cdot k^{\bigO_{d,z}\paren{n^{1-\frac{1}{d}}(\log n)^{1+\frac{2}{d}}}} \\
          ={}& 2^{\bigO_{d,z}\paren{n^{1-\frac{1}{d}}(\log n)^{2+\frac{2}{d}}}},
        \end{aligned}
      \end{equation*}
      where the first term enumerates the candidate halfspace ranges, the second term enumerates the outliers, and the last term enumerates their cluster assignments.

      Finally we do the sanity checks to ensure that the enumerated families contains no empty or intersecting clusters, and that the number of clusters does not exceed $k$.
      \Cref{lem:charge} guarantees the collection contains the desired family of clusters.
      These checks take polynomial time per description and do not change the bound.
      Finally, generate and output the candidate families one at a time; each description and the subsets it defines occupy polynomial space.
      This proves the lemma.
    \end{proof}

    Next, we enumerate candidate partitions of $X$ induced by closed balls.

    \begin{lemma}[Ball range enumeration]
      \label{lem:sides}
      There is a collection of $n^{\bigO_{d}(1)}$ candidate ordered partitions of $X$ that includes every partition into the points inside and outside a closed ball.
      Moreover, there is an algorithm that enumerates this collection in $n^{\bigO_{d}(1)}$ time and polynomial space.
    \end{lemma}
    \begin{proof}
      Consder the followng system of $n$ expressions $\norm{\vect{x} - \vect{o}}^{2} - R^{2}$ for $\vect{x}\in X$.
      The sign of this system determines which points lie inside $\ball{\vect{o}}{R}$.
      Since
      \begin{equation*}
        \norm{\vect{x} - \vect{o}}^{2} -R^{2}
        =\norm{\vect{x}}^{2}-2\angles{\vect{o},\vect{x}}+(\norm{\vect{o}}^{2}-R^{2}),
      \end{equation*}
      this is a linear system with $d+1$ variables $(\vect{o}, \norm{\vect{o}}^{2} - R^{2})$.
      Thus, these expressions then define $n$ affine hyperplanes in $d+1$ variables.

      Apply \Cref{lem:haflspace} to the point set $\set{(\vect{x},\|\vect{x}\|^{2}):\vect{x}\in X}\subseteq\mathbb{R}^{d+1}$.
      Every ball range on $X$ corresponds to a halfspace range on this set.
      Thus, the required partitions are included in a collection that can be enumerated in $n^{\bigO_{d}(1)}$ time and polynomial space.

      For each region, choose the points with negative expressions in $X_{1}$ and the remaining points in $X_{2}$.
      Note that the choosing points need not correspond to a valid ball, since additional candidates are allowed as long as every ball-induced partition is included.
      Any clustering obtained from such a partition using at most $k$ centers is still feasible for $(X,k)$ and hence cannot have cost below the optimum.

      Any target closed ball can be enlarged slightly so that all its included points lie strictly inside and no excluded point is admitted.
      Thus every required partition occurs among these candidates.
      Extra candidates are harmless, since the algorithm evaluates the actual partitions they produce.
    \end{proof}

    Using \Cref{lem:enum,lem:sides}, we can enumerate all candidate families of cutting clusters and all candidate partitions of the remaining points into two sides.
    We now describe the whole algorithm, called \texttt{SphSep}, based on the sphere-separator framework.

    \paragraph*{The sphere-separator algorithm.}
    
    Algorithm~\ref{alg:dc} describes $\texttt{SphSep}(X,k)$ for an instance $(X,k)$ with $n=\card{X}$ and returns an optimal center set together with its cost.
    The exponent $z\ge2$ remains fixed throughout the recursion.
    We allow $k=0$ and $n=0$ to cover recursive subinstances.
    If $k\ge n$, the algorithm returns $(X,0)$; otherwise, $k=0$ is infeasible.
    For $k=1$, it obtains an optimal center and its cost from the oracle in \Cref{ass:base}.

    The algorithm then enumerates candidate families of cutting clusters by \Cref{lem:enum} and candidate partitions of the remaining points into two sides by \Cref{lem:sides}.
    For each candidate family, it uses the same oracle to compute an optimal center and cost for each enumerated cluster.
    For each candidate partition, it allocates the remaining center budget to the two sides and recurses, receiving both a center set and an optimal cost from each call.
    It compares candidates by summing the oracle costs of the enumerated clusters and the two recursive costs.
    This sum is the cost of the candidate partition and may exceed the nearest-center cost of the combined center set.
    The algorithm returns the center set and value of a candidate with the smallest sum.

    \begin{algorithm}[H]
      \caption{$\texttt{SphSep}(X,k)$: sphere-separator algorithm for \kzclustering}
      \label{alg:dc}
      \KwIn{A point set $X\subseteq\mathbb{R}^{d}$ and an integer $k\ge0$.}
      \KwOut{An optimal center set $M$ of at most $k$ centers and its cost $\opt$; $(\bot,+\infty)$ if infeasible.}
      $(M,\opt)\gets(\bot,+\infty)$\;
      \If{$k\ge n$}{\Return $(X,0)$\;}
      \If{$k=1$}{
        Obtain $\vect{\mu}_{z}\paren{X}$ and $\cost_{z}\paren{X}$ from the oracle in \Cref{ass:base}\;
        \Return $(\set{\vect{\mu}_{z}\paren{X}},\cost_{z}\paren{X})$\;
      }
      \ForEach{candidate family $C_{1},C_{2},\ldots,C_{k'}$ from \Cref{lem:enum}}{
        Obtain $\vect{\mu}_{z}\paren{C_{i}}$ and $\cost_{z}\paren{C_{i}}$ from the oracle for each $1\le i\le k'$\;
        \ForEach{candidate partition $(X_{1},X_{2})$ of $X\setminus\bigcup_{i=1}^{k'}C_{i}$ from \Cref{lem:sides}, with $\card{X_{1}},\card{X_{2}}\le\frac{d+1}{d+2}n$}{
          \ForEach{pair of integers $k_{1},k_{2}\ge0$ with $k_{1}+k_{2}\le k-k'$}{
            $(M_{1},\opt_{1})\gets\texttt{SphSep}(X_{1},k_{1})$ and $(M_{2},\opt_{2})\gets\texttt{SphSep}(X_{2},k_{2})$\;
            \If{$M_{1}\ne\bot$ and $M_{2}\ne\bot$}{
              $\opt'\gets\sum_{i=1}^{k'}\cost_{z}\paren{C_{i}}+\opt_{1}+\opt_{2}$\;
              \If{$\opt'<\opt$}{
                $M\gets\set{\vect{\mu}_{z}\paren{C_{i}}:1\le i\le k'}\cup M_{1}\cup M_{2}$ and $\opt\gets\opt'$\;
              }
            }
          }
        }
      }
      \Return $(M,\opt)$\;
    \end{algorithm}

    Finally, we show the correctness and running time of the algorithm.

    \begin{lemma}[Sphere separator algorithm]
      \label{thm:improved}
      Under \Cref{ass:base}, the algorithm $\texttt{SphSep}(X,k)$ returns an optimal center set together with the optimal cost for \kzclustering in $\mathbb{R}^{d}$ in time $2^{\bigO_{d,z}\paren{n^{1-1/d}(\log n)^{2+2/d}}}$ and polynomial working space outside the oracle, counting each oracle call as one step.
    \end{lemma}
    \begin{proof}
      We argue by induction on $n$, since every recursive subinstance has fewer points.
      The cases $k\ge n$ and $k=1$ are immediate.
      If $k=0<n$, only the empty cluster family is enumerated, and every retained partition has a nonempty zero-budget side, which is infeasible by induction; hence the initialized pair is returned.
      Otherwise, every finite candidate value is an assignment cost using at most $k$ centers and is therefore at least the optimum.
      By \Cref{lem:enum,lem:sides} and the budget enumeration, some choice matches the cutting clusters and two sides of an optimal clustering.
      By induction, the recursive costs are no greater than the contributions of the corresponding optimal clusters, and the oracle gives the exact cutting-cluster costs.
      Hence this choice has value at most the optimum, proving that both $M$ and $\opt$ are optimal.

      Counting each oracle call as one step, \Cref{lem:enum,lem:sides} give the following recurrence for the maximum running time $T(n)$ on instances with at most $n$ points:
      \begin{equation*}
        \begin{aligned}
          T(n)\le{}&
          2^{\bigO_{d,z}\paren{n^{1-\frac{1}{d}}(\log n)^{2+\frac{2}{d}}}}
          \cdot n^{\bigO_{d}(1)}
          \cdot n^{2}
          \paren[\Big]{2T\paren[\Big]{\frac{d+1}{d+2}n}+n^{\bigO_{d}(1)}}\\
          ={}&
          2^{\bigO_{d,z}\paren{n^{1-\frac{1}{d}}(\log n)^{2+\frac{2}{d}}}}
          \paren[\Big]{2T\paren[\Big]{\frac{d+1}{d+2}n}+n^{\bigO_{d}(1)}}.
        \end{aligned}
      \end{equation*}
      The first term counts the candidate cluster families, the second counts the partitions of the remaining points, and the third bounds the center-budget allocations, since $k<n$.
      Since $1-1/d>0$, geometric decay of the subinstance sizes gives $T(n)=2^{\bigO_{d,z}\paren{n^{1-1/d}(\log n)^{2+2/d}}}$.
      Processing candidates one at a time along a recursion of depth $\bigO_{d}\paren{\log n}$ uses polynomial working space outside the oracle.
    \end{proof}

    We now obtain \Cref{thm:main,thm:kz} as consequences of \Cref{thm:improved}.
    For \kmeans, computing each centroid and its cost implements the oracle in linear time and polynomial space, without changing the stated bounds.
    For general $z\ge2$, we use the oracle in \Cref{ass:base}, counting each call as one step and measuring working space outside the oracle.

    \mainresult*

    For rational inputs, we obtain the following bit-complexity bound.

    \begin{corollary}[Bit complexity]
      \label{cor:bit}
      For every fixed integer $d\ge2$, there is a deterministic algorithm that, given a nonempty set $X\subseteq\mathbb{Q}^{d}$ of $n$ points and a positive integer $k$, computes an optimal solution to continuous \kmeans{} in $2^{\bigO_{d}\paren{n^{1-1/d}(\log n)^{2+2/d}}}L^{\bigO(1)}$ bit operations using polynomial space, where $L$ is the total binary encoding length of the input.
    \end{corollary}
    \begin{proof}
      Implement the enumerations in \Cref{lem:haflspace,lem:sides} using rational linear-feasibility tests in fixed dimension.
      Their coefficients use only input coordinates and squared norms, so these tests have polynomial bit complexity.
      For \kmeans, each cluster center is its centroid, and its cost is
      \begin{equation*}
        \cost_{2}\paren{C}=\sum_{\vect{x}\in C}\norm{\vect{x}}^{2}-\frac{1}{\card{C}}\norm[\Big]{\sum_{\vect{x}\in C}\vect{x}}^{2}.
      \end{equation*}
      The centroids and candidate clustering costs therefore have binary encoding length polynomial in $L$.
      Thus candidate generation, centroid computation, and exact cost comparison incur only a polynomial overhead in $L$, without changing the number of candidates in \Cref{thm:improved}.
      Processing candidates one at a time also preserves polynomial space, proving the result.
    \end{proof}

    \kzresult*

 \section{The Proofs of the Geometric Tools}
  \label{sec:geomproofs}

  In this section, we prove the geometric lemmas used in the analysis of the subroutines.
  We first establish two estimates for fixed $z\ge2$.
  We then prove the compact cluster representation theorem (\Cref{thm:rep}) and the overlap bound (\Cref{lem:ply}) used in \Cref{sec:subalg}.

  \subsection{Center displacement and exchange}
  \label{sec:centers}

  \begin{lemma}[Center displacement]
    \label{lem:shift}
    Let $C\subseteq\mathbb{R}^{d}$ be a nonempty finite set, let $z\ge2$, and put $R=\max_{\vect{x}\in C}\norm{\vect{x}-\vect{\mu}_{z}\paren{C}}$.
    If $z\geq2$, then every $\vect{\mu}'\in\mathbb{R}^{d}$ satisfies
    \begin{equation*}
      \begin{aligned}
      0
      \le\sum_{\vect{x}\in C}\norm{\vect{x}-\vect{\mu}_{z}\paren{C}-\vect{\mu}'}^{z}-\cost_{z}\paren{C}
      \le{}&\frac{z(z-1)}{2}\norm{\vect{\mu}'}^{2}\sum_{\vect{x} \in C}\paren[\big]{\norm{\vect{x}-\vect{\mu}_{z}\paren{C}}+\norm{\vect{\mu}'}}^{z-2} \\
      \le{}&\frac{z(z-1)}{2}\card{C}\paren[\big]{R+\norm{\vect{\mu}'}}^{z-2}\norm{\vect{\mu}'}^{2}. 
      \end{aligned}
    \end{equation*}
    In particular, for $z=2$, we have the exact identity
    \begin{equation*}
      \sum_{\vect{x}\in C}\norm{\vect{x}-\vect{\mu}_{z}\paren{C}-\vect{\mu}'}^{2}-\cost\paren{C}
      =\card{C}\norm{\vect{\mu}'}^{2}.
    \end{equation*}
  \end{lemma}

  \begin{proof}
    We use the convention $0^{0}=1$.
    The derivative of the total cost at its minimizer $\vect{\mu}_{z}\paren{C}$ is zero, since otherwise a small displacement in a suitable direction would decrease the cost.
    Hence $\sum_{\vect{x}\in C}\norm{\vect{x}-\vect{\mu}_{z}\paren{C}}^{z-2}\paren{\vect{x}-\vect{\mu}_{z}\paren{C}}=\vect{0}$.
    Expanding the squares and using this equality gives the weighted squared-distance identity
    \begin{equation}
      \label{eq:weighted-id}
      \sum_{\vect{x}\in C}\norm{\vect{x}-\vect{\mu}_{z}\paren{C}}^{z-2}\paren[\big]{\norm{\vect{x}-\vect{\mu}_{z}\paren{C}-\vect{\mu}'}^{2}-\norm{\vect{x}-\vect{\mu}_{z}\paren{C}}^{2}}=\norm{\vect{\mu}'}^{2}\sum_{\vect{x}\in C}\norm{\vect{x}-\vect{\mu}_{z}\paren{C}}^{z-2}.
    \end{equation}
    For each $\vect{x}\in C$, put $u=\norm{\vect{x}-\vect{\mu}_{z}\paren{C}}$ and $v=\norm{\vect{x}-\vect{\mu}_{z}\paren{C}-\vect{\mu}'}$.
    Since $\abs{v-u}\le\norm{\vect{\mu}'}$, Taylor's theorem for the function $(\cdot)^{z}$ gives
    \begin{equation*}
      \begin{aligned}
        v^{z}-u^{z}
        &\le zu^{z-1}\paren{v-u}+\frac{z(z-1)}{2}\paren[\big]{u+\norm{\vect{\mu}'}}^{z-2}\paren{v-u}^{2}\\
        &\le\frac{z}{2}u^{z-2}\paren{v^{2}-u^{2}}+\frac{z}{2}\paren[\Big]{(z-1)\paren[\big]{u+\norm{\vect{\mu}'}}^{z-2}-u^{z-2}}\norm{\vect{\mu}'}^{2},
      \end{aligned}
    \end{equation*}
    where the second inequality uses $2u\paren{v-u}=v^{2}-u^{2}-\paren{v-u}^{2}$ and the nonnegativity of the combined coefficient of $\paren{v-u}^{2}$.
    Summing over $C$ and applying the weighted identity~\eqref{eq:weighted-id} to cancel the $u^{z-2}$ terms, we obtain
    \begin{equation*}
      \sum_{\vect{x}\in C}\norm{\vect{x}-\vect{\mu}_{z}\paren{C}-\vect{\mu}'}^{z}-\cost_{z}\paren{C}
      \le\frac{z(z-1)}{2}\norm{\vect{\mu}'}^{2}\sum_{\vect{x}\in C}\paren[\big]{\norm{\vect{x}-\vect{\mu}_{z}\paren{C}}+\norm{\vect{\mu}'}}^{z-2}.
    \end{equation*}
    Using $\norm{\vect{x}-\vect{\mu}_{z}\paren{C}}\le R$ gives the second upper bound.
    The lower bound follows from the optimality of $\vect{\mu}_{z}\paren{C}$.
    For $z=2$, the equality holds.
  \end{proof}

  \begin{lemma}[Swap optimality]
    \label{lem:exchange}
    Fix a set of optimal clustering centers $M^{*}=\set{\vect{\mu}_{1}^{*},\vect{\mu}_{2}^{*},\ldots,\vect{\mu}_{k}^{*}}$ and corresponding clusters $C_{1},C_{2},\ldots,C_{k}$.
    For any $i\ne j$, $X'\subseteq X$, and $\vect{\mu'}\in\mathbb{R}^{d}$, the following hold.
    \begin{enumerate}
      \item[(a)] The saving from assigning $X'$ to $\vect{\mu'}$ is at most the increase from reassigning $C_{i}\setminus X'$ to their nearest remaining centers:
      \begin{equation*}
        \sum_{\vect{x}\in X'}\paren[\big]{\cost_{z}\paren{\vect{x},M^{*}}-\norm{\vect{x}-\vect{\mu'}}^{z}}
        \le\sum_{\vect{x}\in C_{i}\setminus X'}\paren[\Big]{\cost_{z}\paren{\vect{x},M^{*}\setminus\set{\vect{\mu}_{i}^{*}}}-\norm{\vect{x}-\vect{\mu}_{i}^{*}}^{z}}.
      \end{equation*}
      \item[(b)] If all reassigned points use $\vect{\mu}_{j}^{*}$, then
      \begin{equation*}
        \sum_{\vect{x}\in X'}\paren[\big]{\cost_{z}\paren{\vect{x},M^{*}}-\norm{\vect{x}-\vect{\mu'}}^{z}}
        \le\sum_{\vect{x}\in C_{i}}\norm{\vect{x}-\vect{\mu}_{j}^{*}}^{z}-\cost_{z}\paren{C_{i}}.
      \end{equation*}
      \item[(c)] In particular, if the points of $X'$ are assigned to $\vect{0}$, then
      \begin{equation*}
        \sum_{\vect{x}\in X'}\paren[\big]{\norm{\vect{x}}^{z}-\norm{\vect{x}-\vect{\mu'}}^{z}}
        \le\sum_{\vect{x}\in C_{i}}\norm{\vect{x}-\vect{\mu}_{j}^{*}}^{z}-\cost_{z}\paren{C_{i}}.
      \end{equation*}
    \end{enumerate}
  \end{lemma}
  \begin{proof}
    Replace $\vect{\mu}_{i}^{*}$ by $\vect{\mu'}$, assign $X'$ to $\vect{\mu'}$, and reassign each point of $C_{i}\setminus X'$ to a nearest center in $M^{*}\setminus\set{\vect{\mu}_{i}^{*}}$.
    Keep all other point assignments unchanged.
    The resulting assignment uses at most $k$ centers, so optimality gives (a).
    Each reassignment increment is nonnegative and is at most the increment from assigning the point to $\vect{\mu}_{j}^{*}$; extending the sum to all of $C_{i}$ proves (b).
    Part (c) follows from (b), since $\cost_{z}\paren{\vect{x},M^{*}}=\norm{\vect{x}}^{z}$ whenever $\vect{x}$ is assigned to $\vect{0}$.
  \end{proof}
 
 \subsection{The proof of the compact cluster representation}
  \label{sec:rep}

  Throughout this subsection, fix an optimal center set $M^{*}$ for an instance $(X,k)$ of \kzclustering in $\mathbb{R}^{d}$ with $d\ge2$ and $z\ge2$, let $C$ be one of its clusters with $\card{C}\ge2$, and translate its center to the origin.
  We also write $V = \cell_{M^{*}}\paren{\vect{0}}$ for its Voronoi cell and $\partial V$ for its boundary.
  We assume $C\ne X$, since otherwise \Cref{thm:rep} is trivial by taking $P$ to be a box containing $X$ and $\Omega=\varnothing$.
  Because $\card{C}\ge2$ and the points of $X$ are distinct, the optimal cost is positive, so $k<n$ and \Cref{lem:strict} applies; in particular, $\card{M^{*}}\ge2$ with distinct centers and $(X\setminus C)\cap V=\varnothing$.

  The Voronoi cell $V$ may have many facets, so we seek a polytope $P\subseteq V$ with few facets that omits few points of $C$; listing the omitted cluster points as outliers then gives an exact representation.
  This subsection primarily proves the following two lemmas, which generalize the two informal lemmas in the technical overview, \Cref{lem:overview-outliers,lem:overview-polytope}, to fixed dimension $d\ge2$ and $z\ge2$ while sharpening the outlier bound from $n$ to $\card{C}$.

  \begin{lemma}[Boundary sparsity]
    \label{lem:rep-outliers}
    For every $0<\delta\le1/4$, at most $\bigO_{d,z}\paren{\delta\card{C}\log\card{C}}$ points $\vect{x}\in C$ satisfy $\norm{\vect{x}-\vect{\mu}}^{2} < \paren{1+\delta}\norm{\vect{x}}^{2}$ for some $\vect{\mu}\in M^{*}\setminus\set{\vect{0}}$.
  \end{lemma}

  \begin{lemma}[Inner Voronoi approximation]
    \label{lem:rep-polytope}
    Let $M\subseteq\mathbb{R}^{d}$ be a finite set of at least two distinct centers with $\vect{0}\in M$, and let $V=\cell_{M}\paren{\vect{0}}$.
    For every $0<\delta\le1/4$, there exists a convex polytope $P\subseteq V$ with $\bigO_{d}\paren{\delta^{-(d-1)/2}\log\paren{1/\delta}}$ facets that contains every point $\vect{z}\in\mathbb{R}^{d}$ satisfying
    \begin{equation*}
      \norm{\vect{z}-\vect{\mu}}^{2} \ge \paren{1+\delta}\norm{\vect{z}}^{2}
      \qquad\text{for all }\vect{\mu}\in M\setminus\set{\vect{0}}.
    \end{equation*}
  \end{lemma}

  Assuming \Cref{lem:rep-outliers,lem:rep-polytope}, \Cref{thm:rep} follows immediately by balancing the parameter $\delta$.

  \compactclusterrepresentation*
  \begin{proof}
    With $C$ and $V=\cell_{M^{*}}\paren{\vect{0}}$ as fixed above, set $\delta=\frac{1}{4}\card{C}^{-2/(d+1)}$.
    Since $\card{C}\ge2$, we have $0<\delta\le1/4$ and $\log\paren{1/\delta}=\frac{2}{d+1}\log\card{C}+2=\bigO\paren{\log\card{C}}$.
    Applying \Cref{lem:rep-polytope} to $M^{*}$ with this choice of $\delta$ gives a convex polytope $P\subseteq V$ with
    \begin{equation*}
      \bigO_{d}\paren[\Big]{\delta^{-(d-1)/2}\log\frac{1}{\delta}}
      =\bigO_{d}\paren[\big]{\card{C}^{\frac{d-1}{d+1}}\log\card{C}}
    \end{equation*}
    facets that contains every point $\vect{z}\in\mathbb{R}^{d}$ satisfying $\norm{\vect{z}-\vect{\mu}}^{2}\ge\paren{1+\delta}\norm{\vect{z}}^{2}$ for all $\vect{\mu}\in M^{*}\setminus\set{\vect{0}}$.
    Put $\Omega=C\setminus P$.
    Since $P\subseteq V$ and $(X\setminus C)\cap V=\varnothing$, we have $X\cap P\subseteq C$, and therefore $C=\paren{X\cap P}\cup\Omega$.
    Moreover, every point $\vect{x}\in\Omega=C\setminus P$ lies outside $P$ and thus satisfies $\norm{\vect{x}-\vect{\mu}}^{2}<\paren{1+\delta}\norm{\vect{x}}^{2}$ for some $\vect{\mu}\in M^{*}\setminus\set{\vect{0}}$.
    By \Cref{lem:rep-outliers},
    \begin{equation*}
      \card{\Omega}
      =\bigO_{d,z}\paren{\delta\card{C}\log\card{C}}
      =\bigO_{d,z}\paren[\big]{\card{C}^{\frac{d-1}{d+1}}\log\card{C}}.
    \end{equation*}
    Combining the bounds on the number of facets of $P$ and on $\card{\Omega}$ completes the proof.
  \end{proof}

  We next prove \Cref{lem:rep-outliers,lem:rep-polytope} using a convex body formed by the intersection of Apollonius balls.
  We approximate this body from the outside by a polytope  using Dudley's construction, while bounding the number of cluster points outside it by
$\bigO_{d,z}\paren{\delta\card{C}\log\card{C}}$ through reassignment to nearby centers.

  More specifically, we define the convex set
 \begin{equation*}
  K=\bigcap_{\vect{\mu}\in M^{*}\setminus\set{\vect{0}}}
  \set{\vect{x}\in\mathbb{R}^{d}:
  \norm{\vect{x}-\vect{\mu}}^{2}
  \ge (1+\delta)\norm{\vect{x}}^{2}}.
 \end{equation*}
  This set is the intersection of Apollonius balls around the origin, one for each other optimal center.
  We use Dudley's construction to obtain a polytope $P$ between $K$ and $V$ with
$\bigO_{d}\paren{\delta^{-(d-1)/2}\log(1/\delta)}$ facets and only $\bigO_{d,z}\paren{\delta\card{C}\log\card{C}}$ cluster points outside $K$.

  Distances from the cluster center may vary greatly within a cluster, so an approximation at the largest scale can be too coarse for points near the center.
  We therefore consider the annuli $r/2<\norm{\vect{x}}\le r$ separately.

  To prove \Cref{lem:rep-outliers}, \Cref{lem:radius} gives a lower bound on the scales we need to consider.
  Together with the cluster radius, this limits the number of scales to $\bigO_z(\log\card{C})$.
  In \Cref{lem:annulus}, we reassign a subset of points in each annulus, chosen so that the same coordinate dominates with the same sign, to their respective nearby centers.
  Comparing the reassignment cost with the saving from reassigning the center of the remaining cluster points yields an upper bound on the number of such points.

  To prove \Cref{lem:rep-polytope}, we use a local form of Dudley's approximation theorem~\cite{Dudley} (\Cref{lem:approx}) together with a scale-proportional gap bound (\Cref{lem:boundary}) between the boundary $\partial V$ of the Voronoi cell and the convex set $K$ defined by the inequalities in \Cref{lem:rep-polytope}.
  At each scale $r$, we choose an approximation error proportional to $r$.
  The inner and outer scales of $K$ give $\bigO_d(\log(1/\delta))$ scales.
  Summing the bounds over these scales gives the logarithmic factors in the two lemmas.

  \paragraph*{Proof of \Cref{lem:rep-outliers}.}

  Intuitively, \Cref{lem:rep-outliers} says that only a few cluster points are close to another optimal center within a multiplicative factor of $1+\delta$.
  To prove \Cref{lem:rep-outliers}, we combine two optimality estimates for the cluster $C$: \Cref{lem:radius} gives a lower bound on the distance from the origin to every other optimal center, restricting the points of interest to $\bigO_{z}\paren{\log\card{C}}$ dyadic annuli, and \Cref{lem:annulus} bounds the number of such points in each annulus.

  We first give a lower bound on the distance from the cluster center to any other optimal center in terms of the cluster radius and size.
  If another optimal center were too close, reassigning the cluster to it and moving the original center to a farthest cluster point would decrease the total cost, contradicting optimality.

  \begin{claim}
    \label{lem:radius}
    Suppose $C \ne X$, and let $R=\max_{\vect{x}\in C}\norm{\vect{x}}$.
    Every other optimal center $\vect{\mu}\in M^{*}\setminus\set{\vect{0}}$ satisfies
    \begin{equation*}
      R\le\sqrt{2^{z-3}z(z-1)|C|} \cdot \norm{\vect{\mu}}.
    \end{equation*}
  \end{claim}

  \begin{proof}
    If $\norm{\vect{\mu}}\ge R$, the claim is immediate.
    Otherwise, let $\vect{x}\in C$ be a cluster point with norm $\norm{\vect{x}}=R$.
    Reassign all points of $C$ from $\vect{0}$ to $\vect{\mu}$, then move the center at $\vect{0}$ to $\vect{x}$ and assign $\vect{x}$ to it.
    Apply \Cref{lem:exchange}~(c) to obtain
    \begin{equation*}
      \norm{\vect{x}}^{z}-\norm{\vect{x}-\vect{x}}^{z}
      \le\sum_{\vect{y}\in C}\norm{\vect{y}-\vect{\mu}}^{z}-\cost_{z}\paren{C}.
    \end{equation*}
    The left-hand side is $R^{z}$, so we apply \Cref{lem:shift} with the cluster $C$ with center $\vect{\mu}_{z}\paren{C}=\vect{0}$ and the displacement $\vect{\mu}$ to bound the right-hand side by
    \begin{equation*}
      R^{z}\le\frac{z(z-1)}{2}\card{C}\paren[\big]{R+\norm{\vect{\mu}}}^{z-2}\norm{\vect{\mu}}^{2}
      \le2^{z-3}z(z-1)\card{C}R^{z-2}\norm{\vect{\mu}}^{2}.
    \end{equation*}
    Dividing by $R^{z-2}$ and taking square roots proves the lemma.
  \end{proof}

  Any cluster point $\vect{x}\in C$ satisfying $\norm{\vect{x}-\vect{\mu}}^{2}\le\paren{1+\delta}\norm{\vect{x}}^{2}$ for some other optimal center $\vect{\mu}\in M^{*}\setminus\set{\vect{0}}$ can be reassigned to $\vect{\mu}$ with a small increase in cost.
  \Cref{lem:annulus} compares the cost increase from reassigning a suitable subset with the saving from moving the center of the remaining cluster.
  By optimality, this saving cannot exceed the reassignment increase, which bounds the number of such points in each annulus.

  \begin{claim}
    \label{lem:annulus}
    Let $r>0$ and $0<\delta<1$.
    Let $\Omega\subseteq \set{ \vect{x} \in C : r/2 <\norm{\vect{x}} \le r }$ be a subset of cluster points with length between $r/2$ and $r$.
    Suppose that for every $\vect{x}\in\Omega$ there exists another optimal center $\vect{\mu}\in M^{*}\setminus\set{\vect{0}}$ satisfying $\norm{\vect{x}-\vect{\mu}}^{2} \le (1 + \delta) \norm{\vect{x}}^{2}$, then we have $\card{\Omega}=\bigO_{d,z}\paren{\delta \card{C}}$.
  \end{claim}

  \begin{proof}
    The lemma is immediate if $\Omega=\varnothing$, so assume otherwise.
    The key idea is to reassign points in the same direction and move the center of the remaining cluster in the opposite direction.
    If too many points with norm at least $r/2$ can be reassigned at little additional cost, this would reduce the total cost, contradicting optimality.

    
    Partition $\Omega$ into $2d$ groups by a coordinate of largest absolute value and its sign, breaking ties consistently.
    Fix a nonempty group $G$ of size $\tilde{n}$ and let $\vect{e}$ be its signed coordinate unit vector.
    For every $\vect{x}\in G$, we have $\angles{\vect{x},\vect{e}} \ge \frac{r}{2} \cdot \frac{1}{\sqrt{d}}$, since $\norm{\vect{x}} \geq \frac{r}{2}$.
    Reassign the points in $G$ to their indicated centers satisfying the conditions of the lemma, and move the center at $\vect{0}$ to $-\frac{\varepsilon \tilde{n}r}{\card{C}}\cdot\vect{e}$ to serve the remaining points, where $\varepsilon=1/(2^{z}z\sqrt{d}\paren{3^{z}z^{2}d}^{z-2})$.
    Apply \Cref{lem:exchange}~(a) to obtain
    \begin{equation}
      \label{eq:reassign-bound}
      \begin{aligned}
        \sum_{\vect{x}\in C\setminus G}\paren[\Big]{\norm{\vect{x}}^{z}-\norm[\big]{\vect{x}+\frac{\varepsilon\tilde{n}r}{\card{C}}\cdot\vect{e}}^{z}} \le{}&\sum_{\vect{x}\in G}\paren[\Big]{\cost_{z}\paren{\vect{x},M^{*}\setminus\set{\vect{0}}}-\norm{\vect{x}}^{z}} \\
        \le{}&\sum_{\vect{x}\in G}\paren[\big]{(1+\delta)^{\frac{z}{2}}\norm{\vect{x}}^{z}-\norm{\vect{x}}^{z}} \\
        ={}&\paren[\big]{(1+\delta)^{\frac{z}{2}}-1}\sum_{\vect{x}\in G}\norm{\vect{x}}^{z} \\
        \le{}&z2^{\frac{z}{2}-2}\delta\tilde{n}r^{z}.
      \end{aligned}
    \end{equation}
    For every $\vect{x}\in G$, its indicated center $\vect{\mu}$ satisfies $\cost_{z}\paren{\vect{x},M^{*}\setminus\set{\vect{0}}}\le\norm{\vect{x}-\vect{\mu}}^{z}\le(1+\delta)^{z/2}\norm{\vect{x}}^{z}$, which gives the second inequality.
    The last inequality uses $\norm{\vect{x}}\le r$, $\card{G}=\tilde{n}$, and the mean value theorem applied to $u\mapsto(1+u)^{z/2}$ on $[0,\delta]$, where the derivative is at most $z2^{z/2-2}$.
    Next, convexity gives the following lower bound on the cost increase for the points in $G$ under the same center displacement:
    \begin{equation*}
        \sum_{\vect{x}\in G}\paren[\Big]{\norm[\big]{\vect{x}+\frac{\varepsilon\tilde{n}r}{\card{C}}\cdot\vect{e}}^{z}-\norm{\vect{x}}^{z}} \ge{}\frac{z\varepsilon\tilde{n}r}{\card{C}}\sum_{\vect{x}\in G}\norm{\vect{x}}^{z-2}\angles{\vect{x},\vect{e}}
        \ge{}\frac{z\varepsilon\tilde{n}^{2}r^{z}}{2^{z-1}\sqrt{d}\card{C}}.
    \end{equation*}
    For the whole cluster, apply \Cref{lem:shift} to $C$, whose center is $\vect{\mu}_{z}\paren{C}=\vect{0}$, with displacement $-\frac{\varepsilon\tilde{n}r}{\card{C}}\cdot\vect{e}$ to obtain
    \begin{equation*}
      \begin{aligned}
        \sum_{\vect{x}\in C}\norm[\big]{\vect{x}+\frac{\varepsilon\tilde{n}r}{\card{C}}\cdot\vect{e}}^{z}-\cost_{z}\paren{C} \le{}&\frac{z(z-1)}{2}\paren[\Big]{\frac{\varepsilon\tilde{n}r}{\card{C}}}^{2}\sum_{\vect{x}\in C}\paren[\Big]{\norm{\vect{x}}+\frac{\varepsilon\tilde{n}r}{\card{C}}}^{z-2} \\
        \le{}&\frac{z^{2}\varepsilon^{2}\tilde{n}^{2}r^{2}}{2\card{C}^{2}}\sum_{\vect{x}\in C}\paren[\big]{\norm{\vect{x}}+r}^{z-2},
      \end{aligned}
    \end{equation*}
    where the last inequality uses $\varepsilon\tilde{n}/\card{C}\le1$.
    The saving on $C\setminus G$ equals the increase on $G$ minus the increase on $C$ under this center displacement.
    Combining these estimates with the reassignment bound~\eqref{eq:reassign-bound} gives
    \begin{equation*}
      \begin{aligned}
        z2^{\frac{z}{2}-2}\delta\tilde{n}r^{z} \ge{}&\sum_{\vect{x}\in C\setminus G}\paren[\Big]{\norm{\vect{x}}^{z}-\norm[\big]{\vect{x}+\frac{\varepsilon\tilde{n}r}{\card{C}}\cdot\vect{e}}^{z}} \\
        \ge{}&\frac{z\varepsilon\tilde{n}^{2}r^{z}}{2^{z-1}\sqrt{d}\card{C}}-\frac{z^{2}\varepsilon^{2}\tilde{n}^{2}r^{2}}{2\card{C}^{2}}\sum_{\vect{x}\in C}\paren[\big]{\norm{\vect{x}}+r}^{z-2} \\
        ={}&\frac{\tilde{n}^{2}r^{2}}{2^{2z-1}d\paren{3^{z}z^{2}d}^{z-2}\card{C}^{2}}\paren[\bigg]{\card{C}r^{z-2}-\frac{1}{4\paren{3^{z}z^{2}d}^{z-2}}\sum_{\vect{x}\in C}\paren[\big]{\norm{\vect{x}}+r}^{z-2}}.
      \end{aligned}
    \end{equation*}
    The last equality follows by substituting our choice of $\varepsilon$; the sum bound~\eqref{eq:sum-bound} proved below then makes the subtracted term at most half of the positive term.
    It therefore suffices to prove
    \begin{equation}
      \label{eq:sum-bound}
      \sum_{\vect{x}\in C}\paren{\norm{\vect{x}}+r}^{z-2}\le2\card{C}\paren{3^{z}z^{2}d}^{z-2}r^{z-2}=\bigO_{d,z}\paren{\card{C}r^{z-2}}.
    \end{equation}

    Now, we prove the sum bound~\eqref{eq:sum-bound}.
    Fix a center $\vect{\mu}$ satisfying the reassignment condition for one point $\vect{x} \in \Omega$, and note that $\norm{\vect{x}} \leq r$ by the definition of $\Omega$.
    Thus, the reassignment condition in the lemma gives $\norm{\vect{\mu}} \leq \norm{\vect{x} - \vect{\mu}} + \norm{\vect{x}} \leq (1+\sqrt{1+\delta})r < 3r$.
    We analyze the contributions to the sum separately for points with norm less than $3^{z}zdr$ and those with norm at least $3^{z}zdr$.
    For points $\vect{x}\in C$ with norm less than $3^{z}zdr$, we have $\norm{\vect{x}} + r \leq (3^{z}zd + 1)r$, and hence their total contribution to the sum satisfies
    \begin{equation*}
      \sum_{\vect{x} \in C : \norm{\vect{x}}<3^{z}zdr} \paren{\norm{\vect{x}}+r}^{z-2} 
      \leq \card{C}(3^{z}zd + 1)^{z-2}r^{z-2}
      \leq \card{C}(3^{z}z^{2}d)^{z-2}r^{z-2}.
    \end{equation*}
    
    We now show that points with norm at least $3^{z}zdr$ contribute at most half of the total sum, which directly implies the desired bound.
    Partition the points of $C$ with norm at least $3^{z}zdr$ into $2d$ groups by a coordinate of largest absolute value and its sign, breaking ties consistently.
    For the $i$th group, let $\vect{e}_{i}$ be its signed coordinate unit vector and let $X_{i}$ be its point set.
    Reassign $C$ from $\vect{0}$ to $\vect{\mu}$, move the center at $\vect{0}$ to $3^{z}z\sqrt{d}r \cdot \vect{e}_{i}$, and assign $X_{i}$ to it.
    Apply \Cref{lem:exchange}~(c) to obtain
    \begin{equation*}
      \sum_{\vect{x}\in X_{i}}\paren[\big]{\norm{\vect{x}}^{z}-\norm{\vect{x}-3^{z}z\sqrt{d}r \cdot \vect{e}_{i}}^{z}}
      \le\sum_{\vect{x}\in C}\norm{\vect{x}-\vect{\mu}}^{z}-\cost_{z}\paren{C}.
    \end{equation*}
    For $\vect{x}\in X_{i}$, we have $\angles{\vect{x},\vect{e}_{i}}\ge\norm{\vect{x}}/\sqrt{d}$, and hence
    \begin{equation*}
      \norm{\vect{x}}^{2}-\norm{\vect{x}-3^{z}z\sqrt{d}r \cdot \vect{e}_{i}}^{2}
      =2\cdot3^{z}z\sqrt{d}r\angles{\vect{x},\vect{e}_{i}}-3^{2z}z^{2}dr^{2}
      \ge 3^{z}zr\norm{\vect{x}}.
    \end{equation*}
    Since $z\ge2$, this gives $\norm{\vect{x}}^{z}-\norm{\vect{x}-3^{z}z\sqrt{d}r \cdot \vect{e}_{i}}^{z}\ge 3^{2z}z^{2}dr^{2}\norm{\vect{x}}^{z-2}$.
    Summing over the $2d$ groups and applying \Cref{lem:shift} to $C$ with displacement $\vect{\mu}$ gives
    \begin{equation*}
      \begin{aligned}
        3^{2z}z^{2}dr^{2}\sum_{\vect{x}\in C : \norm{\vect{x}}\ge3^{z}zdr}\norm{\vect{x}}^{z-2} \le{}&2d\paren[\Big]{\sum_{\vect{x}\in C}\norm{\vect{x}-\vect{\mu}}^{z}-\cost_{z}\paren{C}} \\
        \le{}& dz(z-1)\norm{\vect{\mu}}^{2}\sum_{\vect{x}\in C}\paren{\norm{\vect{x}}+\norm{\vect{\mu}}}^{z-2} \\
        \le{}& dz(z-1) 9r^{2} \sum_{\vect{x}\in C}\paren{\norm{\vect{x}}+(3r)}^{z-2} \\
        \le{}& dz(z-1) 3^{z}r^{2}\sum_{\vect{x}\in C}\paren{\norm{\vect{x}}+r}^{z-2}.
      \end{aligned}
    \end{equation*}
    For these points, $\norm{\vect{x}}\ge r$, so their total contribution to the sum satisfies
    \begin{equation*}
      \begin{aligned}
      \sum_{\vect{x} \in C : \norm{\vect{x}}\ge3^{z}zdr} \paren{\norm{\vect{x}}+r}^{z-2} \leq{}& \sum_{\vect{x} \in C : \norm{\vect{x}}\ge3^{z}zdr} 2^{z-2}\norm{\vect{x}}^{z-2} \\
      \leq{}& \frac{2^{z-2}dz(z-1) 3^{z} r^{2}}{3^{2z}z^{2}d r^{2}} \sum_{\vect{x}\in C}\paren{\norm{\vect{x}}+r}^{z-2} \\
      \leq{}& \frac{1}{2}\sum_{\vect{x}\in C}\paren{\norm{\vect{x}}+r}^{z-2}.
      \end{aligned}
    \end{equation*}
    As a result, the total sum is at most twice the contribution from points with norm less than $3^{z}zdr$, and hence at most $2\card{C}\paren{3^{z}z^{2}d}^{z-2}r^{z-2} = \bigO_{d,z}\paren{\card{C}r^{z-2}}$.
  \end{proof}

  \begin{proof}[Proof of \Cref{lem:rep-outliers}]
    Put $R=\max_{\vect{x}\in C}\norm{\vect{x}}>0$ and $r_{0}=R/\sqrt{2^{z+1}z(z-1)\card{C}}$.
    By \Cref{lem:radius}, every other optimal center $\vect{\mu}\in M^{*}\setminus\set{\vect{0}}$ satisfies $\norm{\vect{\mu}}\ge4r_{0}$.
    Thus every $\vect{x}\in C$ with $\norm{\vect{x}}\le r_{0}$ satisfies $\norm{\vect{x}}\le\norm{\vect{\mu}}/4$ and
    \begin{equation*}
      \norm{\vect{x}-\vect{\mu}}^{2}-\norm{\vect{x}}^{2}
      =\norm{\vect{\mu}}^{2}-2\angles{\vect{\mu},\vect{x}}
      \ge\frac{\norm{\vect{\mu}}^{2}}{2}
      >\delta\norm{\vect{x}}^{2},
    \end{equation*}
    since $\norm{\vect{\mu}}^{2}/2\ge8\norm{\vect{x}}^{2}$ and $\delta\le1/4$.
    Consequently, every point $\vect{x}\in C$ satisfying $\norm{\vect{x}-\vect{\mu}}^{2}<\paren{1+\delta}\norm{\vect{x}}^{2}$ for some $\vect{\mu}\in M^{*}\setminus\set{\vect{0}}$ lies in the range $r_{0}<\norm{\vect{x}}\le R$.

    Cover this range by the annuli $r_{j}/2<\norm{\vect{x}}\le r_{j}$, where $r_{j}=2^{j}r_{0}$ for $j\in[J]$ and
    \begin{equation*}
      J=\ceil[\bigg]{\log_{2}\paren[\Big]{\frac{R}{r_{0}}}}
      =\ceil[\Big]{\log_{2}\paren[\Big]{\sqrt{2^{z+1}z(z-1)\card{C}}}}
      =\bigO_{z}\paren{\log\card{C}}.
    \end{equation*}
    Applying \Cref{lem:annulus} to each of the $J$ annuli bounds the number of such points in each annulus by $\bigO_{d,z}\paren{\delta\card{C}}$.
    Summing over $j\in[J]$ shows that at most $\bigO_{d,z}\paren{J\delta\card{C}}=\bigO_{d,z}\paren{\delta\card{C}\log\card{C}}$ points of $C$ satisfy the inequality.
  \end{proof}

  \paragraph*{Proof of \Cref{lem:rep-polytope}.}
  Let $K$ be the convex set defined by the inequalities in \Cref{lem:rep-polytope}; our goal is to construct a convex polytope $P$ with few facets such that $K\subseteq P\subseteq V$.
  Classical polytope approximation, such as Dudley's theorem~\cite{Dudley}, yields a polytope containing $K$ with $\bigO_{d}\paren{\delta^{-(d-1)/2}}$ facets and error at most $\delta$ times the diameter of $K$.
  Here, however, \Cref{lem:boundary} will show that the gap between $\partial V$ and $K$ is scale-proportional: every $\vect{p}\in\partial V$ lies at distance at least $\delta\norm{\vect{p}}/5$ from $K$, so a single global approximation can be too coarse near the origin.
  It is therefore natural to apply a dyadic doubling argument over radii $r$: at each scale $r$, we seek an approximating polytope containing $K$ whose error inside the ball of radius $r$ centered at the origin is at most a small multiple of $\delta r$; intersecting these polytopes across $\bigO_{d}\paren{\log\paren{1/\delta}}$ scales with an enclosing box containing $K$ then yields a polytope $P$ containing $K$ and avoiding $\partial V$, and hence $K\subseteq P\subseteq V$.
  For this multi-scale construction, recall that $\BB_{d}$ denotes the closed unit ball centered at the origin in $\mathbb{R}^{d}$; for $\vect{x}\in\mathbb{R}^{d}$ and a nonempty set $Y\subseteq\mathbb{R}^{d}$, we write $\dist\paren{\vect{x},Y}=\inf_{\vect{y}\in Y}\norm{\vect{x}-\vect{y}}$ for the Euclidean distance from $\vect{x}$ to $Y$.
  We first prove the following local polytope approximation lemma.

  \begin{claim}
    \label{lem:approx}
    Let $K\subseteq\mathbb{R}^{d}$ be a bounded closed convex set with nonempty interior and $\vect{0}\in K$, where $d\ge2$.
    For every $r>0$ and $0<\delta\le1/4$, there exists a convex polytope $P$ containing $K$ with $\deg(P)=\bigO_{d}\paren{\delta^{-(d-1)/2}}$ such that $P\cap r\BB_{d}\subseteq K+\delta r\BB_{d}$.
  \end{claim}

\begin{figure}[t]
  \centering
  \begingroup
  \definecolor{localblue}{RGB}{35,105,175}
  \definecolor{localpurple}{RGB}{123,76,157}
  \definecolor{localorange}{RGB}{196,117,37}
  \newcommand{\localK}{%
    (-0.6846210362,-0.4609300849)
    arc[start angle=-96.8740978078,end angle=-84.8240974303,radius=2.3780243901]
    arc[start angle=-60.7412121881,end angle=-9.6022712433,radius=1.3391788529]
    arc[start angle=28.5586483298,end angle=44.9706151049,radius=3.5071355834]
    arc[start angle=146.3177981447,end angle=177.6471104188,radius=3.3874769372]--cycle}
  \newcommand{\localOuterPolygon}{%
    (0.460060937023,0.377821047429)--
    (0.486321387880,0.492404410784)--
    (-0.029719487655,1.268604728308)--
    (-0.149445367363,1.282100575251)--
    (-0.594946490366,0.375820302878)--
    (-0.694117859592,-0.453809240530)--
    (-0.602570424640,-0.522452724178)--
    (-0.084151902652,-0.455180387200)--
    (0.368528122406,0.034510649550)--cycle}
  \newcommand{\localCoordinates}{%
    \coordinate (O) at (0,0);
    \coordinate (Pprime) at (.4315461763,.2797972851);
    \coordinate (P) at (.6214455573,.2170420058);
    \coordinate (Pbar) at (2.0830876463,-.2659809354);
    \coordinate (Y) at (2.098342634847,-0.083415746616);
    \coordinate (Yprime) at (0.453976996930,0.355002128370);
    \coordinate (T) at (.5977081347,.2248864157);}
  \begin{subfigure}[t]{.49\linewidth}
    \centering
    \resizebox{\linewidth}{!}{%
      \begin{tikzpicture}[x=2cm,y=2cm,font=\small,
          every node/.style={inner sep=1pt},
          dot/.style={circle,inner sep=1.2pt,outer sep=0pt,fill=black,draw=none}]
        \path[use as bounding box] (-1.82,-1.88) rectangle (2.13,1.85);
        \localCoordinates
        \coordinate (Pbar) at (1.645529163108,-0.121382755621);
        \coordinate (Y) at (1.649602264751,0.036226621810);
        \draw[black!40,dashed,line width=.5pt] (O) circle (1.65);
        \draw[localblue!55,dashed,line width=.5pt] (O) circle (.7);
        \path[fill=localblue!6] \localOuterPolygon;
        \path[fill=black!8,draw=black!50,line width=.65pt] \localK;
        \draw[localblue,line width=.85pt] \localOuterPolygon;
        \foreach \j in {1,...,7} {
          \fill[localpurple] ({0.71600671+45*\j}:1.65) circle (1.2pt);
        }
        \draw[localblue!75,line width=.45pt] (-.80,.38)--(-.594946490356,.375820302865);
        \node[anchor=east,text=localblue] at (-.83,.38) {$P$};
        \draw[black!75,line width=.85pt] (Pprime)--(Pbar);
        \draw[localpurple!75,dashed,line width=.55pt] (Yprime)--(Y);
        \draw[black,fill=white,line width=.5pt]
          (0pt,2pt)--(2pt,0pt)--(0pt,-2pt)--(-2pt,0pt)--cycle;
        \node[anchor=north west] at (.015,-.045) {$\vect{0}$};
        \node[text=black!65] at (-.36,.55) {$K$};
        \node[anchor=north east,text=localblue] at (-.42,-.58) {$r\BB_{d}$};
        \node[anchor=north,text=black!65] at (-.48,-1.63) {$3r\BB_{d}$};
        \node[dot,fill=localpurple] at (Yprime) {};
        \node[anchor=south west,text=localpurple] at (.50,.43) {$\vect{y}'$};
        \node[dot,fill=localblue] at (Pprime) {};
        \node[anchor=south east,text=localblue] at (.39,.34) {$\vect{p}'$};
        \node[dot,fill=localorange,inner sep=1.5pt] at (P) {};
        \node[anchor=north west,text=localorange] at (.69,.17) {$\vect{p}$};
        \node[dot,fill=localpurple,inner sep=1.5pt] at (Y) {};
        \node[dot,draw=black!70,fill=white,line width=.55pt] at (Pbar) {};
        \draw[black!50,line width=.45pt] (Pbar)--(2.00,-.59);
        \node[anchor=north] at (2.00,-.61) {$\bar{\vect{p}}$};
        \draw[localpurple!75,line width=.45pt] (Y)--(2.00,.25);
        \node[anchor=south east,text=localpurple] at (2.11,.31) {$\vect{y}\in S$};
      \end{tikzpicture}%
    }
    \caption{Dudley's projection construction}
  \end{subfigure}\hfill
  \begin{subfigure}[t]{.49\linewidth}
    \centering
    \resizebox{\linewidth}{!}{%
      \begin{tikzpicture}[x=12.5cm,y=12.5cm,font=\small,
          every node/.style={inner sep=1pt},
          dot/.style={circle,inner sep=1.3pt,outer sep=0pt,fill=black,draw=none}]
        \path[use as bounding box] (.255,.045) rectangle (.80,.552);
        \localCoordinates
        \begin{scope}
          \clip (.255,.045) rectangle (.80,.552);
          \path[fill=localblue!6] \localOuterPolygon;
          \path[fill=black!8,draw=black!50,line width=.7pt] \localK;
          \draw[localpurple!75,dashed,line width=.65pt]
            ($(Yprime)+(-0.128809483100,-0.483123293853)$)
            --($(Yprime)+(0.128809483100,0.483123293853)$);
          \draw[localblue,line width=.95pt] \localOuterPolygon;
          \draw[localblue!75,line width=.45pt]
            (.486321387880,.492404410784)--(.55,.435);
          \node[anchor=west,text=localblue] at (.557,.435) {$P$};
          \draw[black!75,line width=.9pt]
            (Pprime)--(.77,.167194);
          \draw[localpurple!75,dashed,line width=.6pt,-{Stealth[length=3pt,width=2.3pt]}]
            (Yprime)--(0.770000000000,0.270744630975);
          \draw[localpurple,line width=.5pt]
            ($(Yprime)+(0.017392438579,-0.004637141392)$)
            --($(Yprime)+(0.022029579970,0.012755297187)$)
            --($(Yprime)+(0.004637141392,0.017392438579)$);
          \draw[localblue!55,densely dotted,line width=.4pt]
            (Pprime)--($(Pprime)+(0.015061267035,0.045575851449)$)
            (T)--($(T)+(0.015061267035,0.045575851449)$);
          \draw[localblue!70,line width=.45pt]
            ($(Pprime)+(0.012551055862,0.037979876207)$)
            --node[pos=.60,above=.5pt,text=localblue] {$\delta r$}
            ($(T)+(0.012551055862,0.037979876207)$);
          \draw[localblue!70,line width=.45pt]
            ($(Pprime)+(0.010040844690,0.030383900966)$)
            --($(Pprime)+(0.015061267035,0.045575851449)$)
            ($(T)+(0.010040844690,0.030383900966)$)
            --($(T)+(0.015061267035,0.045575851449)$);
          \node[dot,fill=localblue] at (Pprime) {};
          \node[dot,fill=localpurple] at (Yprime) {};
          \node[dot,fill=localorange,inner sep=1.7pt] at (P) {};
          \draw[localblue!75,line width=.45pt] (Pprime)--(.35,.17);
          \node[anchor=north,text=localblue] at (.35,.166) {$\vect{p}'$};
          \draw[localpurple!75,line width=.45pt] (Yprime)--(.36,.43);
          \node[anchor=south,text=localpurple] at (.36,.434) {$\vect{y}'$};
          \node[anchor=north west,text=localorange] at (.635,.202) {$\vect{p}$};
          \node[anchor=south east,text=localpurple] at (.79,.289) {$\vect{y}\in S$};
          \draw[black!50,line width=.45pt] (.77,.162)--(.77,.141);
          \node[anchor=north] at (.77,.13) {$\bar{\vect{p}}$};
          \node[text=black!65] at (.295,.30) {$K$};
          \draw[localpurple!75,line width=.45pt] (0.497168584612,.517)--(.57,.517);
          \node[anchor=west,text=localpurple] at (.575,.517) {$\partial H_{\vect{y}}$};
        \end{scope}
      \end{tikzpicture}%
    }
    \caption{Local error bound}
  \end{subfigure}
  \caption{Local polytope approximation in the proof of \Cref{lem:approx}.
  The supporting hyperplane $\partial H_{\vect{y}}$ from a sample $\vect{y}\in S$ near the ray intersection $\bar{\vect{p}}$ on $3r\BB_{d}$ crosses the segment $\vect{p}'\bar{\vect{p}}$ within distance $\delta r$ of $\vect{p}'$.}
  \label{fig:approx}
  \endgroup
\end{figure}
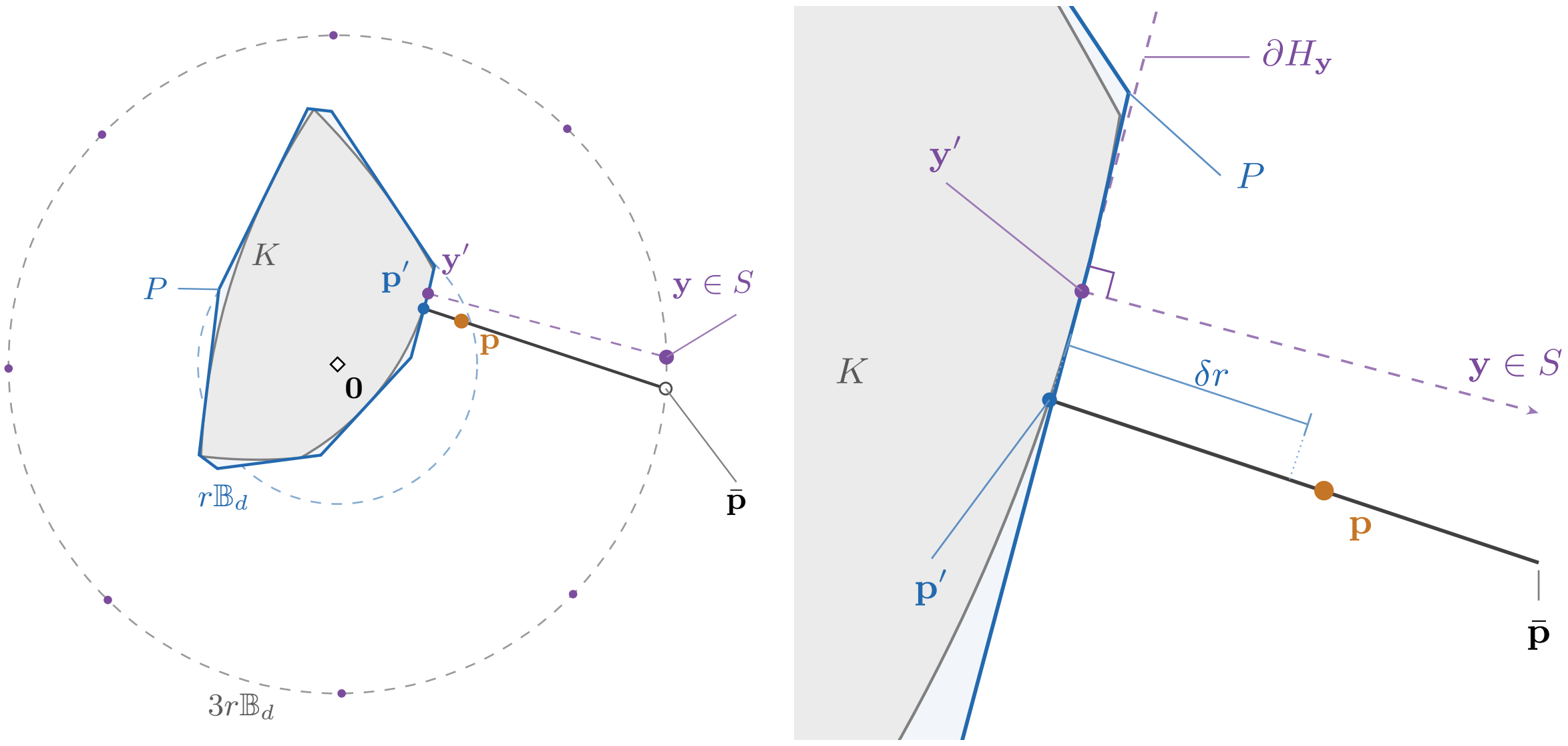

  Although \Cref{lem:approx} is not a direct consequence of Dudley's global theorem, it follows from a small adaptation of his projection construction~\cite{Dudley} and the localized analysis of Arya, da Fonseca, and Mount~\cite{AryaFonsecaMount}: on the boundary of $3r\BB_{d}$, we take a finite sample set, project each sample point outside $K$ onto its closest point in $K$, and intersect the resulting supporting halfspaces of $K$ with an axis-aligned closed box containing $K$ to form $P$.
  To verify that $P$ excludes every point in $r\BB_{d}$ at distance greater than $\delta r$ from $K$, for any such point we follow the ray from its closest point in $K$ through the point itself until the ray meets the boundary of $3r\BB_{d}$, and select a sample point near this intersection (Figure~\ref{fig:approx}).
  The proof combines two ingredients: (i)~a volume-packing argument yielding a sample set of size $\bigO_{d}\paren{\delta^{-(d-1)/2}}$ that covers the boundary of $3r\BB_{d}$ within distance $r\sqrt{\delta}/4$, and (ii)~a local projection error bound for points on the boundary of $3\BB_{d}$ (\Cref{prop:local-error}).
  Applying \Cref{prop:local-error} after rescaling by $1/r$ shows that any sample point within distance $r\sqrt{\delta}/4$ of the ray's intersection with the boundary of $3r\BB_{d}$ lies outside $K$, and that the resulting supporting halfspace of $K$ excludes every point on the segment of this ray inside $3r\BB_{d}$ at distance at least $\delta r$ from its endpoint in $K$.

  \begin{proposition}[{Adapting~\cite[Lemma~4.2(ii)]{AryaFonsecaMount}}]
    \label{prop:local-error}
    Let $K\subseteq\mathbb{R}^{d}$ be a nonempty closed convex set with $d\ge2$, let $0<\delta\le1$, and let $\vect{x},\vect{y}$ be points on the boundary of $3\BB_{d}$ such that $\norm{\vect{x}-\vect{y}}\le\sqrt{\delta}/4$.
    Let $\vect{x}'$ and $\vect{y}'$ be the closest points in $K$ to $\vect{x}$ and $\vect{y}$, respectively.
    If $\norm{\vect{x}'}\le1$, then $\vect{x},\vect{y}\notin K$; moreover, the set $H_{\vect{y}}=\set{\vect{z}\in\mathbb{R}^{d}:\angles{\vect{y}-\vect{y}',\vect{z}-\vect{y}'}\le0}$ is a supporting halfspace of $K$, its bounding hyperplane $\partial H_{\vect{y}}$ intersects the segment from $\vect{x}'$ to $\vect{x}$ at a unique point whose distance from $\vect{x}'$ is strictly less than $\delta$, and every point on this segment at distance at least $\delta$ from $\vect{x}'$ lies outside $H_{\vect{y}}$.
  \end{proposition}

  Arya, da Fonseca, and Mount~\cite[Lemma~4.2(ii)]{AryaFonsecaMount} state a similar bound without proof, treating it as implicit in Dudley's analysis; in our notation, their lemma omits both the uniqueness of the intersection and the explicit exclusion of points on the segment at distance at least $\delta$ from $\vect{x}'$.
  Moreover, although their Section~4 allows $K$ to extend outside $3\BB_{d}$, they take $\vect{x}'$ and $\vect{y}'$ to be closest points on the boundary of $K$ without requiring $\vect{x},\vect{y}\notin K$; taking closest points in $K$ instead ensures that $\norm{\vect{x}'}\le1$ automatically forces $\vect{x},\vect{y}\notin K$ even when $K$ is not contained in $3\BB_{d}$.
  For completeness and consistency with our hypotheses and notation, we give a full proof of \Cref{prop:local-error}.

  \begin{proof}[Proof of \Cref{prop:local-error}]
    Since $\vect{x}$ lies on the boundary of $3\BB_{d}$, we have $\norm{\vect{x}}=3$; hence $\norm{\vect{x}'}\le1$ and the triangle inequality give $\dist\paren{\vect{x},K}=\norm{\vect{x}-\vect{x}'}\ge\norm{\vect{x}}-\norm{\vect{x}'}\ge2$, so $\vect{x}\notin K$.
    Since $0<\delta\le1$, we also have
    \begin{equation*}
      \norm{\vect{x}-\vect{y}}\le\frac{\sqrt{\delta}}{4}<2\le\dist\paren{\vect{x},K},
    \end{equation*}
    so $\vect{y}\notin K$.
    In particular, $\vect{y}-\vect{y}'\ne\vect{0}$, so $H_{\vect{y}}$ is a closed halfspace with bounding hyperplane $\partial H_{\vect{y}}=\set{\vect{z}\in\mathbb{R}^{d}:\angles{\vect{y}-\vect{y}',\vect{z}-\vect{y}'}=0}$.
    Because $K$ is convex and $\vect{y}'$ is the closest point in $K$ to $\vect{y}$, every $\vect{z}\in K$ satisfies $\angles{\vect{y}-\vect{y}',\vect{z}-\vect{y}'}\le0$, since otherwise moving slightly from $\vect{y}'$ toward $\vect{z}$ would decrease the distance to $\vect{y}$.
    Thus $H_{\vect{y}}$ is a supporting halfspace of $K$ with $\vect{y}'\in K\cap\partial H_{\vect{y}}$.
    By the same nearest-point property for $\vect{x}'$ applied to $\vect{y}'\in K$, we have $\angles{\vect{x}-\vect{x}',\vect{y}'-\vect{x}'}\le0$.

    To evaluate the defining inner product of $H_{\vect{y}}$ along the segment from $\vect{x}'$ to $\vect{x}$, we bound $\angles{\vect{y}-\vect{y}',\vect{y}'-\vect{x}'}$ from above and $\angles{\vect{y}-\vect{y}',\vect{x}-\vect{x}'}$ from below using the decomposition
    \begin{equation*}
      \vect{y}-\vect{y}'=\paren{\vect{x}-\vect{x}'}+\paren{\vect{y}-\vect{x}}+\paren{\vect{x}'-\vect{y}'}.
    \end{equation*}
    Taking the inner product of this identity with $\vect{y}'-\vect{x}'$ gives
    \begin{equation*}
      \begin{aligned}
        \angles{\vect{y}-\vect{y}',\vect{y}'-\vect{x}'}
        &=\angles{\vect{x}-\vect{x}',\vect{y}'-\vect{x}'}+\angles{\vect{y}-\vect{x},\vect{y}'-\vect{x}'}-\norm{\vect{x}'-\vect{y}'}^{2}\\
        &\le\norm{\vect{y}-\vect{x}}\norm{\vect{x}'-\vect{y}'}-\norm{\vect{x}'-\vect{y}'}^{2}
        \le\frac{1}{4}\norm{\vect{y}-\vect{x}}^{2}
        \le\frac{\delta}{64},
      \end{aligned}
    \end{equation*}
    where the first inequality uses $\angles{\vect{x}-\vect{x}',\vect{y}'-\vect{x}'}\le0$ and the Cauchy--Schwarz inequality, the second completes the square in $\norm{\vect{x}'-\vect{y}'}$, and the third uses $\norm{\vect{y}-\vect{x}}\le\sqrt{\delta}/4$.
    Similarly, taking the inner product of the same identity with $\vect{x}-\vect{x}'$ gives
    \begin{equation*}
      \begin{aligned}
        \angles{\vect{y}-\vect{y}',\vect{x}-\vect{x}'}
        &=\norm{\vect{x}-\vect{x}'}^{2}+\angles{\vect{y}-\vect{x},\vect{x}-\vect{x}'}-\angles{\vect{x}-\vect{x}',\vect{y}'-\vect{x}'}\\
        &\ge\norm{\vect{x}-\vect{x}'}\paren[\big]{\norm{\vect{x}-\vect{x}'}-\norm{\vect{y}-\vect{x}}}
        \ge\frac{7}{4}\norm{\vect{x}-\vect{x}'}>0,
      \end{aligned}
    \end{equation*}
    where the first inequality uses $\angles{\vect{x}-\vect{x}',\vect{y}'-\vect{x}'}\le0$ and the Cauchy--Schwarz inequality, and the second uses $\norm{\vect{x}-\vect{x}'}\ge2$ and $\norm{\vect{y}-\vect{x}}\le1/4$.

    We now evaluate the defining inner product $\angles{\vect{y}-\vect{y}',\vect{z}-\vect{y}'}$ of $H_{\vect{y}}$ for points $\vect{z}$ along the segment from $\vect{x}'$ to $\vect{x}$.
    At $\vect{x}'\in K$, we have $\angles{\vect{y}-\vect{y}',\vect{x}'-\vect{y}'}\le0$.
    Since $0<\delta\le1<2\le\norm{\vect{x}-\vect{x}'}$, the point $\vect{x}'+\paren{\delta/\norm{\vect{x}-\vect{x}'}}\paren{\vect{x}-\vect{x}'}$ lies on the segment from $\vect{x}'$ to $\vect{x}$ at distance $\delta$ from $\vect{x}'$ and satisfies
    \begin{equation*}
      \begin{aligned}
        \angles[\Big]{\vect{y}-\vect{y}',\,\vect{x}'+\frac{\delta}{\norm{\vect{x}-\vect{x}'}}\paren{\vect{x}-\vect{x}'}-\vect{y}'}
        &=-\angles{\vect{y}-\vect{y}',\vect{y}'-\vect{x}'}+\frac{\delta}{\norm{\vect{x}-\vect{x}'}}\angles{\vect{y}-\vect{y}',\vect{x}-\vect{x}'}\\
        &\ge-\frac{\delta}{64}+\frac{7}{4}\delta>0.
      \end{aligned}
    \end{equation*}
    As $\vect{z}$ moves along the segment from $\vect{x}'$ to $\vect{x}$, the inner product $\angles{\vect{y}-\vect{y}',\vect{z}-\vect{y}'}$ is affine and, because $\angles{\vect{y}-\vect{y}',\vect{x}-\vect{x}'}>0$, strictly increasing.
    Hence $\partial H_{\vect{y}}$ intersects the segment at a unique point whose distance from $\vect{x}'$ is strictly less than $\delta$, and every point on the segment at distance at least $\delta$ from $\vect{x}'$ lies outside $H_{\vect{y}}$.
  \end{proof}

  We are now ready to prove \Cref{lem:approx}.

  \begin{proof}[Proof of \Cref{lem:approx}]
    We first construct a finite set $S$ on the boundary of $3r\BB_{d}$ of size $\bigO_{d}\paren{\delta^{-(d-1)/2}}$ that covers this sphere within distance $r\sqrt{\delta}/4$.
    Since $0<\delta\le1/4$, we have $\sqrt{\delta}/8\le1/16<3$.
    If a set of points on the boundary of $3r\BB_{d}$ has pairwise distances at least $r\sqrt{\delta}/4$, then the open balls of radius $r\sqrt{\delta}/8$ centered at its points are pairwise disjoint and lie in the spherical shell between radii $3r-r\sqrt{\delta}/8$ and $3r+r\sqrt{\delta}/8$.
    Comparing volumes and canceling the volume of $r\BB_{d}$ bounds the cardinality of any such set by
    \begin{equation*}
      \frac{\paren{3+\sqrt{\delta}/8}^{d}-\paren{3-\sqrt{\delta}/8}^{d}}{\paren{\sqrt{\delta}/8}^{d}}
      =\bigO_{d}\paren{\delta^{-(d-1)/2}},
    \end{equation*}
    where the equality follows from the mean value theorem applied to $(\cdot)^{d}$ on $\bracket{3-\sqrt{\delta}/8,3+\sqrt{\delta}/8}$, using $\sqrt{\delta}/8\le1/16$.
    Hence there exists a subset $S$ of the boundary of $3r\BB_{d}$ of maximum cardinality among those with pairwise distances at least $r\sqrt{\delta}/4$.
    This set satisfies $\card{S}=\bigO_{d}\paren{\delta^{-(d-1)/2}}$, and by maximality every point on this sphere lies within distance $r\sqrt{\delta}/4$ of $S$.

    For each $\vect{y}\in S\setminus K$, let $\vect{y}'$ be the closest point in $K$ to $\vect{y}$ and define the closed halfspace $H_{\vect{y}}=\set{\vect{z}\in\mathbb{R}^{d}:\angles{\vect{y}-\vect{y}',\vect{z}-\vect{y}'}\le0}$.
    Since $K$ is bounded, we may fix an axis-aligned closed box containing $K$ and let $P$ be the intersection of this box with all halfspaces $H_{\vect{y}}$ for $\vect{y}\in S\setminus K$.
    As in the proof of \Cref{prop:local-error}, convexity of $K$ implies that each $H_{\vect{y}}$ is a supporting halfspace of $K$, and hence $K\subseteq P$.
    Moreover, $P$ is a bounded intersection of at most $\card{S}+2d$ closed halfspaces, so it is a convex polytope with $\deg(P)\le\card{S}+2d=\bigO_{d}\paren{\delta^{-(d-1)/2}}$.

    Suppose for contradiction that there exists $\vect{p}\in\paren{P\cap r\BB_{d}}\setminus\paren{K+\delta r\BB_{d}}$.
    Let $\vect{p}'$ be the closest point in $K$ to $\vect{p}$; since $\vect{p}\notin K+\delta r\BB_{d}$, we have $\norm{\vect{p}-\vect{p}'}=\dist\paren{\vect{p},K}>\delta r$.
    By convexity of $K$, every $\vect{z}\in K$ satisfies $\angles{\vect{p}-\vect{p}',\vect{z}-\vect{p}'}\le0$; taking $\vect{z}=\vect{0}\in K$ gives $\norm{\vect{p}'}^{2}\le\angles{\vect{p},\vect{p}'}\le\norm{\vect{p}}\norm{\vect{p}'}$, and hence $\norm{\vect{p}'}\le\norm{\vect{p}}\le r$.
    Because $\vect{p}\ne\vect{p}'$ and $\norm{\vect{p}}\le r<3r$, the ray from $\vect{p}'$ through $\vect{p}$ meets the boundary of $3r\BB_{d}$ at a point $\bar{\vect{p}}$ such that $\vect{p}$ lies on the segment from $\vect{p}'$ to $\bar{\vect{p}}$ (Figure~\ref{fig:approx}~(a)).
    Moreover, $\bar{\vect{p}}-\vect{p}'$ is a positive scalar multiple of $\vect{p}-\vect{p}'$, so every $\vect{z}\in K$ also satisfies $\angles{\bar{\vect{p}}-\vect{p}',\vect{z}-\vect{p}'}\le0$, and hence
    \begin{equation*}
      \norm{\bar{\vect{p}}-\vect{z}}^{2}
      =\norm{\bar{\vect{p}}-\vect{p}'}^{2}+\norm{\vect{z}-\vect{p}'}^{2}-2\angles{\bar{\vect{p}}-\vect{p}',\vect{z}-\vect{p}'}
      \ge\norm{\bar{\vect{p}}-\vect{p}'}^{2};
    \end{equation*}
    thus $\vect{p}'$ is also the closest point in $K$ to $\bar{\vect{p}}$.

    Choose $\vect{y}\in S$ with $\norm{\vect{y}-\bar{\vect{p}}}\le r\sqrt{\delta}/4$, and let $\vect{y}'$ be the closest point in $K$ to $\vect{y}$.
    After we scale by $1/r$, the points $\bar{\vect{p}}/r$ and $\vect{y}/r$ lie on the boundary of $3\BB_{d}$ within distance $\sqrt{\delta}/4$ of each other, and their closest points in the nonempty closed convex set $\paren{1/r}K$ are $\vect{p}'/r$ and $\vect{y}'/r$, respectively, with $\norm{\vect{p}'/r}\le1$.
    Since $0<\delta\le1/4<1$, applying \Cref{prop:local-error} to $\paren{1/r}K$ with $\bar{\vect{p}}/r$ and $\vect{y}/r$ in place of $\vect{x}$ and $\vect{y}$ yields $\vect{y}/r\notin\paren{1/r}K$, so $\vect{y}\in S\setminus K$ and $H_{\vect{y}}$ is one of the halfspaces defining $P$.
    Moreover, the corresponding supporting halfspace of $\paren{1/r}K$ is $\paren{1/r}H_{\vect{y}}$; scaling the conclusion of \Cref{prop:local-error} by $r$ shows that every point on the segment from $\vect{p}'$ to $\bar{\vect{p}}$ at distance at least $\delta r$ from $\vect{p}'$ lies outside $H_{\vect{y}}$ (Figure~\ref{fig:approx}~(b)).
    Since $\vect{p}$ lies on this segment and satisfies $\norm{\vect{p}-\vect{p}'}>\delta r$, we have $\vect{p}\notin H_{\vect{y}}$, contradicting $\vect{p}\in P$.
    This proves $P\cap r\BB_{d}\subseteq K+\delta r\BB_{d}$.
  \end{proof}

  In \Cref{lem:boundary}, we consider the convex set $K$ formed by the intersection of Apollonius balls around the origin, one for each other center in $M$.
  These points are closer to the origin than to any other center by a small multiplicative margin.
  The lemma lower-bounds the distance from each Voronoi boundary point $\vect{p}$ to $K$ by a constant multiple of $\delta\norm{\vect{p}}$, leaving room inside the cell for the multi-scale polytope approximation built from \Cref{lem:approx}.

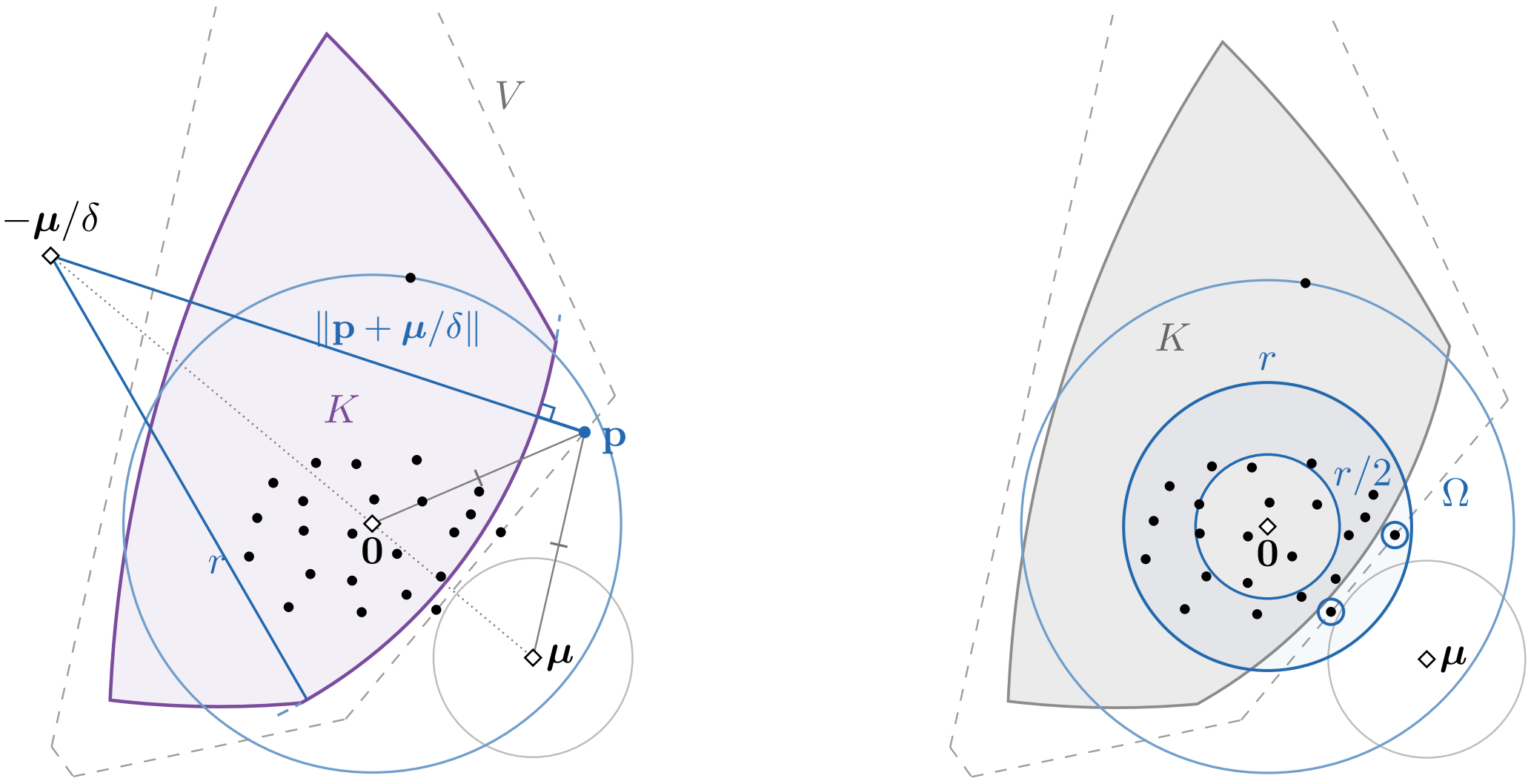
\begin{figure}[htbp]
  \centering
  \begingroup
  \definecolor{estimateblue}{RGB}{35,105,175}
  \definecolor{estimatepurple}{RGB}{123,76,157}
  \newcommand{\estimatepoints}{%
    \foreach \p in {
      (0.21430322,-0.02290268),(-0.32176322,-0.08598331),
      (-0.04147665,0.15577321),(-0.02758739,-0.23126776),
      (-0.25844035,0.10651171),(0.11632990,0.16636340),
      (-0.05184938,-0.02601654),(-0.16160282,-0.13154211),
      (0.13078312,0.05800964),(0.27923327,0.08383064),
      (-0.17901129,-0.01829669),(0.33595080,-0.02243047),
      (0.08954996,-0.18549424),(0.06481308,-0.07881403),
      (-0.21842262,-0.21788681),(0.17952181,-0.13816216),
      (-0.14683491,0.15871013),(0.00520875,0.06320037),
      (0.16720037,-0.22493099),(-0.30053468,0.01479547),
      (-0.18044259,0.05875573),(0.25764730,0.02433788),
      (-0.05257573,-0.14882197),(0.10000000,0.64226163)}
      \fill[black] \p circle (1.25pt);}
  \newcommand{\estimatecenters}{%
    \foreach \x/\y in {0/0,.42/-.35}{%
      \begin{scope}[shift={(\x,\y)}]
        \draw[black,fill=white,line width=.5pt]
          (0pt,2pt)--(2pt,0pt)--(0pt,-2pt)--(-2pt,0pt)--cycle;
      \end{scope}}}
  \newcommand{\estimatecontext}{%
    \draw[black!26,line width=.45pt] (.42,-.35) circle (.26);
    \draw[black!38,dashed,line width=.45pt]
      (-.83776596,-.58244681)--(-.28166667,1.92)
      (-.83776596,-.58244681)--(-.78101660,-.66047718)
      (-.78101660,-.66047718)--(-.06978723,-.51074468)
      (-.06978723,-.51074468)--(.63425743,.33410891)
      (.63425743,.33410891)--(-.09769231,1.92);}
  \begin{subfigure}[t]{.50\linewidth}
    \centering
    \resizebox{\linewidth}{!}{%
      \begin{tikzpicture}[x=3.35cm,y=3.35cm,font=\normalsize,
          every node/.style={inner sep=.6pt}]
        \path[use as bounding box] (-1.41,-.75) rectangle (.92,1.35);
        \begin{scope}
          \clip (-1.41,-.75) rectangle (.92,1.35);
          \estimatecontext
          \path[fill=estimatepurple!9,draw=estimatepurple,line width=.85pt]
            (-0.6846210362,-0.4609300849)
            arc[start angle=-96.8740978078,end angle=-84.8240974303,
                radius=2.3780243901]
            arc[start angle=-60.7412121881,end angle=-9.6022712433,
                radius=1.3391788529]
            arc[start angle=28.5586483298,end angle=44.9706151049,
                radius=3.5071355834]
            arc[start angle=146.3177981447,end angle=177.6471104188,
                radius=3.3874769372]--cycle;
          \draw[estimateblue!70,densely dashed,line width=.65pt]
            (-0.8400000000,0.7000000000) ++(-63.7412121881:1.3391788529)
            arc[start angle=-63.7412121881,end angle=-60.7412121881,
                radius=1.3391788529];
          \draw[estimateblue!70,densely dashed,line width=.65pt]
            (-0.8400000000,0.7000000000) ++(-9.6022712433:1.3391788529)
            arc[start angle=-9.6022712433,end angle=-6.6022712433,
                radius=1.3391788529];
          \draw[estimateblue!65,line width=.6pt] (0,0) circle (.65);
          \coordinate (ep) at (.555,.239);
          \coordinate (eq) at (0.4315461763,0.2797972851);
          \coordinate (ec) at (-0.8400000000,0.7000000000);
          \draw[black!50,densely dotted,line width=.45pt] (ec)--(.42,-.35);
          \draw[estimateblue,line width=.65pt] (ec)--(eq);
          \draw[estimateblue,line width=.65pt] (ec)--++(-60:1.3391788529)
            node[pos=.65,below=2pt] {$r$};
          \path (ec)--(ep)
            node[pos=.65,above=5pt,text=estimateblue,font=\small]
              {$\norm{\vect{p}+\vect{\mu}/\delta}$};
          \begin{scope}[shift={(ec)}]
            \draw[black,fill=white,line width=.5pt]
              (0pt,2pt)--(2pt,0pt)--(0pt,-2pt)--(-2pt,0pt)--cycle;
          \end{scope}
          \node[anchor=south] at (-0.8400000000,0.7300000000) {$-\vect{\mu}/\delta$};
          \draw[black!50,line width=.45pt] (0,0)--(ep)--(.42,-.35);
          \draw[black!55,line width=.6pt]
            (.2865968799,.0983754462)--(.2684031201,.1406245538)
            (.4650813293,-.0503615950)--(.5099186707,-.0606384050);
          \draw[estimateblue,line width=.8pt] (eq)--(ep);
          \draw[estimateblue,line width=.6pt]
            (0.4425283502,0.3130296768)--(0.4757607418,0.3020475029)
            --(0.4647785680,0.2688151112);
          \estimatepoints
          \estimatecenters
          \fill[estimateblue] (ep) circle (1.5pt);
          \node[anchor=west,text=estimateblue] at (.590,.216) {$\vect{p}$};
          \node[text=estimatepurple] at (-.08,.30) {$K$};
          \node[anchor=west,text=black!55] at (.31,1.12) {$V$};
          \node[anchor=north] at (0,-.028) {$\vect{0}$};
          \node[anchor=west] at (.445,-.35) {$\vect{\mu}$};
        \end{scope}
      \end{tikzpicture}%
    }
    \caption{Boundary gap}
  \end{subfigure}\hfill
  \begin{subfigure}[t]{.495\linewidth}
    \centering
    \resizebox{\linewidth}{!}{%
      \begin{tikzpicture}[x=3.35cm,y=3.35cm,font=\normalsize,
          every node/.style={inner sep=.6pt}]
        \path[use as bounding box] (-1.41,-.75) rectangle (.92,1.35);
        \begin{scope}
          \clip (-1.41,-.75) rectangle (.92,1.35);
          \estimatecontext
          \path[fill=black!8,draw=black!45,line width=.7pt]
            (-0.6846210362,-0.4609300849)
            arc[start angle=-96.8740978078,end angle=-84.8240974303,
                radius=2.3780243901]
            arc[start angle=-60.7412121881,end angle=-9.6022712433,
                radius=1.3391788529]
            arc[start angle=28.5586483298,end angle=44.9706151049,
                radius=3.5071355834]
            arc[start angle=146.3177981447,end angle=177.6471104188,
                radius=3.3874769372]--cycle;
          \draw[estimateblue!65,line width=.6pt] (0,0) circle (.65);
          \path[fill=estimateblue,fill opacity=.04,even odd rule]
            (0,0) circle (.38) (0,0) circle (.19);
          \draw[estimateblue,line width=.75pt] (0,0) circle (.38);
          \draw[estimateblue,line width=.65pt] (0,0) circle (.19);
          \estimatepoints
          \foreach \p in {(.33595080,-.02243047),(.16720037,-.22493099)}
            \draw[estimateblue,line width=.75pt] \p circle (3.2pt);
          \estimatecenters
          \node[anchor=south,text=estimateblue] at (0,.405) {$r$};
          \node[anchor=west,text=estimateblue] at (.165,.135) {$r/2$};
          \node[anchor=west,text=estimateblue] at (.45,.09) {$\Omega$};
          \node[text=black!60] at (-.25,.50) {$K$};
          \node[anchor=west] at (.445,-.35) {$\vect{\mu}$};
          \node[anchor=north] at (0,-.028) {$\vect{0}$};
        \end{scope}
      \end{tikzpicture}%
    }
    \caption{Reassignment bound}
  \end{subfigure}
  \endgroup
  \caption{Geometric properties of an optimal cluster.
  Black dots represent points of $C$, hollow diamonds mark centers $\vect{0}$, and gray dashed lines show Voronoi boundaries.
  The outer blue circle centered at $\vect{0}$ bounds the full cluster ball of $C$.
  In (a), the purple convex body $K$ is the intersection of Apollonius balls containing the origin, one for each other optimal center.
  The ball corresponding to $\vect{\mu}$ has center $-\vect{\mu}/\delta$ and radius $r$.
  The indicated boundary point $\vect{p}\in\partial V$ is equidistant from $\vect{0}$ and $\vect{\mu}$ and satisfies $\dist\paren{\vect{p},K}\ge \frac{\delta}{5}\norm{\vect{p}}$ shown in \Cref{lem:boundary}.
  In (b), the blue circles bound the annulus $r/2<\norm{\vect{x}}\le r$, and the convex body $K$ is shown in gray.
The two circled points belong to $\Omega$ and lie in this annulus outside $K$, so each can be reassigned to another optimal center at an additional cost of $\bigO_{z}\paren{\delta r^{z}}$.
Thus the number of outliers is bouned by $\card{\Omega}=\bigO_{d,z}\paren{\delta\card{C}}$ as shown in \Cref{lem:annulus}.}
  \label{fig:cluster-estimates}
\end{figure}

  \begin{lemma}
    \label{lem:boundary}
    Let $M\subseteq\mathbb{R}^{d}$ be a finite set of at least two distinct centers with $\vect{0}\in M$, let $V=\cell_{M}\paren{\vect{0}}$, let $0<\delta\le\frac{1}{4}$, and define
    \begin{equation*}
      K=\bigcap_{\vect{\mu}\in M\setminus\set{\vect{0}}}
      \set{\vect{z}\in\mathbb{R}^{d}:\norm{\vect{z}-\vect{\mu}}^{2}\ge\paren{1+\delta}\norm{\vect{z}}^{2}}.
    \end{equation*}
    Then every point $\vect{p}\in\partial V$ satisfies $\dist\paren{\vect{p},K}\ge\frac{\delta}{5} \cdot \norm{\vect{p}}$.
  \end{lemma}
  \begin{proof}
    Fix $\vect{p}\in\partial V$ and choose another center $\vect{\mu}\in M\setminus\set{\vect{0}}$ such that $\norm{\vect{p}-\vect{\mu}}=\norm{\vect{p}}$.
    Expanding this equality and applying the triangle inequality give $2\angles{\vect{p},\vect{\mu}}=\norm{\vect{\mu}}^{2}$ and $\norm{\vect{\mu}}\le2\norm{\vect{p}}$.
    Completing the square in the defining inequality for this $\vect{\mu}$ gives $K\subseteq\ball{-\frac{1}{\delta} \cdot \vect{\mu}}{r}$, where $r=\frac{\sqrt{1+\delta}}{\delta} \cdot \norm{\vect{\mu}}$.

    Using $2\angles{\vect{p},\vect{\mu}}=\norm{\vect{\mu}}^{2}$ and the definition of $r$, we obtain $\norm[\big]{\vect{p}+\vect{\mu}/\delta}^{2}-r^{2}=\norm{\vect{p}}^{2}$.
    The triangle inequality gives $\norm[\big]{\vect{p}+\vect{\mu}/\delta}\le\norm{\vect{p}}+\norm{\vect{\mu}}/\delta \leq \norm{\vect{p}}+2\norm{\vect{p}}/\delta$, and thus
    \begin{equation*}
        \dist\paren{\vect{p},K}
        \ge\norm[\big]{\vect{p}+\vect{\mu}/\delta}-r
        =\frac{\norm{\vect{p}}^{2}}{\norm[\big]{\vect{p}+\vect{\mu}/\delta}+r}
        \ge\frac{\delta}{\delta+2+2\sqrt{1+\delta}}\norm{\vect{p}}
        \ge\frac{\delta}{5}\norm{\vect{p}},
    \end{equation*}
    where the last inequality uses $\delta\le1/4$.
  \end{proof}

\begin{figure}[t]
  \centering
  \begingroup
  \definecolor{repblue}{RGB}{35,105,175}
  \definecolor{repsmall}{RGB}{123,76,157}
  \definecolor{replarge}{RGB}{196,117,37}
  \newcommand{\repK}{%
    (-0.6846210362,-0.4609300849)
    arc[start angle=-96.8740978078,end angle=-84.8240974303,radius=2.3780243901]
    arc[start angle=-60.7412121881,end angle=-9.6022712433,radius=1.3391788529]
    arc[start angle=28.5586483298,end angle=44.9706151049,radius=3.5071355834]
    arc[start angle=146.3177981447,end angle=177.6471104188,radius=3.3874769372] -- cycle}
  \newcommand{\repV}{%
    \draw[black!42,dashed,line width=.48pt]
      (-.83776596,-.58244681)--(-.28166667,1.92)
      (-.83776596,-.58244681)--(-.78101660,-.66047718)
      (-.78101660,-.66047718)--(-.06978723,-.51074468)
      (-.06978723,-.51074468)--(.63425743,.33410891)
      (.63425743,.33410891)--(-.09769231,1.92);}
  \newcommand{\repPoints}{%
    \foreach \p in {(0.2143032200,-0.0229026800),(-0.3217632200,-0.0859833100),(-0.0414766500,0.1557732100),(-0.0275873900,-0.2312677600),(-0.2584403500,0.1065117100),(0.1163299000,0.1663634000),(-0.0518493800,-0.0260165400),(-0.1616028200,-0.1315421100),(0.1307831200,0.0580096400),(0.2792332700,0.0838306400),(-0.1790112900,-0.0182966900),(0.3359508000,-0.0224304700),(0.0895499600,-0.1854942400),(0.0648130800,-0.0788140300),(-0.2184226200,-0.2178868100),(0.1795218100,-0.1381621600),(-0.1468349100,0.1587101300),(0.0052087500,0.0632003700),(0.1672003700,-0.2249309900),(-0.3005346800,0.0147954700),(-0.1804425900,0.0587557300),(0.2576473000,0.0243378800),(-0.0525757300,-0.1488219700),(0.1000000000,0.6422616300)} \fill[black] \p circle (1.20pt);}
  \newcommand{\repCenters}{%
    \foreach \x/\y in {0/0,.42/-.35}{%
      \begin{scope}[shift={(\x,\y)}]
        \draw[black,fill=white,line width=.5pt]
          (0pt,2pt)--(2pt,0pt)--(0pt,-2pt)--(-2pt,0pt)--cycle;
      \end{scope}}
    \node[anchor=north east] at (-.012,-.025) {$\vect{0}$};
    \node[anchor=west] at (.455,-.37) {$\vect{\mu}$};}
  \newcommand{\repBox}{%
    \draw[black!43,solid,line width=.45pt] (-.65,-.65) rectangle (.65,.65);
    \node[anchor=south east,text=black!60] at (-.66,.66) {$Q$};}
  \newcommand{\repWindow}{%
    \path[use as bounding box] (-.94,-.86) rectangle (.88,1.38);
    \clip (-.94,-.86) rectangle (.88,1.38);}
  \begin{subfigure}[t]{.32\linewidth}
    \centering
    \resizebox{\linewidth}{!}{%
      \begin{tikzpicture}[x=3cm,y=3cm,font=\small,every node/.style={inner sep=.6pt}]
        \repWindow
        \path[fill=black!7,draw=black!47,line width=.65pt] \repK;
        \repV
        \repBox
        \path[fill=repsmall,fill opacity=.055,even odd rule]
          (0,0) circle (.4) (0,0) circle (.2);
        \path[fill=replarge,fill opacity=.035,even odd rule]
          (0,0) circle (.8) (0,0) circle (.4);
        \draw[repsmall!70,line width=.55pt] (0,0) circle (.2) (0,0) circle (.4);
        \draw[replarge!80,line width=.6pt] (0,0) circle (.8);
        \draw[black!62,densely dotted,line width=.65pt] (0,0) circle (.09);
        \repPoints\repCenters
        \node[text=black!62] at (-.20,1.01) {$K$};
        \node[text=black!62] at (.53,1.04) {$V$};
        \node[text=repsmall,anchor=west] at (.18,.36) {$r_{j}$};
        \node[text=replarge,anchor=west] at (.20,.78) {$r_{j+1}$};
        \draw[black!55,line width=.4pt] (-.43,.29)--(-.064,.064);
        \node[anchor=south east] at (-.43,.29) {$r_{0}$};
      \end{tikzpicture}%
    }
    \caption{$K$ and distance scales}
  \end{subfigure}\hfill
  \begin{subfigure}[t]{.32\linewidth}
    \centering
    \resizebox{\linewidth}{!}{%
      \begin{tikzpicture}[x=3cm,y=3cm,font=\small,every node/.style={inner sep=.6pt}]
        \repWindow
        \path[fill=black!7,draw=black!47,line width=.65pt] \repK;
        \repV
        \repBox
        \draw[repsmall!32,densely dotted,line width=.5pt] (0,0) circle (.4);
        \draw[replarge!32,densely dotted,line width=.5pt] (0,0) circle (.8);
        \draw[repsmall,line width=.95pt] (-0.5364641780,-1.3642834119) -- (1.1385759296,1.3622969808);
          \fill[repsmall] (0.3010558758,-0.0009932156) circle (1.35pt);
          \draw[replarge,line width=.95pt] (1.1509092717,-0.9761205365) -- (-0.1900768962,1.9293494939);
          \fill[replarge] (0.4804161878,0.4766144787) circle (1.35pt);
        \repPoints\repCenters
        \node[text=black!62] at (-.20,1.01) {$K$};
        \node[text=black!62] at (.53,1.04) {$V$};
        \node[text=repsmall,anchor=east] at (.24,.86) {$r_{j}$};
        \node[text=replarge,anchor=west] at (.42,.70) {$r_{j+1}$};
      \end{tikzpicture}%
    }
    \caption{Supporting halfspaces}
  \end{subfigure}\hfill
  \begin{subfigure}[t]{.32\linewidth}
    \centering
    \resizebox{\linewidth}{!}{%
      \begin{tikzpicture}[x=3cm,y=3cm,font=\small,every node/.style={inner sep=.6pt}]
        \repWindow
        \repV
        \repBox
        \path[fill=repblue!7,draw=repblue,line width=.9pt,line join=miter] (0.5293431635,0.3706060313) -- (0.4003921010,0.6500000000) -- (-0.4923326912,0.6500000000) -- (-0.6498414652,-0.0587894830) -- (-0.6500000000,-0.0603431243) -- (-0.6500000000,-0.5075860527) -- (-0.6124311981,-0.5582144858) -- (-0.0729630088,-0.4446422355) -- (0.1681605658,-0.1820715614) -- (0.2505521868,-0.0832016161) -- cycle;
        \begin{scope}
          \clip (-.65,-.65) rectangle (.65,.65);
          \path[fill=black!10,draw=black!47,line width=.65pt] \repK;
        \end{scope}
        \repPoints\repCenters
        \foreach \p in {(0.33595080,-0.02243047),(0.16720037,-0.22493099)}
          \draw[repblue,line width=.75pt] \p circle (3.2pt);
        \node[text=black!62] at (-.31,.43) {$K\cap Q$};
        \node[text=repblue] at (.34,.58) {$P$};
        \node[text=repblue,anchor=west] at (.42,-.075) {$\Omega$};
        \node[text=black!62] at (.53,1.04) {$V$};
      \end{tikzpicture}%
    }
    \caption{Compact representation}
  \end{subfigure}
  \caption{Construction of a compact cluster representation.
  Black dots represent points of $C$, hollow diamonds mark optimal centers, and gray dashed lines show Voronoi boundaries.
  The square represents $Q$.
  In (a), the gray convex body $K$ contains $r_{0}\BB_{d}$, and the purple and orange annuli illustrate two consecutive scales $r_{j}$ and $r_{j+1}=2r_{j}$.
  In (b), the purple and orange lines bound supporting halfspaces of $K$ selected at these scales.
  At each scale, the selected halfspaces contain $K$, and their intersection excludes the Voronoi boundary in the corresponding annulus.
  In (c), the blue polytope $P\subseteq V$ is obtained by intersecting the selected halfspaces over all scales with $Q$.
  The gray region is $K\cap Q$, and the two circled points form $\Omega=C\setminus P$, giving $C=(X\cap P)\cup\Omega$.
  The scales are exaggerated for visibility.}
  \label{fig:compact-construction}
  \endgroup
\end{figure}
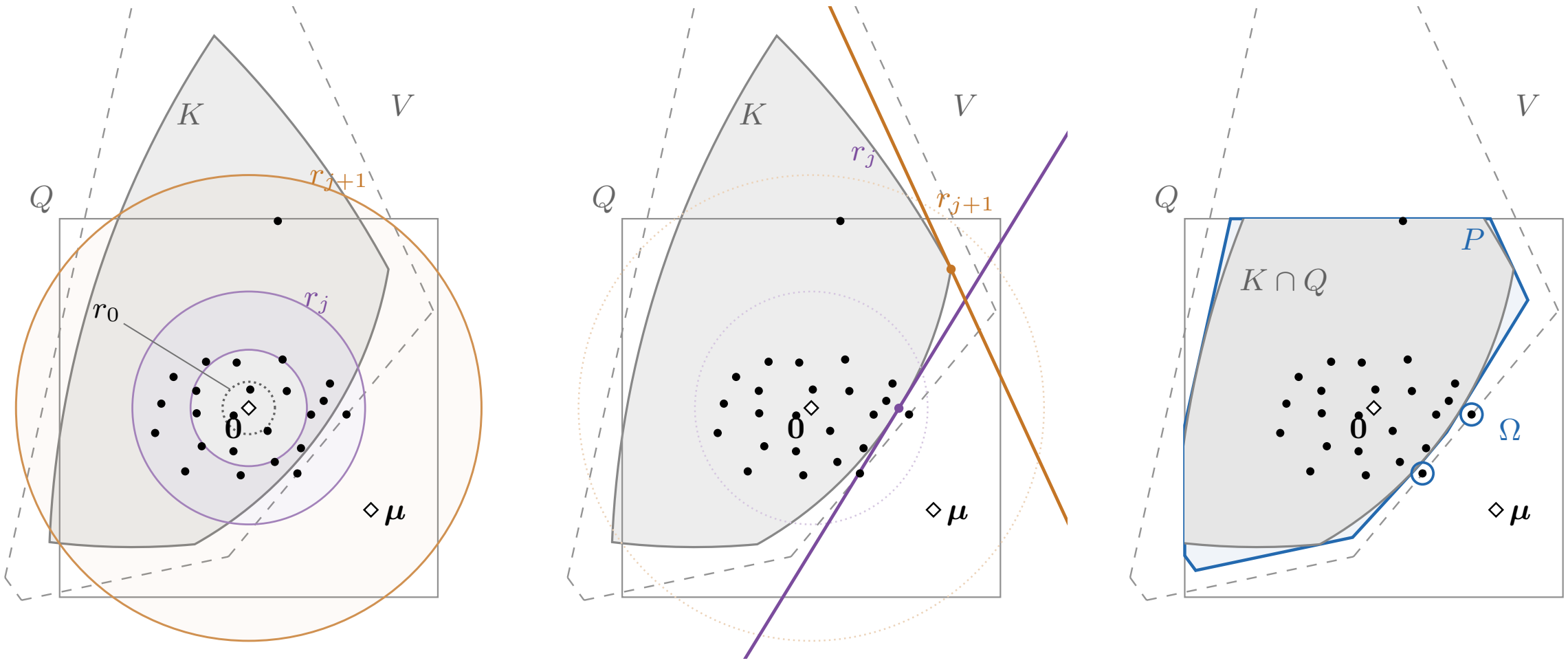

  \begin{proof}[Proof of \Cref{lem:rep-polytope}]
    Define the convex set $K$ as in \Cref{lem:boundary}:
    \begin{equation*}
      K=\bigcap_{\vect{\mu}\in M\setminus\set{\vect{0}}}
      \set{\vect{z}\in\mathbb{R}^{d}:\norm{\vect{z}-\vect{\mu}}^{2}\ge\paren{1+\delta}\norm{\vect{z}}^{2}}.
    \end{equation*}
    Since $M$ is finite with at least two distinct centers and $\vect{0}\in M$, we may set
    \begin{equation*}
      r_{0}=\frac{1}{4}\min_{\vect{\mu}\in M\setminus\set{\vect{0}}}\norm{\vect{\mu}}>0,
      \qquad
      R=\frac{12}{\delta}r_{0},
      \qquad
      Q=[-R,R]^{d}.
    \end{equation*}
    Every $\vect{\mu}\in M\setminus\set{\vect{0}}$ satisfies $\norm{\vect{\mu}}\ge4r_{0}$, so every $\vect{z}\in r_{0}\BB_{d}$ satisfies $\norm{\vect{z}}\le\norm{\vect{\mu}}/4$ and
    \begin{equation*}
      \norm{\vect{z}-\vect{\mu}}^{2}-\norm{\vect{z}}^{2}
      =\norm{\vect{\mu}}^{2}-2\angles{\vect{\mu},\vect{z}}
      \ge\frac{\norm{\vect{\mu}}^{2}}{2}
      >\delta\norm{\vect{z}}^{2}.
    \end{equation*}
    Hence $r_{0}\BB_{d}\subseteq K\subseteq V$.
    Moreover, $r_{0}\BB_{d}$ does not meet $\partial V$, since every $\vect{p}\in\partial V$ satisfies $\norm{\vect{p}}=\norm{\vect{p}-\vect{\mu}}\ge\norm{\vect{\mu}}/2\ge2r_{0}>r_{0}$ for some $\vect{\mu}\in M\setminus\set{\vect{0}}$.

    On the other hand, fix a center $\vect{\mu}\in M\setminus\set{\vect{0}}$ with $\norm{\vect{\mu}}=4r_{0}$.
    For every $\vect{z}\in K$, the defining inequality for $\vect{\mu}$ and the triangle inequality give $\sqrt{1+\delta}\,\norm{\vect{z}}\le\norm{\vect{z}-\vect{\mu}}\le\norm{\vect{z}}+4r_{0}$, and hence
    \begin{equation*}
      \norm{\vect{z}}
      \le\frac{4r_{0}}{\sqrt{1+\delta}-1}
      =\frac{4\paren{\sqrt{1+\delta}+1}}{\delta}r_{0}
      <\frac{12}{\delta}r_{0}
      =R,
    \end{equation*}
    where the strict inequality uses $0<\delta\le1/4$.
    Thus $K\subseteq R\BB_{d}\subseteq Q$, and in particular $K$ is a bounded closed convex set with nonempty interior and $\vect{0}\in K$.

    We now approximate $K$ at different scales by considering the annuli $r_{j}/2<\norm{\vect{z}}\le r_{j}$, where $r_{j}=2^{j}r_{0}$ for $j\in[J]$ and
    \begin{equation*}
      J=\ceil[\bigg]{\log_{2}\paren[\Big]{\frac{\sqrt{d}R}{r_{0}}}}
      =\ceil[\Big]{\log_{2}\paren[\Big]{\frac{12\sqrt{d}}{\delta}}}
      =\bigO_{d}\paren[\Big]{\log\frac{1}{\delta}}.
    \end{equation*}
    Since $r_{0}\BB_{d}\cap\partial V=\varnothing$ and $Q\subseteq\sqrt{d}R\BB_{d}\subseteq r_{J}\BB_{d}$, these annuli cover $\partial V\cap Q$.
    For each $j\in[J]$, apply \Cref{lem:approx} to $K$ with radius $r_{j}$ and approximation parameter $\delta/64$.
    This gives a convex polytope $P_{j}\supseteq K$ with $\deg(P_{j})=\bigO_{d}\paren{\delta^{-(d-1)/2}}$ satisfying $P_{j}\cap r_{j}\BB_{d}\subseteq K+\frac{\delta r_{j}}{64}\BB_{d}$.
    By \Cref{lem:boundary}, every $\vect{p}\in\partial V$ with $r_{j}/2<\norm{\vect{p}}\le r_{j}$ has distance greater than $\delta r_{j}/10$ from $K$, and hence lies outside $P_{j}$.
    Define $P=Q\cap\bigcap_{j=1}^{J}P_{j}$.
    Figure~\ref{fig:compact-construction} illustrates this multi-scale construction in the plane.

    Since $K\subseteq Q$ and $K\subseteq P_{j}$ for each $j\in[J]$, we have $K\subseteq P$.
    Furthermore, $P\cap\partial V=\varnothing$, as every point of $\partial V\cap Q$ lies outside some $P_{j}$ and $\partial V\setminus Q$ lies outside $Q$.
    Because $P$ is convex and contains $\vect{0}\in V$, any point of $P$ outside $V$ would yield a segment in $P$ meeting $\partial V$, so $P\subseteq V$.
    Finally, $P$ is the intersection of the $2d$ halfspaces defining $Q$ with the halfspaces defining $P_{1},\ldots,P_{J}$, so $P$ has $\bigO_{d}\paren{J\delta^{-(d-1)/2}}=\bigO_{d}\paren{\delta^{-(d-1)/2}\log\paren{1/\delta}}$ facets.
  \end{proof}

  \subsection{Overlap of optimal cluster balls}
  \label{sec:ply}

  In this subsection, we bound the overlap of the full cluster balls of an optimal clustering, so that we can apply \Cref{thm:bisep} to bound the number of clusters in a subfamily whose full balls contain a common point.
  The bound applies to any subfamily whose assigned clusters contain at most $b$ points, with $b$ treated as a parameter.
  Fix an optimal clustering of an instance $\paren{X,k}$ of \kzclustering with center set $M^{*}$, and write $C_{i}$ and $\vect{\mu}_{i}=\vect{\mu}_{z}\paren{C_{i}}$ for its clusters and optimal centers.
  Let $n_{i}=\card{C_{i}}$, and use the full cluster balls defined in Section~\ref{sec:prelim}.

  The proof compares the cost of deleting a center with the saving from opening a new one.
  Consider $t$ optimal clusters, each with at most $b$ points, whose full balls contain a common point and have radii in $\bracket{R,2R}$.
  We first find two nearby centers: deleting one and assigning its cluster to the other incurs a small cost.
  We then open a new center to serve a group of farthest points from the remaining clusters, saving $\Omega_{d}\paren{tR^{z}}$.
  The number of centers stays the same, so optimality requires that this saving cannot exceed the deletion cost.
  Comparing the two bounds therefore limits $t$ in terms of $b$.

  When all centers lie in $\ball{\vect{z}}{2R}$ and their full cluster balls have radii in the same range $\bracket{R,2R}$, the following lemma guarantees a pair of nearby centers at distance $\bigO_{d}\paren{Rt^{-1/(d-1)}}$.
  Otherwise, each Voronoi cell would contain a large $(d-1)$-dimensional ball centered at its site, perpendicular to the segment joining the site to the corresponding point in that cell.
  Using this point as the apex gives a $d$-dimensional cone of height at least $R$ contained in the cell.
  These cones have disjoint interiors and all lie in a ball of radius $4R$ and volume $\bigO_{d}\paren{R^{d}}$, so a standard packing argument gives a contradiction.

  \begin{figure}[t]
  \centering
  \begingroup
  \input{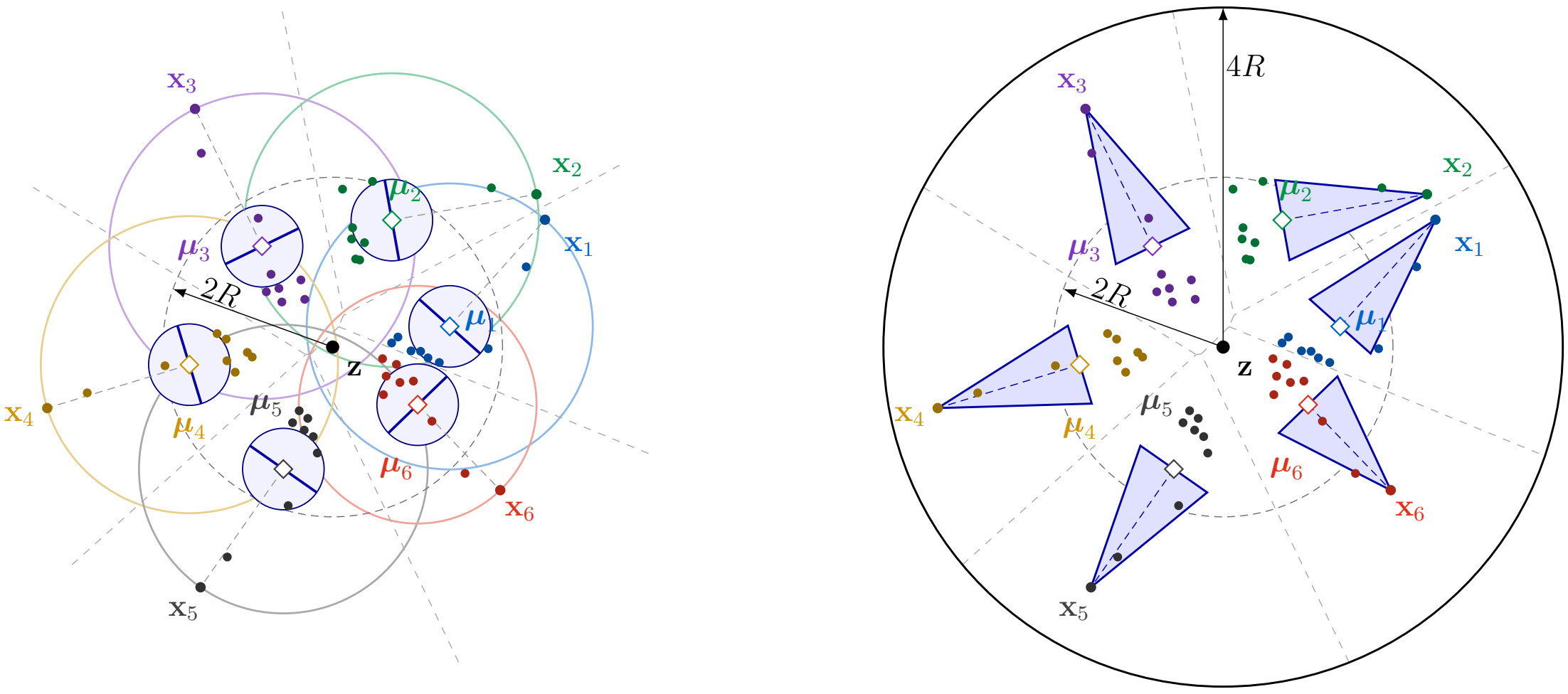}
  \begin{subfigure}[t]{0.48\linewidth}
    \centering
    \resizebox{!}{6.6cm}{%
  \begin{tikzpicture}[
    x=1.15cm,
    y=1.15cm,
    voronoi/.style={gray!65,dashed,thin},
    cone/.style={fill=blue!12,draw=blue!65!black,thick},
    axis/.style={densely dashed,black!40,thin},
    point/.style={circle,fill=black,inner sep=1.8pt},
    site/.style={diamond,draw=black,fill=white,inner sep=1.8pt,line width=.6pt},
    radiusmark/.style={-{Latex[length=1.7mm]},thin},
    every node/.style={font=\large}
  ]
    \path[use as bounding box] (-4.18,-4.18) rectangle (4.18,4.18);
    \OverlapExampleCoordinates
    \coordinate (muLabel3) at ($(mu3)+(-.80,-.05)$);
    \coordinate (muLabel4) at ($(mu4)+(0,-.75)$);
    \coordinate (muLabel5) at ($(mu5)+(-.20,.75)$);
    \coordinate (muLabel6) at ($(mu6)+(-.25,-.75)$);

    \foreach \idx/\angle/\rad/\dir/\len in \NearbySitesData {
      \coordinate (mu\idx) at (\angle:\rad);
      \coordinate (x\idx) at ($(mu\idx)+(\dir:\len)$);
      \pgfmathsetmacro{\normalangle}{\dir+90}
      \pgfmathsetmacro{\oppositeangle}{\dir-90}
      \coordinate (baseA\idx) at
        ($(mu\idx)+(\normalangle:0.48)$);
      \coordinate (baseB\idx) at
        ($(mu\idx)+(\oppositeangle:0.48)$);
    }

    \foreach \idx/\angle/\rad/\dir/\len in \NearbySitesData {
      \draw[ExampleCluster\idx!45,solid,line width=.75pt]
        (mu\idx) circle[radius=\len];
    }

    \begin{scope}
      \clip (z) circle[radius=4];
      \OverlapExampleVoronoiEdges
    \end{scope}

    \draw[densely dashed,black!55]
      (z) circle[radius=2];

    \foreach \idx in {1,...,6} {
      \fill[blue!5] (mu\idx) circle[radius=.48];
      \draw[blue!50!black,line width=.5pt] (mu\idx) circle[radius=.48];
      \draw[axis] (mu\idx) -- (x\idx);
      \draw[blue!65!black,line width=1pt] (baseA\idx) -- (baseB\idx);
    }

    \draw[radiusmark] (z) -- (160:2)
      node[
        pos=0.73,
        above,
        sloped,
        inner sep=1pt
      ] {$2R$};

    \foreach \idx in {1,...,6} {
      \foreach \s in {0,...,7} {
        \fill[ExampleCluster\idx!75!black] (p\idx-\s) circle[radius=1.7pt];
      }
    }

    \foreach \idx/\angle/\rad/\dir/\len in \NearbySitesData {
      \node[site,draw=ExampleCluster\idx] at (mu\idx) {};
      \fill[ExampleCluster\idx!75!black] (x\idx) circle[radius=2pt];
      \node[text=ExampleCluster\idx,inner sep=1pt]
        at (muLabel\idx) {$\vect{\mu}_{\idx}$};
      \ifnum\idx=1
        \node[text=ExampleCluster\idx,anchor=north west] at ($(x1)+(.12,-.10)$) {$\vect{x}_{1}$};
      \else\ifnum\idx=2
        \node[text=ExampleCluster\idx,anchor=south west] at ($(x2)+(.08,.10)$) {$\vect{x}_{2}$};
      \else
        \node[text=ExampleCluster\idx,inner sep=1pt] at ($(x\idx)+(\dir:.34)$) {$\vect{x}_{\idx}$};
      \fi\fi
    }

    \node[point,label=below right:{$\vect{z}$}] at (z) {};
  \end{tikzpicture}
    }
    \caption{Contained balls}
  \end{subfigure}\hfill
  \begin{subfigure}[t]{0.48\linewidth}
    \centering
    \resizebox{!}{6.6cm}{%
  \begin{tikzpicture}[
    x=1.15cm,
    y=1.15cm,
    voronoi/.style={gray!65,dashed,thin},
    cone/.style={fill=blue!12,draw=blue!65!black,thick},
    axis/.style={densely dashed,blue!65!black,thin},
    point/.style={circle,fill=black,inner sep=1.8pt},
    site/.style={diamond,draw=black,fill=white,inner sep=1.8pt,line width=.6pt},
    radiusmark/.style={-{Latex[length=1.7mm]},thin},
    every node/.style={font=\large}
  ]
    \path[use as bounding box] (-4.18,-4.18) rectangle (4.18,4.18);
    \OverlapExampleCoordinates
    \coordinate (muLabel3) at ($(mu3)+(-.80,-.05)$);
    \coordinate (muLabel4) at ($(mu4)+(0,-.75)$);
    \coordinate (muLabel5) at ($(mu5)+(-.20,.75)$);
    \coordinate (muLabel6) at ($(mu6)+(-.25,-.75)$);

    \foreach \idx/\angle/\rad/\dir/\len in \NearbySitesData {
      \coordinate (mu\idx) at (\angle:\rad);
      \coordinate (x\idx) at ($(mu\idx)+(\dir:\len)$);
      \pgfmathsetmacro{\normalangle}{\dir+90}
      \pgfmathsetmacro{\oppositeangle}{\dir-90}
      \coordinate (baseA\idx) at
        ($(mu\idx)+(\normalangle:0.48)$);
      \coordinate (baseB\idx) at
        ($(mu\idx)+(\oppositeangle:0.48)$);
    }

    \begin{scope}
      \clip (z) circle[radius=4];
      \OverlapExampleVoronoiEdges
    \end{scope}

    \draw[densely dashed,black!55]
      (z) circle[radius=2];

    \foreach \idx in {1,...,6} {
      \path[cone]
        (baseA\idx) -- (x\idx) -- (baseB\idx) -- cycle;
      \draw[axis]
        (mu\idx) -- (x\idx);
    }

    \draw[thick] (z) circle[radius=4];

    \draw[radiusmark] (z) -- (90:4)
      node[pos=.83,right,inner sep=1pt] {$4R$};
    \draw[radiusmark] (z) -- (160:2)
      node[
        pos=0.73,
        above,
        sloped,
        inner sep=1pt
      ] {$2R$};

    \foreach \idx in {1,...,6} {
      \foreach \s in {0,...,7} {
        \fill[ExampleCluster\idx!75!black] (p\idx-\s) circle[radius=1.7pt];
      }
    }

    \foreach \idx/\angle/\rad/\dir/\len in \NearbySitesData {
      \node[site,draw=ExampleCluster\idx] at (mu\idx) {};
      \fill[ExampleCluster\idx!75!black] (x\idx) circle[radius=2pt];
      \node[text=ExampleCluster\idx,inner sep=1pt]
        at (muLabel\idx) {$\vect{\mu}_{\idx}$};
      \ifnum\idx=1
        \node[text=ExampleCluster\idx,anchor=north west] at ($(x1)+(.12,-.10)$) {$\vect{x}_{1}$};
      \else\ifnum\idx=2
        \node[text=ExampleCluster\idx,anchor=south west] at ($(x2)+(.08,.10)$) {$\vect{x}_{2}$};
      \else
        \node[text=ExampleCluster\idx,inner sep=1pt] at ($(x\idx)+(\dir:.34)$) {$\vect{x}_{\idx}$};
      \fi\fi
    }

    \node[point,label=below right:{$\vect{z}$}] at (z) {};
  \end{tikzpicture}
    }
    \caption{Cone packing}
  \end{subfigure}
  \caption{Cone packing in Voronoi cells.
  Colored dots represent points of the original clusters, with a different color for each cluster.
  Hollow diamonds mark the centers $\vect{\mu}_{i}$, and gray dashed lines show Voronoi boundaries.
  The black dot marks the reference point $\vect{z}$.
  In (a), the pale solid circles bound the full cluster balls, and the gray dashed circle bounds $\ball{\vect{z}}{2R}$, which contains all centers.
  If the centers are pairwise more than $\delta$ apart, each blue ball of radius $\delta/2$ lies in its center's Voronoi cell.
  The bold segments are cone bases perpendicular to $\vect{x}_{i}-\vect{\mu}_{i}$.
  In (b), each base is joined to $\vect{x}_{i}$ to form a cone of height in $\bracket{R,2R}$.
  These cones have pairwise disjoint interiors and all lie in $\ball{\vect{z}}{4R}$, so comparing their total volume with that of this ball shows that two distinct centers are at distance $\bigO_{d}\paren{Rp^{-1/(d-1)}}$.}
  \label{fig:sites}
  \endgroup
\end{figure}

\begin{lemma}
  \label{lem:sites}
  Let $R>0$, $t \geq 2$, and $M=\set{\vect{\mu}_{1},\vect{\mu}_{2},\ldots,\vect{\mu}_{t}}$ be a set of distinct points in $\ball{\vect{z}}{2R}$.
  Suppose that, for every $i\in\bracket{t}$, there is a point $\vect{x}_{i}\in\cell_{M}\paren{\vect{\mu}_{i}}$ satisfying $R\le\norm{\vect{x}_{i}-\vect{\mu}_{i}}\le2R$.
  There are distinct $i,j\in\bracket{t}$ such that
  \begin{equation*}
    \norm{\vect{\mu}_{i}-\vect{\mu}_{j}} = \bigO_{d}\paren[\Big]{ R t^{-\frac{1}{d-1}}}.
  \end{equation*}
\end{lemma}

\begin{proof}
  Write $\operatorname{vol}(A)$ for the volume of a measurable set $A$ in its ambient Euclidean space.
  Let
  \begin{equation*}
    \delta
    =
    \paren[\Big]{
      \frac{d8^{d}}{t} \cdot \frac{\operatorname{vol}\paren{\BB_{d}}}{\operatorname{vol}\paren{\BB_{d-1}}}
    }^{\frac{1}{d-1}}\cdot R,
  \end{equation*}
  Suppose, for a contradiction, that $\norm{\vect{\mu}_{i}-\vect{\mu}_{j}}>\delta$ for all distinct $i,j\in\bracket{t}$.
  Since $t\ge2$ and all centers belong to $\ball{\vect{z}}{2R}$, this assumption implies $\delta<4R$.
  We will construct one cone in each Voronoi cell and show that their total volume exceeds that of a ball containing all of them.

  First, $\ball{\vect{\mu}_{i}}{\frac{\delta}{2}}\subseteq\cell_{M}\paren{\vect{\mu}_{i}}$ for every $i\in\bracket{t}$.
  Indeed, for any $\vect{y}\in\ball{\vect{\mu}_{i}}{\frac{\delta}{2}}$ and $j\ne i$,
  \begin{equation*}
    \norm{\vect{y}-\vect{\mu}_{j}}
    \ge
    \norm{\vect{\mu}_{i}-\vect{\mu}_{j}}-\norm{\vect{y}-\vect{\mu}_{i}}
    >
    \delta-\norm{\vect{y}-\vect{\mu}_{i}}
    \ge
    \norm{\vect{y}-\vect{\mu}_{i}}.
  \end{equation*}

  For each $i\in\bracket{t}$, let $\mathrm{Cone}_{i}$ be the solid cone with apex $\vect{x}_{i}$ whose base is the $\paren{d-1}$-dimensional disk of radius $\frac{\delta}{2}$ centered at $\vect{\mu}_{i}$ in the hyperplane perpendicular to $\vect{x}_{i}-\vect{\mu}_{i}$.
  Its base belongs to $\ball{\vect{\mu}_{i}}{\frac{\delta}{2}}$, and its apex belongs to $\cell_{M}\paren{\vect{\mu}_{i}}$.
  By the convexity of the Voronoi cell, $\mathrm{Cone}_{i}\subseteq\cell_{M}\paren{\vect{\mu}_{i}}$.
  Consequently, these cones have pairwise disjoint interiors.
  Their construction is illustrated in Figure~\ref{fig:sites}.

  The height of $\mathrm{Cone}_{i}$ is $\norm{\vect{x}_{i}-\vect{\mu}_{i}}\ge R$, so
  \begin{equation*}
    \operatorname{vol}\paren{\mathrm{Cone}_{i}}
    =
    \frac{\operatorname{vol}\paren{\BB_{d-1}}}{d}
    \paren[\Big]{\frac{\delta}{2}}^{d-1}
    \norm{\vect{x}_{i}-\vect{\mu}_{i}}
    \ge
    \frac{\operatorname{vol}\paren{\BB_{d-1}}}{d}
    \paren[\Big]{\frac{\delta}{2}}^{d-1}R.
  \end{equation*}

  On the other hand, every cone belongs to $\ball{\vect{z}}{4R}$.
  Indeed, every point in its base has distance at most $2R+\frac{\delta}{2}<4R$ from $\vect{z}$, while its apex satisfies
  \begin{equation*}
    \norm{\vect{x}_{i}-\vect{z}}
    \le
    \norm{\vect{x}_{i}-\vect{\mu}_{i}}+\norm{\vect{\mu}_{i}-\vect{z}}
    \le4R.
  \end{equation*}
  The claimed containment follows from the convexity of the ball.

  Since the cones have pairwise disjoint interiors, we obtain
  \begin{equation*}
      \operatorname{vol}\paren{\BB_{d}}\paren{4R}^{d}
      \ge
      \sum_{i=1}^{t}\operatorname{vol}\paren{\mathrm{Cone}_{i}}
      \ge
      \frac{t\operatorname{vol}\paren{\BB_{d-1}}}{d}
      \paren[\Big]{\frac{\delta}{2}}^{d-1}R
      =2\operatorname{vol}\paren{\BB_{d}}\paren{4R}^{d},
  \end{equation*}
  a contradiction.
\end{proof}

  \Cref{lem:sites} supplies the pair of nearby centers needed for the cost comparison; we now use it to bound the overlap of the full cluster balls.
  Among $t$ full cluster balls containing a common point and having radii in $\bracket{R,2R}$, it gives two centers at distance $\bigO_{d}\paren{Rt^{-1/(d-1)}}$.
  Since each cluster has at most $b$ points, reassigning one cluster to the other center increases the cost by at most $\bigO_{d,z}\paren{bR^{z}t^{-2/(d-1)}}$ and makes one center available.
  A covering argument finds a ball of radius $R/2$ containing farthest points from $\Omega_{d}\paren{t}$ remaining clusters.
  Placing the available center at the center of this ball saves $\Omega_{d}\paren{tR^{z}}$ in cost.
  Optimality requires this saving to be no larger than the reassignment increase, yielding $t=\bigO_{d,z}\paren{b^{(d-1)/(d+1)}}$.
  We then use optimality again to bound the number of radius scales by $\bigO_{z}\paren{\log b}$, yielding the full overlap bound.

\clusterballoverlap*
  \begin{proof}
    If the optimal cost is zero, the full cluster balls are distinct singletons and have ply one.
    Otherwise, \Cref{lem:strict} gives distinct centers.
    Fix a point $\vect{z}$ and first consider $t$ balls containing $\vect{z}$ with radii in $\bracket{R,2R}$, where $R>0$.
    The case $t\le1$ is immediate, so assume $t\ge2$.
    Their centers lie in $\ball{\vect{z}}{2R}$.
    A farthest point of each cluster is a witness for Lemma~\ref{lem:sites}, because it is nearest to its own center among all optimal centers, and hence among this subcollection.
    There are two centers $\vect{\mu}_{i}$ and $\vect{\mu}_{j}$ at distance $\bigO_{d}\paren{Rt^{-1/(d-1)}}$.
    Delete $\vect{\mu}_{i}$ and assign all points of $C_{i}$ to $\vect{\mu}_{j}$, leaving all other assignments and centers unchanged.
    Since $\vect{\mu}_{i}$ is an optimal center of $C_{i}$, apply \Cref{lem:shift} to bound the increase in cost:
    \begin{equation}
      \label{eq:merge-cost}
      \begin{aligned}
        \sum_{\vect{x}\in C_{i}}\norm{\vect{x}-\vect{\mu}_{j}}^{z}-\cost_{z}\paren{C_{i}}
        \le{}&\frac{z(z-1)}{2}n_{i}\paren[\Big]{R_{i}+\norm{\vect{\mu}_{i}-\vect{\mu}_{j}}}^{z-2}\norm{\vect{\mu}_{i}-\vect{\mu}_{j}}^{2} \\
        \le{}&\frac{z(z-1)}{2}b\paren{6R}^{z-2}\norm{\vect{\mu}_{i}-\vect{\mu}_{j}}^{2}
        =\bigO_{d,z}\paren[\big]{bR^{z}t^{-\frac{2}{d-1}}}.
      \end{aligned}
    \end{equation}
    Here we use $n_{i}\le b$, $R_{i}\le2R$, and $\norm{\vect{\mu}_{i}-\vect{\mu}_{j}}\le4R$; the last bound uses the distance estimate above.

    The farthest points of the remaining $t-1$ clusters lie in $\ball{\vect{z}}{4R}$ and have original assigned distances at least $R$.
    Cover this ball by a constant number, depending only on $d$, of balls of radius $\frac{R}{2}$.
    By the pigeonhole principle, one of these balls contains farthest points from $\Omega_{d}\paren{t}$ surviving clusters.
    Let $\vect{y}$ be the center of this covering ball, and let $X'$ consist of these farthest points.
    Move the center from $\vect{\mu}_{i}$ to $\vect{y}$ and assign $X'$ to it, keeping $C_{i}$ assigned to $\vect{\mu}_{j}$; see Figure~\ref{fig:exchange}.

    \begin{figure}[t]
  \centering
  \begingroup
  \input{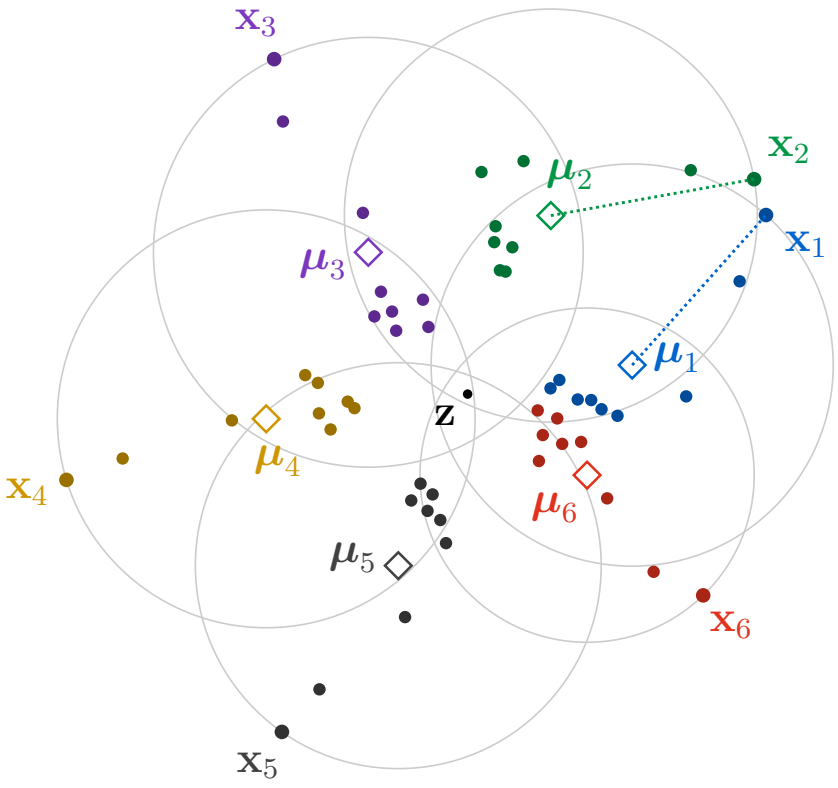}
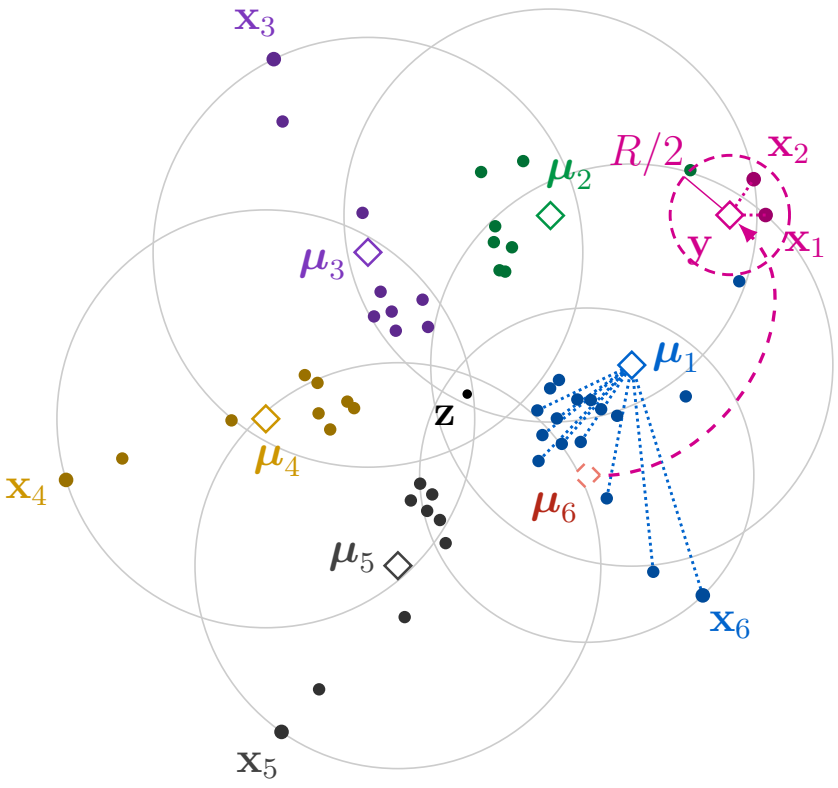
  \begin{subfigure}[t]{0.48\linewidth}
    \centering
    \def\ExampleAfter{0}
    \resizebox{!}{6.6cm}{%
\begin{tikzpicture}[
  x=1.15cm,y=1.15cm,
  originalball/.style={draw=black!20,line width=.45pt},
  center/.style={diamond,fill=white,inner sep=1.9pt,line width=.7pt},
  every node/.style={font=\large,inner sep=1pt}
]
  \path[use as bounding box] (-4.18,-4.18) rectangle (4.18,4.18);
  \OverlapExampleCoordinates
  \foreach \idx/\angle/\rad/\dir/\len in \NearbySitesData {
    \draw[originalball] (mu\idx) circle[radius=\len];
  }
  \foreach \idx/\angle/\rad/\dir/\len in \NearbySitesData {
    \edef\pointcolor{ExampleCluster\idx}
    \ifnum\ExampleAfter=1
      \ifnum\idx=6 \def\pointcolor{ExampleCluster1}\fi
    \fi
    \foreach \s in {0,...,7} {
      \fill[\pointcolor!75!black] (p\idx-\s) circle[radius=1.7pt];
    }
    \ifnum\ExampleAfter=1
      \ifnum\idx<3 \def\pointcolor{ExampleNewCenter}\fi
    \fi
    \fill[\pointcolor!75!black] (x\idx) circle[radius=2.0pt];
    \ifnum\idx=1
      \node[text=\pointcolor,anchor=north west] at ($(x1)+(.12,-.10)$) {$\vect{x}_{1}$};
    \else\ifnum\idx=2
      \node[text=\pointcolor,anchor=south west] at ($(x2)+(.08,.10)$) {$\vect{x}_{2}$};
    \else
      \node[text=\pointcolor] at ($(x\idx)+(\dir:.34)$) {$\vect{x}_{\idx}$};
    \fi\fi

    \ifnum\ExampleAfter=1
      \ifnum\idx=6\else
        \node[center,draw=ExampleCluster\idx] at (mu\idx) {};
        \node[text=ExampleCluster\idx] at (muLabel\idx) {$\vect{\mu}_{\idx}$};
      \fi
    \else
      \node[center,draw=ExampleCluster\idx] at (mu\idx) {};
      \node[text=ExampleCluster\idx] at (muLabel\idx) {$\vect{\mu}_{\idx}$};
    \fi
  }
  \ifnum\ExampleAfter=1
    \draw[ExampleNewCenter,densely dashed,line width=.8pt]
      (y) circle[radius=.5];
    \draw[ExampleNewCenter,thin] (y) -- ++(140:.5)
      node[pos=.90,above left] {$R/2$};
    \draw[ExampleNewCenter,densely dotted,line width=.8pt] (x1) -- (y) -- (x2);
    \node[center,draw=ExampleNewCenter] at (y) {};
    \node[text=ExampleNewCenter,anchor=north east] at ($(y)+(-.10,-.14)$) {$\vect{y}$};
  \else
    \draw[ExampleCluster1,densely dotted,line width=.8pt] (mu1) -- (x1);
    \draw[ExampleCluster2,densely dotted,line width=.8pt] (mu2) -- (x2);
  \fi
  \fill[black] (z) circle[radius=1.3pt];
  \node[anchor=north east] at ($(z)+(-.06,-.06)$) {$\vect{z}$};
\end{tikzpicture}
    }
    \caption{Before reassignment}
  \end{subfigure}\hfill
  \begin{subfigure}[t]{0.48\linewidth}
    \centering
    \def\ExampleAfter{1}
    \resizebox{!}{6.6cm}{%
\begin{tikzpicture}[
  x=1.15cm,y=1.15cm,
  originalball/.style={draw=black!20,line width=.45pt},
  center/.style={diamond,fill=white,inner sep=1.9pt,line width=.7pt},
  every node/.style={font=\large,inner sep=1pt}
]
  \path[use as bounding box] (-4.18,-4.18) rectangle (4.18,4.18);
  \OverlapExampleCoordinates
  \foreach \idx/\angle/\rad/\dir/\len in \NearbySitesData {
    \draw[originalball] (mu\idx) circle[radius=\len];
  }
  \foreach \s in {0,...,7} {
    \draw[ExampleCluster1,densely dotted,line width=.8pt]
      (p6-\s) -- (mu1);
  }
  \draw[ExampleCluster1,densely dotted,line width=.8pt] (x6) -- (mu1);

  \foreach \idx/\angle/\rad/\dir/\len in \NearbySitesData {
    \edef\pointcolor{ExampleCluster\idx}
    \ifnum\ExampleAfter=1
      \ifnum\idx=6 \def\pointcolor{ExampleCluster1}\fi
    \fi
    \foreach \s in {0,...,7} {
      \fill[\pointcolor!75!black] (p\idx-\s) circle[radius=1.7pt];
    }
    \ifnum\ExampleAfter=1
      \ifnum\idx<3 \def\pointcolor{ExampleNewCenter}\fi
    \fi
    \fill[\pointcolor!75!black] (x\idx) circle[radius=2.0pt];
    \ifnum\idx=1
      \node[text=\pointcolor,anchor=north west] at ($(x1)+(.12,-.10)$) {$\vect{x}_{1}$};
    \else\ifnum\idx=2
      \node[text=\pointcolor,anchor=south west] at ($(x2)+(.08,.10)$) {$\vect{x}_{2}$};
    \else
      \node[text=\pointcolor] at ($(x\idx)+(\dir:.34)$) {$\vect{x}_{\idx}$};
    \fi\fi

    \ifnum\ExampleAfter=1
      \ifnum\idx=6\else
        \node[center,draw=ExampleCluster\idx] at (mu\idx) {};
        \node[text=ExampleCluster\idx] at (muLabel\idx) {$\vect{\mu}_{\idx}$};
      \fi
    \else
      \node[center,draw=ExampleCluster\idx] at (mu\idx) {};
      \node[text=ExampleCluster\idx] at (muLabel\idx) {$\vect{\mu}_{\idx}$};
    \fi
  }
  \ifnum\ExampleAfter=1
    \draw[ExampleNewCenter,dashed,line width=.9pt,-{Latex[length=2mm]},shorten >=3pt]
      (mu6) to[out=-5,in=-45,looseness=1.15] (y);
    \node[center,draw=ExampleCluster6!65,dashed] at (mu6) {};
    \node[text=ExampleCluster6!80!black]
      at (muLabel6) {$\vect{\mu}_{6}$};
    \draw[ExampleNewCenter,densely dashed,line width=.8pt]
      (y) circle[radius=.5];
    \draw[ExampleNewCenter,thin] (y) -- ++(140:.5)
      node[pos=.90,above left] {$R/2$};
    \draw[ExampleNewCenter,densely dotted,line width=.8pt] (x1) -- (y) -- (x2);
    \node[center,draw=ExampleNewCenter] at (y) {};
    \node[text=ExampleNewCenter,anchor=north east] at ($(y)+(-.10,-.14)$) {$\vect{y}$};
  \else
    \draw[ExampleCluster1,densely dotted,line width=.8pt] (mu1) -- (x1);
    \draw[ExampleCluster2,densely dotted,line width=.8pt] (mu2) -- (x2);
  \fi
  \fill[black] (z) circle[radius=1.3pt];
  \node[anchor=north east] at ($(z)+(-.06,-.06)$) {$\vect{z}$};
\end{tikzpicture}
    }
    \caption{After reassignment}
  \end{subfigure}
  \caption{Center exchange argument.
  Colored dots represent points of the original clusters, with a different color for each cluster.
  Hollow diamonds mark the centers $\vect{\mu}_{i}$, and gray dashed lines show Voronoi boundaries.
  The black dot marks the reference point $\vect{z}$.
  In (a), the original clusters are shown.
  In (b), the point assignments after the center exchange are shown.
  All points of $C_{6}$ are assigned to $\vect{\mu}_{1}$, the center at $\vect{\mu}_{6}$ is moved to $\vect{y}$, and the farthest points $\vect{x}_{1},\vect{x}_{2}$ from two surviving clusters are assigned to $\vect{y}$.
  The blue dotted lines show the reassignment of every point of $C_{6}$ to $\vect{\mu}_{1}$.
  The dashed diamond marks the former position of $\vect{\mu}_{6}$, and the dashed arrow shows its move to $\vect{y}$.
  Gray circles show the original full cluster balls in both panels; the magenta circle is $\ball{\vect{y}}{R/2}$.
  The optimality of the original clustering implies that the total cost of the reassignment is at least as large as the original cost, which yields $p = \bigO(b^{(d-1)/(d+1)})$.
  }
  \label{fig:exchange}
  \endgroup
\end{figure}

    Apply \Cref{lem:exchange}~(b) to obtain
    \begin{equation*}
      \sum_{\vect{x}\in X'}\paren[\big]{\cost_{z}\paren{\vect{x},M^{*}}-\norm{\vect{x}-\vect{y}}^{z}}
      \le\sum_{\vect{x}\in C_{i}}\norm{\vect{x}-\vect{\mu}_{j}}^{z}-\cost_{z}\paren{C_{i}}.
    \end{equation*}
    The left-hand side is at least $\card{X'}\paren[\big]{R^{z}-(R/2)^{z}}=\Omega_{d}\paren{tR^{z}}$, since $z\ge2$.
    The merge-cost estimate~\eqref{eq:merge-cost} bounds the right-hand side by $\bigO_{d,z}\paren[\big]{bR^{z}t^{-2/(d-1)}}$.
    Therefore,
    \begin{equation}
      \label{eq:single-scale-ply}
      tR^{z}=\bigO_{d,z}\paren[\big]{bR^{z}t^{-\frac{2}{d-1}}},
      \qquad
      t=\bigO_{d,z}\paren[\big]{b^{\frac{d-1}{d+1}}}.
    \end{equation}
    The same conclusion covers smaller $t$ by increasing the constant.

    It remains to control the number of radius scales of the balls containing $\vect{z}$.
    Order all their radii as $R_{1}\le R_{2}\le\cdots\le R_{t}$.
    If $t\le2$, there is nothing to prove.
    Otherwise, let $\vect{y}$ be a farthest point of the cluster with radius $R_{t}$.
    Reassign $C_{1}$ from $\vect{\mu}_{1}$ to $\vect{\mu}_{2}$, then move the center at $\vect{\mu}_{1}$ to $\vect{y}$ and assign $\vect{y}$ to it.
    Apply \Cref{lem:exchange}~(b) to obtain
    \begin{equation*}
      \norm{\vect{y}-\vect{\mu}_{t}}^{z}-\norm{\vect{y}-\vect{y}}^{z}
      \le\sum_{\vect{x}\in C_{1}}\norm{\vect{x}-\vect{\mu}_{2}}^{z}-\cost_{z}\paren{C_{1}}.
    \end{equation*}
    The left-hand side equals $R_{t}^{z}$, so \Cref{lem:shift} and the fact that both balls contain $\vect{z}$ give
    \begin{equation*}
      \begin{aligned}
        R_{t}^{z}
        \le{}&\frac{z(z-1)}{2}n_{1}\paren[\Big]{R_{1}+\norm{\vect{\mu}_{1}-\vect{\mu}_{2}}}^{z-2}\norm{\vect{\mu}_{1}-\vect{\mu}_{2}}^{2} \\
        \le{}&\frac{z(z-1)}{2}b\paren{3R_{2}}^{z-2}\paren{2R_{2}}^{2}
        =2z(z-1)3^{z-2}bR_{2}^{z}.
      \end{aligned}
    \end{equation*}
    Here we use $\norm{\vect{\mu}_{1}-\vect{\mu}_{2}}\le R_{1}+R_{2}\le2R_{2}$.
    Hence $R_{t}\le\paren[\big]{2z(z-1)3^{z-2}b}^{1/z}R_{2}$.
    Distinct centers imply that at most one radius-zero ball contains $\vect{z}$; thus $R_{2}>0$.
    Except for the first ball, the radii occupy $\bigO_{z}\paren{\log b}$ intervals of the form $\bracket{R,2R}$.
    Applying the bound~\eqref{eq:single-scale-ply} in each interval proves the lemma.
  \end{proof}

  Notice that the proof bounds the relevant radius ratio using optimality.
  It does not compare the largest and smallest distances in the input.
  This is why no aspect-ratio assumption is required.
  Additionally, the size bound concerns the assigned cluster $C_{i}$, not all input points lying in $B_{i}$.

\subsection{Conclusion}

We developed three geometric tools: compact exact representations of clusters, a sublinear ply bound for full cluster balls, and a biweighted sphere separator that generalizes the classical theorem of Miller, Teng, Thurston, and Vavasis~\cite{MTTV} and its weighted counterpart due to Smith and Wormald~\cite{smith1998geometric}.
By combining these tools, we obtained a deterministic exact algorithm for continuous \kmeans in every fixed dimension $d \ge 2$ that runs in $2^{\logO_{d}\paren{n^{1-1/d}}}$ time and polynomial space.
For rational inputs in the bit-RAM model, we proved a matching lower bound under weak ETH up to polylogarithmic factors in the exponent.
The enumeration of compact cluster representations contributes one such factor.
Whether all these factors can be removed remains open.

\bibliography{references}
\section*{AI Statement}

This project began in February 2026.
Working without AI, the authors developed a compact representation of optimal clusters and used it to obtain a subexponential-time exact algorithm for planar Euclidean $k$-means.
The compact representation was subsequently optimized with OpenAI's GPT-5.5.
The lower-bound construction in dimension $d$ was inspired by the standard framework of~\cite{deBerg}.

For the higher-dimensional algorithm, we worked interactively with GPT-6 Astra for more than a month.
During this work, we chose to use sphere separators and established a bound on the ply of the full cluster balls.
The resulting algorithm was subexponential but did not attain the target exponent.
We then proposed binning clusters by size and analyzing the cutting charge separately in each bin, with the help of GPT-6.2 Sol. 
This led to the exact algorithm presented here, with running time $2^{\logO_{d}\paren{n^{1-1/d}}}$.

The writing, plotting and checking was also assisted with Google's Gemini 4 Neon.

The authors independently verified the proofs, the running-time analysis, and the lower-bound reduction.
The authors take full responsibility for the content and correctness of the paper.

\appendix

\section{Lower Bounds in Fixed Dimension}
\label{sec:hardness}

\begin{theorem}
  \label{thm:eth}

  Fix $d\ge2$ and $0<\varepsilon<1-1/d$. If exact \kmeans on $n$ distinct, unit-weight points in $\mathbb{Z}^d$ admits a deterministic algorithm running in time $2^{\bigO\paren{n^{1-1/d-\varepsilon}}}L^{\bigO(1)}$, then there is a constant $\rho=\rho(d,\varepsilon)>0$ such that unrestricted \threesat on a formula $\varphi$ with $N$ variables can be solved deterministically in time $2^{\bigO\paren{N^{1-\rho}}}|\varphi|^{\bigO(1)}$.
  Here $L$ and $|\varphi|$ are the binary input lengths of the clustering instance and the formula, respectively. The implication holds even when the integer coordinate magnitudes are bounded by a polynomial in $n$.
\end{theorem}

All running times in this section count bit operations.
We first apply Calabro's quantitative sparsification theorem~\cite[Theorem~5.15]{CalabroThesis} to the unrestricted \threesat instance.
We then reduce each resulting formula to bounded occurrence and use the constructive grid embeddings of de Berg et al.~\cite{deBerg}.
The alternating variable matchings, clause attachments, and local unit-edge parity changes are adapted from the planar reduction of Mahajan, Nimbhorkar, and Varadarajan~\cite[Section~3.3]{Mahajan}.
The construction uses a constant number of copies at each cycle location and refines the grid by a constant factor, yielding $\bigO_d(\ell^d)$ points for a grid of side length $\ell$.
We establish a constant cost gap in the auxiliary instance, then perturb and scale its points to obtain distinct integer points while preserving the gap.

We begin by describing how the grid embedding determines the variable cycles and clause points.

\subsection{Construction}
\label{sec:layout}  

A $(3,3)$-CNF formula has at most three literals per clause and at most three occurrences of each variable.
Its incidence graph has a vertex for each variable and each clause and an edge for each literal occurrence. 
A grid embedding in $\bracket{\ell}^{d}$ assigns each vertex a distinct grid point and represents each edge by a simple path of unit grid edges between its endpoints.
Two paths may meet only at a grid point assigned to a shared endpoint, and no internal grid point of a path is assigned to a graph vertex.

\defproblema{\gridsat}
  {A $(3,3)$-CNF formula $\psi$ and a grid embedding of its incidence graph in $\bracket{\ell}^{d}$.}
  {Decide whether $\psi$ is satisfiable.}

Let $\psi$ be the bounded occurence boolean formula with $N$ variables.
Without loss of generality, we assume that every variable is used in a clause, and every clause is non-empty.
For $d=2$, the construction of de Berg et al.~\cite[proof of Theorem~3.2]{deBerg} produces an equisatisfiable formula $\psi$ with a planar grid embedding of side length $\bigO(N)$.
For $d\ge3$, we use strong cube wiring~\cite[Theorem~3.5]{deBerg} to route two paths per literal occurrence in a box of side length $\bigO_d(N^{1/(d-1)})$.
In either case, the grid side length is $\ell=\bigO_d(N^{1/(d-1)})$.

\begin{figure}[tbp]
  \centering
  \begingroup
  \input{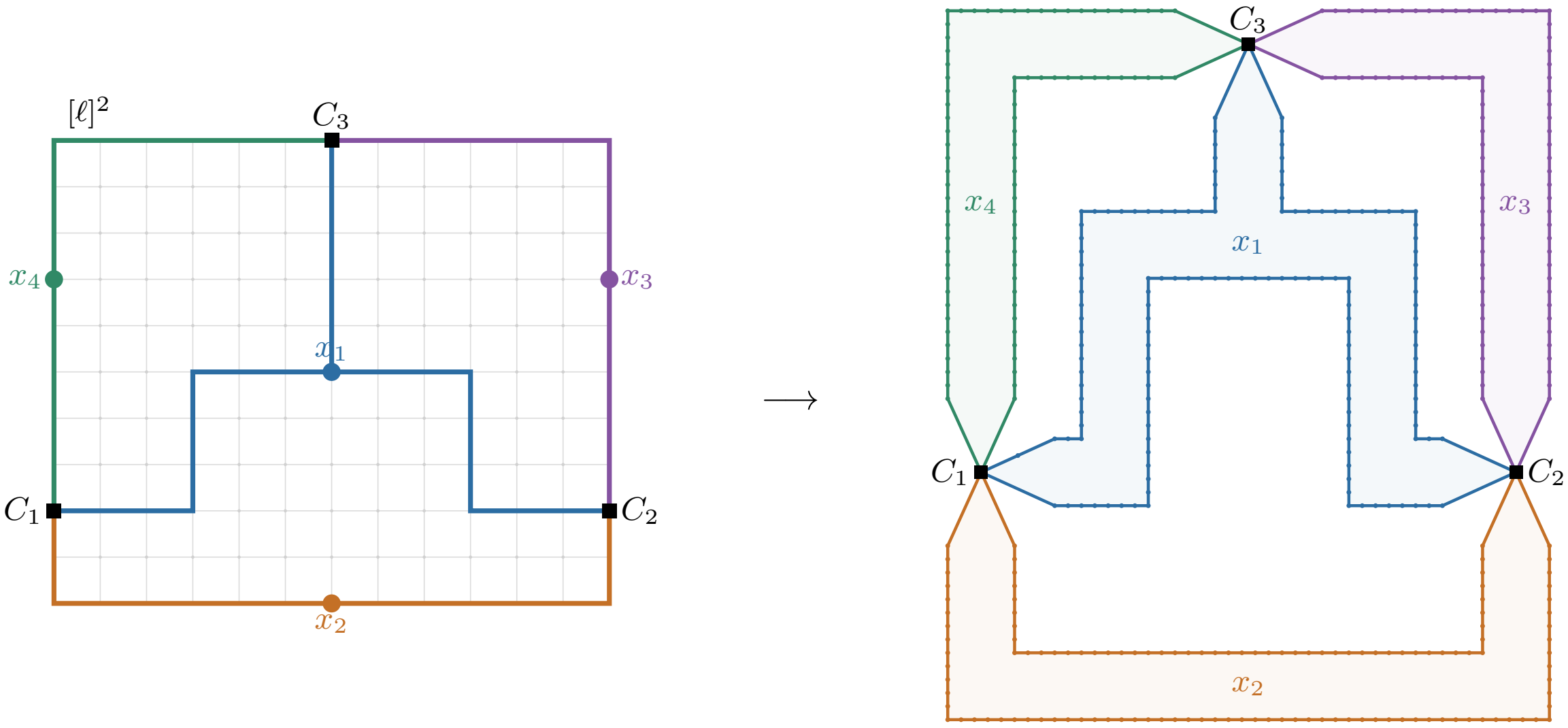}
  \begin{minipage}[c]{0.44\linewidth}
    \centering
    \socgLowerGridPanel
    \subcaption{Grid embedding}
  \end{minipage}\hfill
  \begin{minipage}[c]{0.07\linewidth}
    \centering
    $\longrightarrow$
  \end{minipage}\hfill
  \begin{minipage}[c]{0.44\linewidth}
    \centering
    \socgLowerCyclePanel{0}
    \subcaption{Even variable cycles}
  \end{minipage}
  \endgroup
  \caption{A planar grid embedding (a) and its schematic variable cycles (b).}
  \label{fig:grid}
\end{figure}

We adapt the planar construction of Mahajan, Nimbhorkar, and Varadarajan~\cite[Section~3.3]{Mahajan}.
Each literal occurrence has an outgoing route and a return route between its variable and its clause.
A unit segment joins the routes at the clause and serves as the \emph{attachment edge}; its endpoints form the \emph{attachment pair}.
At the variable, the two routes and their attachment edge replace a designated interval on the boundary of a square.
The intervals for distinct occurrences are disjoint, so these replacements give one cycle per variable.
Figure~\ref{fig:grid} illustrates the planar routing.

For $d=2$, scale the grid embedding by a sufficiently large integer constant $B$ and translate it by $(1/2,1/2)$.
As described earlier, the two routes for each occurrence follow the boundaries of a width-five strip around its incidence path.
At a right-angle bend, one route turns inside the corner and the other goes around the outside.
Center an axis-aligned square at each translated variable vertex.
Choose its half-side to be a fixed half-integer large enough that the width-five strips meet its sides away from the corners.
The strip boundaries meet the square at the endpoints of the interval they replace.
At the clause, the strip boundaries align with the two paths leaving the attachment edge.
Take every integer grid point on the resulting cycle boundary as a cycle location.

For $d\ge3$, we place the variable gadgets on one face of a grid box and the clause gadgets on the opposite face.
We use the strong cube-wiring theorem of de Berg et al.~\cite[Theorem~3.5]{deBerg} to route two paths per literal occurrence, with no two paths sharing a grid vertex.

Use local coordinates in which the clause point is $(1/2,1/2)$ and the attachment edge joins $(4,0)$ to $(4,1)$.
In higher dimensions, all other coordinates are fixed throughout this local configuration.
When the matching selects the attachment edge, the optimal center for its cycle points alone is the midpoint $(4,1/2)$.
This midpoint is at distance $7/2$ from the clause point.

Each rectilinear variable cycle has even length because the integer grid is bipartite.
Fix a reference edge outside the clause configurations and number the cycle edges in order, starting at zero.
The even-indexed edges and the odd-indexed edges form the two \emph{alternating perfect matchings}, which we call the true and false matchings, respectively.

\begin{figure}[tbp]
  \centering
  \begingroup
  \definecolor{socgcapblue}{RGB}{44,109,163}
  \pgfmathsetmacro{\capq}{1/sqrt(2)}
  \pgfmathsetmacro{\capa}{(2-\capq-sqrt(2-(2-\capq)^2))/2}
  \pgfmathsetmacro{\capb}{(2-\capq+sqrt(2-(2-\capq)^2))/2}
  \newcommand{\socgLowerParityCap}[1]{%
    \resizebox{\linewidth}{!}{%
    \begin{tikzpicture}[x=.75cm,y=.75cm,font=\small,
      capline/.style={draw=socgcapblue,line width=1.05pt,line join=round},
      capdot/.style={fill=socgcapblue},
      every node/.style={inner sep=1.5pt}]
      \path[use as bounding box] (-.35,-2.85) rectangle (8.0,3.10);
      \coordinate (Au) at (3.5,.5);
      \coordinate (Al) at (3.5,-.5);
      \coordinate (Pu) at (5.5,2.5);
      \coordinate (Pl) at (5.5,-2.5);
      \ifnum#1=0\relax
        \draw[capline] (Pu) -- (3.5,2.5) -- (Au);
        \draw[capline] (Pl) -- (3.5,-2.5) -- (Al);
        \foreach \x/\y in {3.5/1.5,3.5/2.5,4.5/2.5,
                            3.5/-1.5,3.5/-2.5,4.5/-2.5} {
          \fill[capdot] (\x,\y) circle[radius=1.15pt];
        }
        \draw[black!55,dashed,line width=.5pt]
          (0,0) -- node[above=3pt,text=black] {$\frac{7}{2}$} (3.5,0);
        \node at (4.55,3.48) {$4$ edges};
      \else
        \draw[black!24,densely dashed,line width=.65pt]
          (Pu) -- (3.5,2.5) -- (Au);
        \draw[black!24,densely dashed,line width=.65pt]
          (Pl) -- (3.5,-2.5) -- (Al);
        \coordinate (Bu) at ({3.5+\capa},{.5+\capb});
        \coordinate (Cu) at ({3.5+\capa+\capq},{.5+\capb+\capq});
        \coordinate (Bl) at ({3.5+\capa},{-.5-\capb});
        \coordinate (Cl) at ({3.5+\capa+\capq},{-.5-\capb-\capq});
        \draw[capline] (Au) -- (Bu) -- (Cu) -- (Pu);
        \draw[capline] (Al) -- (Bl) -- (Cl) -- (Pl);
        \foreach \v in {Bu,Cu,Bl,Cl} {
          \fill[capdot] (\v) circle[radius=1.15pt];
        }
        \node at (4.55,3.48) {$3$ edges};
      \fi
      \draw[black,line width=2.6pt] (Al) -- (Au);
      \foreach \v in {Au,Al,Pu,Pl} {
        \fill[capdot] (\v) circle[radius=1.35pt];
      }
      \foreach \y in {-2.5,2.5} {
        \draw[capline] (5.5,\y) -- (7.5,\y);
        \foreach \x in {6.5,7.5} {
          \fill[capdot] (\x,\y) circle[radius=1.15pt];
        }
        \draw[socgcapblue,line width=.8pt,-{Stealth[length=3.5pt,width=3pt]}]
          (7.58,\y) -- (7.94,\y);
      }
      \fill[black] (0,0) circle[radius=1.35pt];
      \node[anchor=north east] at (-.03,-.05) {$\vect{p}$};

    \begin{scope}[every node/.style={font=\scriptsize,text=black,inner sep=1pt}]
  \path (6.5,-2.5) -- node[midway,above=2pt] {$0$} (Pl);

  \ifnum#1=0\relax
    \path (Pl) -- node[midway,above=2pt] {$1$} (4.5,-2.5);
    \path (4.5,-2.5) -- node[midway,above=2pt] {$2$} (3.5,-2.5);
    \path (3.5,-2.5) -- node[midway,left=2pt] {$3$} (3.5,-1.5);
    \path (3.5,-1.5) -- node[midway,left=2pt] {$4$} (Al);
    \path (Al) -- node[midway,left=2pt] {$5$} (Au);
    \path (Au) -- node[midway,left=2pt] {$6$} (3.5,1.5);
    \path (3.5,1.5) -- node[midway,left=2pt] {$7$} (3.5,2.5);
    \path (3.5,2.5) -- node[midway,below=2pt] {$8$} (4.5,2.5);
    \path (4.5,2.5) -- node[midway,below=2pt] {$9$} (Pu);
    \path (Pu) -- node[midway,below=2pt] {$10$} (6.5,2.5);
  \else
    \path (Pl) -- node[midway,above=2pt] {$1$} (Cl);
    \path (Cl) -- node[midway,above right] {$2$} (Bl);
    \path (Bl) -- node[midway,right=2pt] {$3$} (Al);
    \path (Al) -- node[midway,right=2pt] {$4$} (Au);
    \path (Au) -- node[midway,right=2pt] {$5$} (Bu);
    \path (Bu) -- node[midway,below right] {$6$} (Cu);
    \path (Cu) -- node[midway,below=2pt] {$7$} (Pu);
    \path (Pu) -- node[midway,below=2pt] {$8$} (6.5,2.5);
  \fi
\end{scope}
      
    \end{tikzpicture}%
    }%
  }
  \begin{subfigure}[t]{0.45\linewidth}
    \centering
    \socgLowerParityCap{0}
    \caption{Rectilinear choice}
  \end{subfigure}\hfill
  \begin{subfigure}[t]{0.45\linewidth}
    \centering
    \socgLowerParityCap{1}
    \caption{Beveled choice}
  \end{subfigure}
  \endgroup
  \caption{Each four-edge corner in (a) becomes a three-edge path in (b), with the black attachment edge fixed.
The dashed lines in (b) show the original corners.
The attachment edge changes from index $5$ to index $4$, switching its parity.}
  \label{fig:parity}
\end{figure}
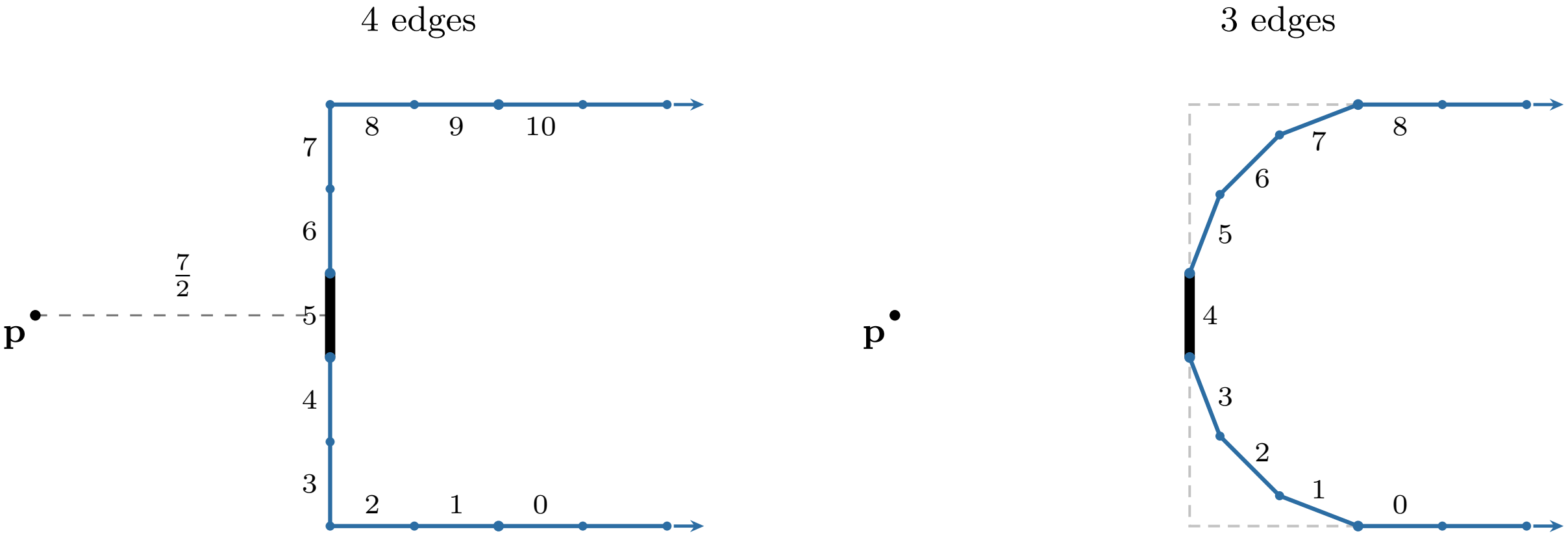

A \emph{bevel} at an attachment edge replaces the four-edge corner path at each endpoint by a three-edge path with the same endpoints and unit edge lengths, as illustrated in \Cref{fig:parity}.

We use the bevel to put the attachment edge for an occurrence of the variable itself in the true matching, and the attachment edge for an occurrence of its negation in the false matching. 
The next lemma shows that these choices can be made independently while keeping every cycle even and every edge of unit length.

\begin{lemma}[Literal encoding]
  \label{lem:literal-encoding}
  The bevels can be chosen so that the attachment edge for each occurrence of the variable itself belongs to the true matching, and the attachment edge for each occurrence of its negation belongs to the false matching.
  The bevels preserve unit edge lengths, keep each variable cycle even, and leave the attachment edges fixed.
\end{lemma}

\begin{proof}
  On each variable cycle, choose an edge outside all subpaths that may be beveled.
  Starting with this edge at index zero, number the edges in order around the cycle.
  The even-indexed edges form the true matching, and the odd-indexed edges form the false matching.
  After each bevel, number the edges again from the same starting edge and in the same direction.

  We describe the bevel process.
  Use the same coordinates as above in the plane containing the clause point and the attachment edge, with the clause point at $(1/2,1/2)$ and the attachment edge joining $(4,0)$ to $(4,1)$.
  Starting at $(4,1)$ and following the cycle away from the attachment edge, the four-edge path visits $(4,2)$, $(4,3)$, $(5,3)$, and $(6,3)$ in that order.
  Replace it by the path through
  \begin{equation*}
    (4,1),\quad (4+\alpha,1+\beta),\quad
    (4+\alpha+q,1+\beta+q),\quad (6,3),
  \end{equation*}
  where $q=1/\sqrt{2}$ and $0<\alpha<\beta<1$ satisfy $\alpha^2+\beta^2=1$ and $\alpha+\beta=2-q$.
  Such a choice exists because $1<2-q<\sqrt{2}$.
  The new step vectors are $(\alpha,\beta)$, $(q,q)$, and $(\beta,\alpha)$, so each has unit length.
  (See \Cref{fig:parity}).
  
  Reflecting this replacement across the line $y=1/2$ gives the replacement at $(4,0)$.
  The other attachment configurations follow by symmetry.
  Both replacements stay in the local plane, with all other coordinates fixed.
  The attachment edge stays fixed, so its midpoint remains at distance $7/2$ from the clause point.

  The attachment edge and the four edges on either side form a nine-edge subpath.
  Number the nine edges of the subpath from 1 to 9, so the attachment edge is edge 5. 
  The edges immediately outside the subpath are edges 0 and 10. 
  Beveling shortens each side by one edge, moving the attachment edge from position 5 to position 4. 
  The preceding edge stays at position 0, and the following edge moves from position 10 to position 8. 
  Thus the attachment edge changes parity while the edges on either side keep theirs.
  See \Cref{fig:parity}.
  
  The subpaths for distinct occurrences are disjoint, so beveling one switches its attachment edge without switching any other attachment edge. 
  We bevel wherever necessary to put the attachment edge for the variable itself in the true matching and the attachment edge for its negation in the false matching. 
  This sets all the attachment edges simultaneously.
\end{proof}

\begin{figure}[tbp]
  \centering
  \begingroup
  \input{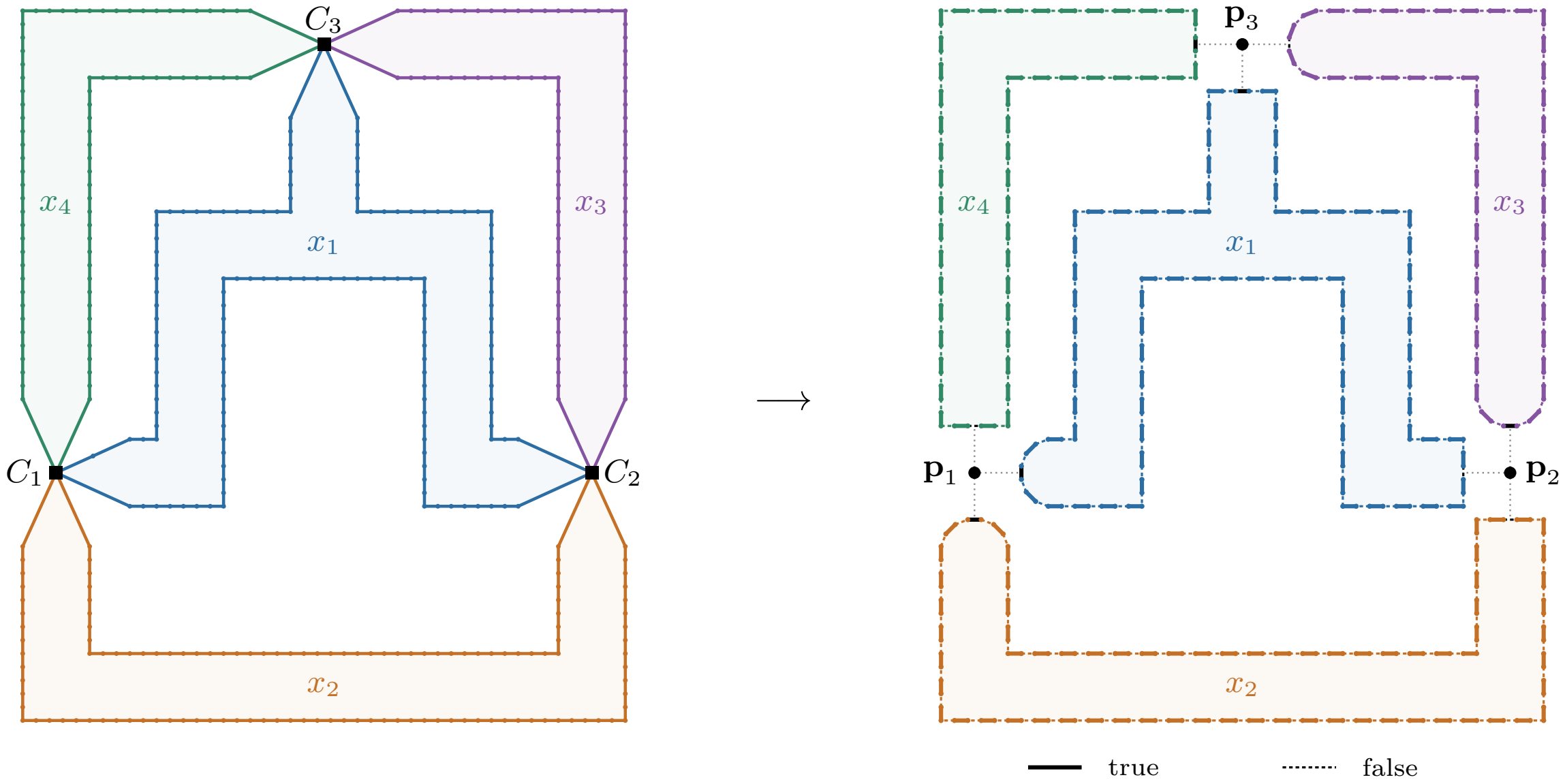}
  \begin{minipage}[c]{0.44\linewidth}
    \centering
    \socgLowerCyclePanel{0}
    \subcaption{Before local replacement}
  \end{minipage}\hfill
  \begin{minipage}[c]{0.07\linewidth}
    \centering
    $\longrightarrow$
  \end{minipage}\hfill
  \begin{minipage}[c]{0.44\linewidth}
    \centering
    \socgLowerCyclePanel{1}
    \subcaption{After local replacement}
  \end{minipage}
  \endgroup
  \caption{The clause attachments before (a) and after (b) beveling.    
  Solid and dashed edges in (b) show the true and false matchings.}
  \label{fig:clause}
\end{figure}

Once a matching is chosen on each variable cycle, a clause has a selected attachment pair exactly when at least one of its literals is true under the corresponding assignment. 
This completes the construction of the auxiliary instance. 
The clause points have half-integer coordinates in their local planes, and the bevels can introduce irrational coordinates. 
We establish the cost gap for this auxiliary instance before rounding and scaling its points to obtain integer coordinates.

Let $v$ be the number of cycle locations after beveling and let $m$ be the number of clauses in $\psi$.
Place $M$ unit-weight copies at each cycle location, for a sufficiently large absolute constant $M$, and one unit-weight point at each clause location.
The auxiliary instance has $n=Mv+m$ points and center budget $k=v/2$.

\subsection{Correctness of the reduction}
\label{sec:gap}

The center budget $k=v/2$ lets us use one center for each pair in an alternating perfect matching.
For a consecutive pair in the variable cycle, the center is at the midpoint, and each of its $2M$ copies is at distance $1/2$, giving a total cost of $M/2$.
The $v/2$ pairs therefore contribute a baseline cost of $Mv/4$.

For a clause point and one of its attachment pairs, the squared distance from the clause point to the pair midpoint is $R=(7/2)^2=49/4$.
Adding the clause point moves the center a fraction $1/(2M+1)$ of the way from the midpoint toward the clause point, increasing the cost by $\frac{2M}{2M+1}R$.
A satisfying assignment lets each of the $m$ clause points join a selected attachment pair at this cost, giving the target $T=Mv/4+\frac{2Mm}{2M+1}R$.

Call a nonempty cluster \emph{paired} if its cycle locations are exactly the two endpoints of a cycle edge.
A paired cluster may also contain clause points.

\begin{lemma}[Cycle cost bound]
  \label{lem:cycle-cost}
  Consider an optimal clustering, and let $b$ be the number of unpaired clusters containing cycle points and $h$ the number of nonempty clusters containing only clause points.
  The cycle points contribute at least $\frac{Mv}{4}+\frac{M}{6}b+\frac{5M}{6}h$ to the clustering cost.
\end{lemma}

\begin{proof}
  A cluster containing just one cycle location forces another cluster to contain at least three.
  Otherwise, at most $v/2$ clusters would cover at most $1+2(v/2-1)=v-1$ cycle locations.
  We now bound the cost of these groupings.

  For a cluster containing $t\ge1$ distinct cycle locations $\vect{u}_1,\ldots,\vect{u}_t$, the contribution of its cycle points is at least their cost at their centroid $\bar{\vect{u}}$.
  Expanding the squares gives
  \begin{equation}
    \label{eq:pairwise-dist}
  \begin{aligned}
    M\sum_{i=1}^t \norm{\vect{u}_i-\bar{\vect{u}}}^2
    &= M\left(\sum_{i=1}^t \norm{\vect{u}_i}^2
          -\frac{1}{t}\norm{\sum_{i=1}^t\vect{u}_i}^2\right)\\
    &= \frac{M}{t}\sum_{1\le i<j\le t}
      \left(\norm{\vect{u}_i}^2+\norm{\vect{u}_j}^2
        -2\angles{\vect{u}_i,\vect{u}_j}\right)\\
    &= \frac{M}{t}\sum_{1\le i<j\le t}\norm{\vect{u}_i-\vect{u}_j}^2.
  \end{aligned}
\end{equation}
The first equality follows by expanding the squared distances and using $\sum_i\vect{u}_i=t\bar{\vect{u}}$.
For the second equality, expand $\norm{\sum_i\vect{u}_i}^2$ as $\sum_i\norm{\vect{u}_i}^2+2\sum_{i<j}\angles{\vect{u}_i,\vect{u}_j}$.
After factoring out $M/t$, each squared norm appears with coefficient $t-1$, which is exactly the number of unordered pairs containing its index.
The last equality follows by combining the three terms for each pair into $\norm{\vect{u}_i-\vect{u}_j}^2$.
A paired cluster therefore contributes at least $M/2$, since its two locations are one unit apart.

    We show that the cycle points in an unpaired cluster with $t$ distinct cycle locations contribute at least $2M(t-1)/3$.
    For $t=1$, the bound is zero.
    For $t=2$, the two locations are nonconsecutive and hence at distance at least $\sqrt{2}$, so the pairwise-distance formula~\eqref{eq:pairwise-dist} gives a cost of at least $\frac{M}{2}(\sqrt{2})^2=M$.
    For $t\ge3$, every triple of locations contains a nonconsecutive pair, since the variable cycles have no triangles.
    Each pair belongs to exactly $t-2$ triples, so there are at least $\binom{t}{3}/(t-2)=\frac13\binom{t}{2}$ nonconsecutive pairs.
    Every pair contributes at least $1$ to the sum of squared distances, and every nonconsecutive pair contributes at least one more.
    The pairwise-distance formula~\eqref{eq:pairwise-dist} therefore gives a cost of at least $\frac{M}{t}\cdot\frac43\binom{t}{2}=\frac{2M}{3}(t-1)$.

  A paired cluster has $t=2$, so its cycle points contribute at least $M/2=M(t-1)/2$.
  For an unpaired cluster, the lower bound is $2M(t-1)/3=M(t-1)/2+M(t-1)/6$.
  We therefore sum the baseline $M(t-1)/2$ over all clusters containing cycle points and add $M(t-1)/6$ for each unpaired cluster containing cycle points.
  
  Let $g$ count the clusters containing cycle points.
  The sum of $t-1$ over those clusters is $v-g$.
  Each of the $g-b$ paired clusters contributes one to that sum, leaving $v-2g+b$ for the unpaired clusters.
  The total contribution of the cycle points is therefore at least
  \begin{equation*}
      \frac{M}{2}(v-g)+\frac{M}{6}(v-2g+b)
      =\frac{Mv}{4}+\frac{M}{6}b+\frac{5M}{6}\left(\frac v2-g\right)
      \ge\frac{Mv}{4}+\frac{M}{6}b+\frac{5M}{6}h,
  \end{equation*}
  where the last inequality follows from $g+h\le k=v/2$.
\end{proof}

\begin{lemma}[Cost gap]
  \label{lem:gap}
  For a sufficiently large absolute constant $M$, the optimum with at most $k$ centers is $T$ if $\psi$ is satisfiable and at least $T+1/4$ otherwise.
\end{lemma}

\begin{proof}
  Given a satisfying assignment, choose the corresponding alternating perfect matching on each variable cycle.
  Assign each clause point to a selected attachment pair of a true literal.
  No two clause points choose the same pair, since both would be within distance $7/2$ of its midpoint, whereas distinct clause points are at least $16$ apart.
  Centering each group at its centroid gives assigned cost $T$, so the nearest-center cost is at most $T$.

  For the lower bound, fix an optimal clustering in which all points at each cycle location are assigned together, and let $b$ and $h$ be as in Lemma~\ref{lem:cycle-cost}.
  At any center, at most one clause point is at distance strictly less than $8$, since distinct clause points are at least $16$ apart.

  In a paired cluster with $r\ge1$ clause points, consider the clause point closest to the center.
  Its squared distance from the pair midpoint is at least $R$.
  By the single-clause calculation above, this point and the cycle points together cost at least $M/2+\frac{2MR}{2M+1}$.
  The other $r-1$ clause points each contribute at least $64$.
  Thus a paired cluster costs at least $M/2+\frac{2MRr}{2M+1}$, including when $r=0$.
  If $r\ge2$, the excess over this bound is at least $(r-1)(64-\frac{2MR}{2M+1})>1/4$.
  If $r=1$ and the pair is outside the clause's attachment pairs, the squared midpoint distance is at least $R+1$, giving excess at least $\frac{2M}{2M+1}>1/4$.

  In each of the other $b+h$ clusters, all clause points except possibly the closest contribute at least $64$ each.
  A cluster of this kind containing $r$ clause points therefore pays at least $\frac{2MR}{2M+1}(r-1)$ for them, with the bound also valid for $r=0$.
  Combining these clause bounds with Lemma~\ref{lem:cycle-cost}, the total cost is at least
  \begin{equation*}
    T+\left(\frac{M}{6}-\frac{2MR}{2M+1}\right)b
     +\left(\frac{5M}{6}-\frac{2MR}{2M+1}\right)h.
  \end{equation*}
  Since $\frac{2MR}{2M+1}\le R$, both coefficients exceed $1/4$ for sufficiently large constant $M$.
  Thus every solution costs at least $T$, and any solution with $b+h>0$ costs more than $T+1/4$.

  If $b=h=0$, all cycle locations are paired consecutively.
  The pairs form an alternating perfect matching on each variable cycle and hence determine a truth assignment.
  If $\psi$ is unsatisfiable, some clause is false under this assignment, so none of its attachment pairs is selected.
  Its point must be assigned to a different pair.
  If it is the only clause point at that pair, the midpoint-distance bound gives excess greater than $1/4$.
  If the pair serves several clause points, the bound for $r\ge2$ gives the same conclusion.
  Thus the optimum is at least $T+1/4$ in the unsatisfiable case.
\end{proof}

The auxiliary instance has optimum $T$ if the formula is satisfiable and at least $T+1/4$ otherwise.
We now round the coordinates, separate coincident points, and scale the resulting points to integers.

\subsection{Distinct integer coordinates}
\label{sec:integer}

The construction and correctness proof give a reduction to an auxiliary $\kmeans$ instance with a constant cost gap.
The bevels can introduce irrational coordinates, and the copies at each cycle location coincide.
We use the gap-preserving rounding of Mahajan, Nimbhorkar, and Varadarajan~\cite[Section~3.4]{Mahajan} to round the nonintegral coordinates of each point to a common rational grid.
These coordinates lie in a coordinate plane that may vary from point to point.
We add distinct small offsets along one direction in the chosen plane to separate coincident copies.
Finally, we clear the common denominator by scaling all coordinates and multiply the threshold by the square of the scaling factor.
This also clears the denominators of the half-integer clause coordinates which arised due the $(1/2,1/2)$ translation.

\begin{proposition}[{\cite[Section~3.4]{Mahajan}}]
  \label{lem:integer}
  In polynomial time, we obtain $n=Mv+m$ distinct, unit-weight points in $\mathbb{Z}^d$ with coordinate magnitudes polynomial in $n$ and a rational threshold $\tau$.
  With the same center budget $k$, the integer instance has optimum at most $\tau$ if and only if $\psi$ is satisfiable.
\end{proposition}

We use the threshold $T+1/8$ on the perturbed instance, so after scaling all coordinates by $S$, the threshold is $\tau=S^2(T+1/8)$.

\subsection{Proof of the running-time implication}

\begin{proof}[Proof of Theorem~\ref{thm:eth}]
  Let $\varphi$ be an unrestricted \threesat instance with $N$ variables.
  Choose a fixed positive rational $\rho\le d\varepsilon/(20(d-1))$, so that
  \begin{equation}
    \label{eq:eth-rho}
    (1+9\rho)\left(1-\frac{d\varepsilon}{d-1}\right)\le 1-\rho.
  \end{equation}
  Apply Calabro's quantitative sparsification theorem~\cite[Theorem~5.15]{CalabroThesis} with clause width three and parameter $1/\lceil N^\rho\rceil$.
  It enumerates at most $2^{\bigO(N^{1-\rho})}$ formulas with polynomial delay, and $\varphi$ is satisfiable if and only if at least one of them is satisfiable.
  Each formula uses at most $N$ variables, and each literal occurs $\bigO(\lceil N^\rho\rceil^9)$ times, so the total number of literal occurrences is $\bigO(N^{1+9\rho})$.

  Apply the occurrence-splitting construction of de Berg et al.~\cite[proof of Proposition~3.1]{deBerg} to each sparsified formula.
  This gives an equisatisfiable $(3,3)$-CNF formula of linear size in the number of literal occurrences.
  For $d=2$, use the planar grid construction of de Berg et al.~\cite[proof of Theorem~3.2]{deBerg}.
  For $d\ge3$, use the strong cube-wiring construction of Section~\ref{sec:layout}.
  In either case, the grid has side length $\ell=\bigO_d(N^{(1+9\rho)/(d-1)})$.

  The construction produces an auxiliary \kmeans instance with $n=Mv+m=\bigO_d(\ell^d)$ points.
  Lemma~\ref{lem:gap} and Proposition~\ref{lem:integer} give an instance with the same number of distinct integer points and a threshold $\tau$.
  Its optimum with at most $k$ centers is at most $\tau$ if and only if the corresponding sparsified formula is satisfiable.
  Each instance is constructed in polynomial time and has binary encoding length polynomial in $N$ for fixed $d$.

  Since $n=\bigO_d(N^{(1+9\rho)d/(d-1)})$, inequality~\eqref{eq:eth-rho} gives $n^{1-1/d-\varepsilon}=\bigO(N^{1-\rho})$.
  Run the assumed exact \kmeans algorithm on each integer instance and accept if any optimum is at most its threshold.
  Each run takes $2^{\bigO(N^{1-\rho})}$ bit operations up to polynomial factors.
  The number of runs has the same bound, so the total, including sparsification and construction, is $2^{\bigO(N^{1-\rho})}|\varphi|^{\bigO(1)}$ bit operations.
\end{proof}

The same sparsification argument gives the corresponding implication for \gridsat.
The planar construction and the higher-dimensional topological grid embedding of de Berg et al.~\cite[Theorems~3.2 and~3.9]{deBerg} give grid side length $\bigO_d(s^{1/(d-1)})$ for a bounded-occurrence formula of size $s$.
Thus, for fixed $0<\gamma<d-1$, a deterministic \gridsat algorithm running in $2^{\bigO(\ell^{d-1-\gamma})}|\psi|^{\bigO(1)}$ bit operations yields a deterministic algorithm for unrestricted \threesat running in $2^{\bigO(N^{1-\rho'})}|\varphi|^{\bigO(1)}$ bit operations.
Here $\rho'>0$ is chosen sufficiently small that $(1+9\rho')(1-\gamma/(d-1))\le 1-\rho'$.

\section{A lower bound for discrete \texorpdfstring{$k$}{k}-means}
\label{app:discrete}

In discrete Euclidean $k$-means, the centers are chosen from a given set of candidates.

\defproblema{\textsc{Discrete Euclidean $k$-Means} (Decision)}
  {A set $X\subseteq\mathbb{Q}^d$ of $M$ clients, a set
   $C\subseteq\mathbb{Q}^d$ of $N$ candidate centers, an integer
   $1\le k\le N$, and a rational threshold $B$.}
  {Decide whether there exists a set $S\subseteq C$ of exactly $k$
   centers such that
   \begin{equation*}
     \sum_{\vect{x}\in X}\min_{\vect{c}\in S}
       \lVert\vect{x}-\vect{c}\rVert_2^2\le B.
   \end{equation*}
  }

\begin{theorem}
  \label{thm:discrete-k-means-lower-bound}
  Fix an integer $d\ge3$ and a constant $0<\varepsilon<1$.
  Suppose that the decision version of \textsc{Discrete Euclidean $k$-Means} in $\mathbb{R}^d$ can be solved deterministically in $2^{O((N+M)^{1-\varepsilon})}L^{O(1)}$ bit operations on instances with $M$ clients, $N\le2M$ candidate centers, and total binary encoding length $L$.
  Then \textsc{3-SAT} on a formula with $n$ variables and $m$ clauses can be solved deterministically in $2^{O((n+m)^{1-\varepsilon})}$ bit operations under the standard indexed encoding.
  In particular, if $m=O(n)$, the running time is $2^{O(n^{1-\varepsilon})}$.
\end{theorem}

We reduce \textsc{3-SAT} to \textsc{Vertex Cover} and then to \textsc{Discrete Euclidean $k$-Means}.

\subsection{Reduction from Vertex Cover}

We use the following property of the moment curve $\gamma(t)=(t,t^2,t^3)$ in $\mathbb{R}^3$.

\begin{proposition}[{Cohen-Addad et al.~\cite[Lemma~2.8]{CdMRR18}}]
  \label{prop:moment-curve-sphere}
  Let $0<t_1<t_2<t_3<t_4$.
  There is a unique sphere through $\gamma(t_1),\gamma(t_2),\gamma(t_3),\gamma(t_4)$.
  If $\vect{b}$ and $r$ are its center and radius, then
  \begin{equation*}
    \lVert\gamma(t)-\vect{b}\rVert_2>r
    \qquad\text{for every }
    t\in(0,t_1)\cup(t_2,t_3)\cup(t_4,\infty).
  \end{equation*}
\end{proposition}

Let $(G,k)$ be a \textsc{Vertex Cover} instance, where $G$ is a simple graph with $N$ vertices and $M\ge1$ edges, and $1\le k\le N$.
We use the moment-curve placement of Cohen-Addad et al.~\cite[Section~4]{CdMRR18}.
Index the vertices as $v_1,\ldots,v_N$ and place a candidate center $\vect{a}_i=\gamma(2i)$ for each $v_i$.
For each edge $e=\{v_i,v_j\}$ with $i<j$, place a client $\vect{b}_e$ at the center of the sphere through $\gamma(2i)$, $\gamma(2i+1)$, $\gamma(2j)$, and $\gamma(2j+1)$, and let $r_e$ be its radius.
Set $C=\{\vect{a}_i:i\in\bracket{N}\}$, $X=\{\vect{b}_e:e\in E(G)\}$, and $B=\sum_{e\in E(G)}r_e^2$.
Use the same budget $k$ in the clustering instance.
For $d>3$, append $d-3$ zero coordinates to every client and candidate, preserving all distances.

\begin{lemma}[Vertex Cover reduction]
  \label{lem:vertex-cover-to-discrete-k-means}
  The construction gives $M$ distinct clients and $N$ distinct candidate centers.
  There is a set of $k$ candidates of cost at most $B$ if and only if $G$ has a vertex cover of size at most $k$.
\end{lemma}

\begin{proof}
  For each edge $e=\{v_i,v_j\}$ with $i<j$, the candidates $\vect{a}_i$ and $\vect{a}_j$ are both at distance $r_e$ from $\vect{b}_e$.
  Every other candidate has an even parameter in $(0,2i)$, $(2i+1,2j)$, or $(2j+1,\infty)$, so it is strictly farther from $\vect{b}_e$ by \Cref{prop:moment-curve-sphere}.
  Thus $\vect{a}_i$ and $\vect{a}_j$ are exactly the nearest candidates to $\vect{b}_e$.
  The candidates have distinct first coordinates, and distinct edges give different pairs of nearest candidates and hence distinct clients.

  Given a vertex cover of size at most $k$, extend it to size $k$ and select the corresponding candidates.
  Every edge has a selected endpoint, so its client contributes exactly $r_e^2$, giving total cost $B$.
  Conversely, if the vertices corresponding to $k$ selected candidates leave an edge $e$ uncovered, its client contributes strictly more than $r_e^2$.
  Every other client $\vect{b}_f$ contributes at least $r_f^2$, so the total cost exceeds $B$.
\end{proof}

It remains to show that we can compute each client $\vect{b}_e$ exactly in polynomial time and that the resulting instance, including the threshold $B$, has polynomial binary encoding length.

\begin{lemma}[Coordinate rationalization]
  \label{lem:discrete-encoding}
  For fixed $d\ge3$, the constructed instance has rational coordinates and a rational threshold.
  Its total binary encoding length is $\bigO_d((N+M)\log N)$, and it can be computed in polynomial time.
\end{lemma}

\begin{proof}
  The candidate coordinates are integers of magnitude $\bigO(N^3)$.
  To compute a client $\vect{b}_e$ before padding, let $\vect{p}_0,\ldots,\vect{p}_3$ be the four points defining its sphere.
  Equating the squared distances from $\vect{b}_e$ to $\vect{p}_a$ and $\vect{p}_0$ gives
  \begin{equation*}
    2\angles{\vect{p}_a-\vect{p}_0,\vect{b}_e}
      =\norm{\vect{p}_a}^2-\norm{\vect{p}_0}^2,
    \qquad a=1,2,3.
  \end{equation*}
  The system is nonsingular because each solution is the center of a sphere through the four points and that sphere is unique.
  The system has integer coefficients and right-hand sides of magnitude polynomial in $N$, since every moment-curve parameter is at most $2N+1$.
  By Cramer's rule, each coordinate of $\vect{b}_e$ is a ratio of integers of magnitude polynomial in $N$ and therefore uses $\bigO(\log N)$ bits.
  The same bound holds for $r_e^2=\norm{\vect{b}_e-\vect{p}_0}^2$.

  The product of the denominators of the $M$ squared radii gives a common denominator with $\bigO(M\log N)$ bits.
  Summing over this denominator gives the same bit bound for the numerator of $B$.
  The total encoding length is therefore $\bigO_d((N+M)\log N)$, and all computations take polynomial time.
\end{proof}

The reduction uses a number of clients and candidate centers linear in the number of variables and clauses of the \textsc{3-SAT} formula.

\subsection{Proof of the running-time implication}

\begin{proof}[Proof of Theorem~\ref{thm:discrete-k-means-lower-bound}]
  Let the \textsc{3-SAT} input have $n$ variables and $m$ clauses.
  Handle empty conjunctions and formulas containing an empty clause directly, and pad each shorter nonempty clause to three literal occurrences by repeating a literal.
  The standard variable-edge and clause-triangle reduction gives a graph with $N=2n+3m$ vertices and $M=n+6m$ edges, and sets $k=n+2m$.
  The formula is satisfiable if and only if the graph has a vertex cover of size at most $k$.

  Lemma~\ref{lem:vertex-cover-to-discrete-k-means} gives an equivalent clustering instance with $N$ candidate centers and $M$ clients.
  Thus $N\le2M$ and $N+M=\bigO(n+m)$.
  By Lemma~\ref{lem:discrete-encoding}, the construction time and the encoding length are polynomial in $n+m$ for fixed $d$.
  The assumed algorithm therefore decides the original formula in $2^{O((n+m)^{1-\varepsilon})}$ bit operations, including the time for the reductions.
  For $m=O(n)$, this is $2^{O(n^{1-\varepsilon})}$.
\end{proof}

\end{document}